\documentclass[twocolumn,showpacs,pre,aps,longbibliography,superscriptaddress,nofootinbib,raggedbottom]{revtex4-2}
\usepackage[bookmarks=false,linkcolor=blue,urlcolor=blue,colorlinks,citecolor=blue]{hyperref}
\pdfoutput=1
\usepackage[english]{babel}

\usepackage{amsmath}
\usepackage{amssymb, amsthm, bm, bbm}
\usepackage{mathtools}
\usepackage{booktabs}

\usepackage{enumitem}
\usepackage{comment}

\usepackage{graphicx}
\usepackage{relsize}
\usepackage{subcaption}

\makeatletter
\long\def\@makecaption#1#2{%
  \par\vskip\abovecaptionskip
  \begingroup
    \small
    \setlength{\parindent}{0pt}%
    \setlength{\leftskip}{0pt}%
    \setlength{\rightskip}{0pt}\setlength{\parfillskip}{0pt plus 1fil}%
    \noindent\textbf{#1.}~#2\par
  \endgroup
  \vskip\belowcaptionskip
}
\makeatother

\usepackage{placeins}
\newcommand{\SUtwoGate}[1]{\mathrm{SU(2)}\left(#1\right)}
\usepackage{float}

\usepackage{braket}

\usepackage{qcircuit} 

\newcommand{\includefile}[2]{\includegraphics[width=#2]{#1}}

\usepackage{tikz}
\usetikzlibrary{decorations.pathreplacing}
\usepackage{tikz-cd}

\makeatletter
\let\prismgraphicxincludegraphics\includegraphics
\let\prismgraphicxGinSetfile\Gin@setfile
\makeatother
\usepackage{tikzit}
\makeatletter

\let\includegraphics\prismgraphicxincludegraphics
\let\Gin@setfile\prismgraphicxGinSetfile
\makeatother

\pgfkeys{/tikz/sstyle/.code=\tikzset{#1}}
\usepackage{tikzscale}
\usepackage{fancyvrb}
\DefineVerbatimEnvironment{quantikzcode}{Verbatim}{fontsize=\small}

\tikzstyle{Z dot}=[draw=black, shape=circle, fill={rgb,255: red,216; green,248; blue,216}, inner sep=0.7mm, minimum width=0pt, minimum height=0pt]
\tikzstyle{Z phase dot}=[shape=rectangle, fill={rgb,255: red,216; green,248; blue,216}, draw=black, minimum size=1em, rounded corners=0.4em, inner sep=0.2em, outer sep=-0.2em, scale=0.8, font={\scriptsize}]
\tikzstyle{X dot}=[Z dot, fill={rgb,255: red,232; green,165; blue,165}, draw=black]
\tikzstyle{X phase dot}=[Z phase dot, fill={rgb,255: red,232; green,165; blue,165}, draw=black]
\tikzstyle{hadamard}=[draw=black, shape=rectangle, fill=yellow, inner sep=0.6mm, minimum height=1.5mm, minimum width=1.5mm]
\tikzstyle{Z box}=[draw=black, shape=rectangle, fill={rgb,255: red,216; green,248; blue,216}, minimum size=.55em, inner sep=0.15em, scale=0.85, font={\scriptsize}]
\tikzstyle{W triangle}=[shape=isosceles triangle, isosceles triangle stretches=true, fill=black, draw=black, minimum width=2.8mm, minimum height=2mm, inner sep=1pt, outer sep=0pt, shape border rotate=90]
\tikzstyle{W input}=[fill=none, inner sep=0mm, outer sep=0mm, minimum width=0mm]
\tikzstyle{label}=[inner sep=0mm, font={\small}]

\tikzstyle{hadamard edge}=[-, dashed, dash pattern=on 2pt off 1.5pt, thick, draw={rgb,255: red,68; green,136; blue,255}]
\tikzstyle{W io edge}=[-, draw=black]

\tikzstyle{brace edge}=[decoration={brace, amplitude=4pt}]

\tikzstyle{Green Node}=[Z dot]
\tikzstyle{Red Node}=[X dot]

\providecommand{\spiderrule}{\textsc{Spider}}
\providecommand{\copyrule}{\textsc{Copy}}
\providecommand{\identityrule}{\textsc{Id}}
\providecommand{\hcopy}{\textsc{H-copy}}
\providecommand{\pirule}{\textsc{$\pi$-rule}}

\newcommand{\figref}[1]{Fig.~\ref{#1}}
\newcommand{\secref}[1]{Sec.~\ref{#1}}
\newcommand{\tabref}[1]{Tab.~\ref{#1}}
\newcommand{\eqrefc}[1]{Eq.~\eqref{#1}}

\begin{document}

\author{Richard D.~P.~East}
\author{Vladyslav Los}
\author{Maciej Koch-Janusz}
\affiliation{Haiqu, Inc., New York City; Newlab, 19 Morris Ave, Brooklyn, NY 11205, USA}


\title{Gate-Level Permutation-Protected DFS Logical Computation}

\begin{abstract}

Passive symmetry-based protection using decoherence free subspaces (DFS) and noiseless subsystems (NS) offers a practical route to improving near-term quantum computations prior to the availability of large-scale error correction. Recently, break-even fidelity on a noisy digital quantum processor has been demonstrated for $\mathrm{DFS}_3$-encoded logical qubits, albeit only in a memory setting. The key goal of protecting logical computations using DFS encodings on noisy hardware is obstructed by the lack of noise-resilient representations of universal logical DFS gate sets in terms of the standard physical gate sets of digital quantum processors. Here, we overcome this challenge by exploiting the fact that the logical DFS gates are equivariant operators with respect to the collective symmetry defining the DFS. Using the key example of $\mathrm{DFS}_3$, which protects against collective $SU(2)$-noise via a 3-qubit encoding, we construct shallow physical-gate implementations of a universal $\mathrm{DFS}_3$ logical gate set. We combine analytical methods, deriving compact exact representations of logical phase and controlled-phase gates using ZX calculus, with $SU(2)$-equivariant quantum machine learning to provide shallow approximate representations of logical Hadamard and X gates. We benchmark the obtained logical gate set on the IBM Boston quantum processor, demonstrating break-even performance with respect to the physical gates under gauge postselection in the memory setting and for isolated logical operations, and without postselection in cluster-state memory retention on up to 35 logical qubits (105 encoding qubits).

\end{abstract}

\maketitle


\section{Introduction}
\label{sec:intro}

Quantum computing promises exponential or polynomial speed-ups in a number of key computational routines underlying cryptography \cite{Shor}, linear algebra \cite{PhysRevLett.103.150502,10.1145/3313276.3316366,PRXQuantum.2.040203}, optimization and search algorithms \cite{grover1996search}.
The fundamental obstacle to realising these theoretical advantages in practice is the noise present in quantum devices. While there has been impressive progress across all hardware modalities \cite{eickbusch2025demonstration,rosenfeld2025magic,google2025belowthreshold,bluvstein2024logical,hughes2025trapped, postler2022demonstration,ransford202698},
the solution to the problem of noise requires not only improved physical operations but will also necessarily involve an algorithmic component \cite{PhysRevA.52.R2493,PhysRevLett.84.2525,aharonov1997fault}.

The influence of noise on quantum computations can be suppressed or even, ultimately, altogether removed by a variety of different algorithmic strategies,
with different resource requirements and applicability. The long term solution is Quantum Error Correction (QEC) \cite{PhysRevA.52.R2493,PhysRevLett.84.2525,aharonov1997fault,steane1996multiple,laflamme1996perfect,kitaev2003fault}, which encodes logical qubits into a collective state of multiple physical ones and uses active readout and recovery operations to detect and correct errors as they appear. Though QEC will ultimately allow for fully fault-tolerant quantum computing (FTQC) \cite{PhysRevLett.84.2525,aharonov1997fault}, the enormous overheads required for qubit encoding and implementation of non-transversal gates currently preclude its application to any practically relevant algorithms \cite{gidney2021factor}. 
More near term strategies of dealing with noise involve Error Mitigation (EM) techniques \cite{PhysRevX.7.021050,PhysRevLett.119.180509,PhysRevA.105.032620}, which are well suited to NISQ devices, but are either biased or scale exponentially \cite{cai2023quantum}, and methods aiming to suppress or alter the characteristics of noise such as \emph{e.g.}~dynamical decoupling (DD) \cite{viola_lloyd_dd,ezzell2023dynamical} or Pauli Twirling \cite{cai2023quantum}, which can be combined with them \cite{wallman2016twirling}. 

We focus on a family of passive error correction methods including Decoherence Free Subspaces (DFS) and Noiseless Subsystems (NS) \cite{kempe_bacon_lidar_whaley_pra2001,lidar2014review,lidar_whaley_dfs}. In contrast to generic passive methods such as error detection (ED) \cite{corcoles2015demonstration,kelly2015state} they do not merely postselect on the (exponentially small) fraction of outcomes which stay in an arbitrary computational space, but engineer this space to take advantage of the symmetries present either in the noise itself, or ones which can be induced in the noise with techniques such as dynamical decoupling. With their very low auxiliary qubit requirements they seem to be ideally suited to improve computations on the current and upcoming intermediate-scale quantum processors.

However, in spite of these low overheads, a good theoretical understanding \cite{lidar_whaley_dfs} and many early experimental realisations \cite{kwiat2000dfs,kielpinski2001dfs,viola2001nsexp}, error reduction in a \emph{logical computation} (as opposed to a memory experiment \cite{quiroz2024dynamically}) due to DFS/NS encoding has not been successfully demonstrated on digital quantum processors (QPU). The key obstacle is the difficulty in constructing compact representations of the logical gates acting on the DFS-encoded qubits on digital QPUs. While there do exist natural descriptions in terms of \emph{e.g.}~analog physical-level Heisenberg interactions \cite{lidar2014review}, this does not 
allow efficient compilation of an arbitrary quantum circuit to the native gate set of the digital device, and the large depth of the resulting circuit precludes the chance of break-even of the encoded computation on real QPUs.


Here we overcome this obstacle by further exploiting group theoretic properties of the DFS/NS encoding in constructing shallow exact and approximate logical gate implementations.
Specifically, we take advantage of the fact that any logical operators acting on the encoded qubits must be equivariant with respect to the symmetry underlying the DFS/NS. For the key example of the $\mathrm{DFS}_3$ encoding protecting against general collective $SU(2)$ noise we construct physical gate representations of these SU(2)-equivariant operators using two distinct and complementary methods. First, for 1-logical-qubit $R_Z^{(L)}(\phi)$ rotations and 2-qubit controlled rotations, we use ZX diagrammatic representations to expose the encoded logical degree of freedom and guide a compact and exact physical gate representation. Second, we variationally compile approximate physical implementations of the logical $X$ and $H$ gates using an $SU(2)$-equivariant quantum machine learning (QML) ansatz. The ansatz preserves the $SU(2)$ symmetry of the encoding exactly.

We benchmark the derived logical gates and the $\mathrm{DFS}_3$-protected logical computation on the IBM Boston QPU. We perform three types of experiments: a memory experiment with no logical operations, individual logical gate benchmarking, and finally cluster-state memory and stabiliser-injection experiments on 20 and 35 logical qubits (60 and 105 encoding qubits). As real QPU noise is not collective-$SU(2)$ \cite{krantz2019superconducting_guide,burnett2019decoherence_benchmarking} we apply swap-based dynamical decoupling to symmetrise it \cite{west2012exchange,quiroz2024dynamically}. We compare the logical execution results with and without symmetry-based post-selection (analogous to \cite{quiroz2024dynamically}) to the physical baselines with the XY4 DD sequence, taking into account time overheads due to the encoding. We find that $\mathrm{DFS}_3$-encoded memory and logical operations outperform their physical counterparts when post-selection is applied. Furthermore, in larger scale logical computation experiments we find that while for shorter times the physical baselines with XY4 decoupling achieve higher fidelity, for longer times the logically encoded computation is more accurate, achieving break-even.

The remainder of the paper is organized as follows: In Sec.~II we review the background on DFS and dynamical decoupling. In Sec.~III we construct logical operations using ZX calculus and equivariant QML. In Sec.~IV we describe and analyze the QPU experiments. In Sec.~V we conclude and discuss the potential of the DFS on upcoming QPUs. Appendices give further technical details.

\section{Background}
\label{sec:background}

\begin{figure*}[!th]
  \centering
  \includegraphics[width=0.9\linewidth]{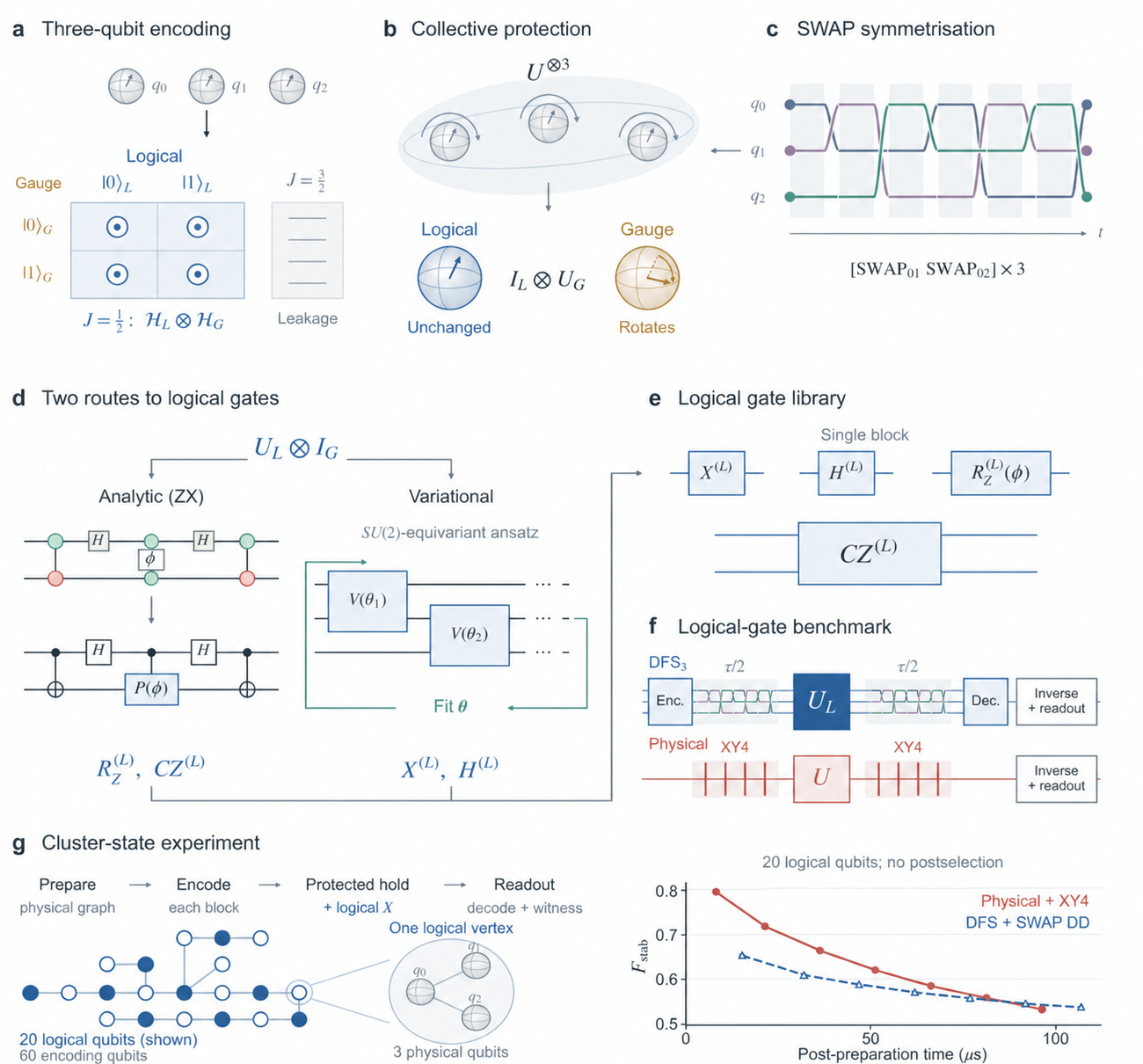}
  \caption{\textbf{Gate-level permutation-protected logical computation.}
(a) Three physical qubits encode a logical qubit and a gauge qubit in the
$J=1/2$ sector, $\mathcal H_L\otimes\mathcal H_G$. Columns label logical
states and rows label gauge states; the $J=3/2$ sector lies outside the code.
(b) Collective rotations act as $I_L\otimes U_G$: the gauge rotates while
the logical state remains unchanged. Bloch vectors are schematic.
(c) Six permutations with equal dwell times average local bath couplings
at leading order. Coloured paths track the qubit labels.
(d) Logical gates are constructed analytically using ZX identities or
obtained by fitting an $SU(2)$-equivariant ansatz
(Secs.~\ref{sec:log_ops_ZX} and~\ref{sec:log_ops_QML}).
The analytic constructions give $R_Z^{(L)}$ and $CZ^{(L)}$. The variational
circuits approximate $X^{(L)}$ and $H^{(L)}$ while retaining the symmetry
of the ansatz. The displayed phase circuit uses
$P(\phi)=\mathrm{diag}(1,e^{i\phi})$ and implements $R_Z^{(L)}(\phi)$
up to global phase. Its spectator wire is omitted.
(e) Logical gate library.
(f) Single-gate benchmark: a gate separates two requested holds of
$\tau/2$, followed by inversion and readout. Circuit widths are schematic.
(g) Cluster-state experiment (Sec.~\ref{sec:results_cluster}).
The physical graph state is prepared before blockwise encoding.
Protected evolution includes a logical $X$ injection, with neighbour-$Z$
operations tracked in the Pauli frame, followed by decoding and witness
readout. Filled and open vertices mark the bipartition of the 20-vertex
graph. The inset illustrates one three-qubit block. The 20 blocks contain
60 encoding qubits; routing may use additional physical qubits.
The plot shows unconditioned IBM Boston data from
Fig.~\ref{fig:cluster_main_shotret}.
The mean stabiliser pass probability,
$F_{\mathrm{stab}}=(1+\langle K\rangle_{\mathrm{mean}})/2$,
is plotted against post-preparation time.}
\label{fig:overview}
\end{figure*}

\subsection{Decoherence Free Subspaces}
\label{sec:background_DFS}

A decoherence-free subspace (DFS) is a subspace of the Hilbert space of the system of interest on which a specified noise model acts trivially. More precisely, let us decompose the total Hamiltonian into system, bath, and system-bath Hamiltonians
\begin{equation}
H = H_S + H_B + H_{SB},
\qquad
H_{SB} = \sum_\alpha S_\alpha \otimes B_\alpha ,
\end{equation}
where the interaction between a qubit system and the environmental noise is written in terms of products of operators $S_\alpha$ and $B_\alpha$, acting on system and bath, respectively.
The operators \(S_\alpha\) generate an associative error algebra \(\mathcal A\) acting on
the system Hilbert space \(\mathcal H_S\). A subspace
\(\mathcal C \subset \mathcal H_S\) is decoherence-free when every error operator acts as a scalar on \(\mathcal C\),
\begin{equation}
S_\alpha |\psi\rangle = c_\alpha |\psi\rangle,
\qquad
\forall |\psi\rangle \in \mathcal C ,
\end{equation}
While the bath may acquire information about the scalar \(c_\alpha\) it cannot distinguish states within \(\mathcal C\) itself. Quantum information encoded in
\(\mathcal C\) is thus immune to this noise, provided the system
Hamiltonian $H_S$ also preserves the code space \(\mathcal C\). The simplest DFS example is a dual rail encoding (DRE), encoding a single logical qubit in the two-qubit states $|01\rangle$ and $|10\rangle$, the subspace generated by which is immune to the \emph{collective} dephasing noise (\emph{i.e.}~dephasing acting identically on all qubits) \cite{palma1996dephasing}.

Representation theory provides a more general view of noise protection in terms of noiseless subsystems (NS). The error algebra \(\mathcal A\) decomposes as:
\begin{equation}
\mathcal A
\cong
\bigoplus_J
\left(
I_{\mathcal M_J} \otimes \mathrm{End}(\mathcal R_J)
\right),
\end{equation}
where $J$ labels the irreducible representations (irreps), $\mathcal R_J$ is the $d_J$-dimensional irrep space, $\mathcal M_J$ is its $m_J$-dimensional multiplicity space, and $I_{\mathcal M_J}$ is the identity operator on $\mathcal M_J$. Correspondingly, the system Hilbert space decomposes under its action as
\begin{equation}
\mathcal H_S
\cong
\bigoplus_J
\left(
\mathcal M_J \otimes \mathcal R_J
\right).
\end{equation}
The irrep factor, \(\mathcal R_J\), carries the nontrivial action of the noise, while \(\mathcal M_J\) is a multiplicity space on which the noise acts as the identity -- this is the noiseless subsystem, and information encoded in it is thus protected. A DFS is the special case in which \(d_J=1\), so that \(\mathcal R_J\cong\mathbb C\), \emph{i.e.}~a scalar, making the NS also a Hilbert subspace of $\mathcal{H}_S$ \cite{lidar_whaley_dfs,kempe_bacon_lidar_whaley_pra2001}.

The noise symmetry key to this work (and most of DFS/NS literature) is the spatial permutation symmetry realized via collective coupling. In this model, all qubits couple to the same bath, in the same fashion. This is a good approximation when the system is subject to noise with a long spatial wavelength, or, as we shall see below, when such an effective noise can be engineered. It can then easily be shown that for a system of $n$ qubits indexed by $j$ the system-bath interaction then takes the form 
\begin{equation}
H_{SB}
=
\sum_{\mu=x,y,z}
S_\mu \otimes B_\mu,
\end{equation}
where $S_\mu$ are the \emph{collective} (total) spin operators
\begin{equation}
S_\mu = \sum_{j=1}^n \sigma_\mu^{(j)},
\qquad
\mu \in \{x,y,z\},
\end{equation}

The special case in which $B_x = B_y = 0$ is the collective dephasing. The more general one, where all of the \(S_x,S_y,S_z\) appear is the collective \(SU(2)\) noise or collective decoherence \cite{lidar_whaley_dfs,kempe_bacon_lidar_whaley_pra2001}, and is the model we focus on in the remainder of the manuscript. Errors generated by this interaction with the bath act on the qubits as collective rotations $U^{\otimes n}$ for arbitrary 1-qubit unitary $U$.

For collective \(SU(2)\) noise the protected structure is set by the
total angular momentum (Schur) decomposition
\begin{equation}
(\mathbb C^2)^{\otimes n}
\cong
\bigoplus_J
\left(
\mathcal M_J \otimes \mathcal R_J
\right),
\end{equation}
where \(\mathcal R_J\) is the spin-\(J\) irreducible representation and
\(\mathcal M_J\) is its multiplicity space. Collective rotations act
nontrivially only on \(\mathcal R_J\),
\begin{equation}
U^{\otimes n}
=
\bigoplus_J
\left(
I_{\mathcal M_J} \otimes U_J
\right),
\end{equation}
and therefore leave the multiplicity space invariant. Logical information
encoded in \(\mathcal M_J\), which is the degeneracy of the spin $J$, is protected from collective \(SU(2)\) noise, while
the accompanying spin or gauge degree of freedom may rotate. In a sense, the noise can tell the total spin, but cannot tell those degenerate spin states apart (or, equivalently, mix them).

For three physical qubits, the Schur decomposition is
\begin{equation}\label{eq:Schur1}
(\mathbb C^2)^{\otimes 3}
\cong
\mathcal R_{3/2}
\oplus
\left(
\mathbb C^2 \otimes \mathcal R_{1/2}
\right).
\end{equation}
The two-dimensional multiplicity space in the \(J=1/2\) sector can thus be used to
encode one logical qubit. Under a collective rotation \(U^{\otimes 3}\), the
spin-\(1/2\) factor transforms, but the multiplicity, or logical, factor is untouched. This is the so-called\footnote{Technically, it is a noiseless subsystem. Following literature, we will use the term DFS for both, unless explicitly stated otherwise.} 3-qubit DFS encoding for collective \(SU(2)\) noise: it protects
against arbitrary errors that act identically on all three physical qubits (but not
against independent single-qubit errors).

It is instructive to write an explicit realisation of the DFS$_3$, using states of definite total spin. A convenient scheme to obtain those is to first combine qubits $(1,2)$ into singlet/triplet states
\begin{align}
\ket{S_0}_{12} &= \tfrac{1}{\sqrt{2}}\big(\ket{01}-\ket{10}\big), \\
\ket{T_0}_{12} &= \tfrac{1}{\sqrt{2}}\big(\ket{01}+\ket{10}\big), \\
\ket{T_+}_{12} &= \ket{00}, \\
\ket{T_-}_{12} &= \ket{11},
\end{align}
and then couple to qubit $3$. One orthonormal basis for the degenerate $J=\tfrac12$ sector is
\begingroup\small
\begin{equation}
\label{eq:dfs3_basis}
\begin{aligned}
\ket{0_L,0_G} &:= \sqrt{\tfrac{2}{3}}\ket{T_+}_{12}\ket{1}_3
-\sqrt{\tfrac{1}{3}}\ket{T_0}_{12}\ket{0}_3
\\&= \tfrac{1}{\sqrt{6}}\big(2\ket{001}-\ket{010}-\ket{100}\big), \\
\ket{0_L,1_G} &:= \sqrt{\tfrac{1}{3}}\ket{T_0}_{12}\ket{1}_3
-\sqrt{\tfrac{2}{3}}\ket{T_-}_{12}\ket{0}_3\\
&= \tfrac{1}{\sqrt{6}}\big(\ket{011}+\ket{101}-2\ket{110}\big).\\
\ket{1_L,0_G} &:= \ket{S_0}_{12}\ket{0}_3
= \tfrac{1}{\sqrt{2}}\big(\ket{010}-\ket{100}\big), \\
\ket{1_L,1_G} &:= \ket{S_0}_{12}\ket{1}_3
= \tfrac{1}{\sqrt{2}}\big(\ket{011}-\ket{101}\big),
\end{aligned}
\end{equation}
\endgroup
Here the first label denotes the logical (multiplicity) degree of freedom and the second denotes the gauge.
Note how the logical degree of freedom can be identified with whether qubits $(1,2)$ occupy the singlet or the triplet sector \cite{kempe_bacon_lidar_whaley_pra2001}.

For an arbitrary state $\ket{g}_G = \alpha\ket{0_G}+\beta\ket{1_G}$ of the gauge qubit 
the DFS$_3$ codewords are the subsystem states
\begin{align}
\ket{0_L}_{\mathrm{enc}}
&= \ket{0_L}\otimes\ket{g}_G
= \alpha\ket{0_L,0_G}+\beta\ket{0_L,1_G}, \\
\ket{1_L}_{\mathrm{enc}}
&= \ket{1_L}\otimes\ket{g}_G
= \alpha\ket{1_L,0_G}+\beta\ket{1_L,1_G}.
\label{eq:dfs3_codewords}
\end{align}
Thus the gauge amplitudes $(\alpha,\beta)$ specify which representative of the logical equivalence
class is prepared. Under ideal collective decoherence the noise acts only on the gauge $\mathcal{H}_G$, leaving all logical expectation values invariant. Practically, one may either fix a gauge by choosing a specific $(\alpha,\beta)$, or treat the gauge as an uncontrolled subsystem whose evolution is irrelevant, provided leakage out of the code space is suppressed or detected.


\subsection{Dynamical Decoupling}
\label{sec:background_DD}

In contrast to DFS, which exploits the given structure of the noise, dynamical decoupling (DD) actively engineers the noise by applying a sequence of fast (w.r.t. the system-bath correlation times) control operations. Generalising the idea of spin-echo \cite{hahn1950spin} DD cyclically applies a sequence of symmetrizing system operations (pulses) defined by a group \(G=\{g\}\):
\begin{equation}
H_{SB} \longmapsto
(g^\dagger \otimes I_B) H_{SB} (g \otimes I_B),
\end{equation}
where \(I_B\) is the identity on the bath. If all operations in \(G\) are
applied for equal intervals, the leading-order effective
system-bath interaction over one cycle is group-averaged
\begin{equation}
\overline{H}_{SB}^{(0)}
=
\frac{1}{|G|}
\sum_{g\in G}
(g^\dagger \otimes I_B) H_{SB} (g \otimes I_B).
\end{equation}
Corrections become smaller with reduced DD cycle time, exact behaviour being determined by the sequence and pulse imperfections. A key example is the XY4 sequence cancelling arbitrary (slowly varying) 1-qubit Pauli noise by applying four equally spaced $\pi$-rotations, thus rapidly changing qubit orientation relative to the environment. 
\begin{equation}
\overline{H}_{SB}^{(0)}
=
\sum_{\mu=x,y,z}
\left[
\frac{1}{4}
\sum_{g\in\{I,\sigma_x,\sigma_y,\sigma_z\}}
g^\dagger\sigma_\mu g
\right]\otimes B_\mu =0.
\end{equation}


In our setting, DD can be used not to cancel the noise entirely, but rather to reshape the interaction so that it has the symmetry naturally suited to the DFS encoding \cite{quiroz2024dynamically}. To see this consider a spatially inhomogeneous noise acting on the three physical qubits of the DFS$_3$ encoding:
\begin{equation}
H_{SB}^{\mathrm{loc}}
=
\sum_{j=1}^{3}
\sum_{\mu=x,y,z}
\sigma_\mu^{(j)} \otimes B_{j\mu},
\end{equation}
where  \(B_{j\mu}\) are the bath operators coupled to qubit \(j\). Now choose a DD cycle that permutes the physical qubits, using unitaries \(P_\pi\) with \(\pi\) in the symmetric group \(S_3\). The leading-order interaction becomes
\begin{equation}
\overline{H}_{SB}^{(0)}
=
\frac{1}{6}
\sum_{\pi\in S_3}
(P_\pi^\dagger \otimes I_B)
H_{SB}^{\mathrm{loc}}
(P_\pi \otimes I_B).
\end{equation}
Averaging over permutations removes, at leading order, the distinction between the physical qubit labels, giving:
\begin{equation}
\overline{H}_{SB}^{(0)}
=
\sum_{\mu=x,y,z}
S_\mu \otimes \overline{B}_\mu,
\qquad
\overline{B}_\mu
=
\frac{1}{3}
\sum_{j=1}^{3} B_{j\mu}.
\end{equation}
Thus, local qubit-dependent noise has been converted, to leading order, into collective noise. This is precisely the kind of noise against which the DFS is designed to protect. Here the DD acts as symmetry engineering for DFS, rather than a direct noise suppression.

Note that the number of permutations, and so the DD sequence complexity (which implements them using SWAP gates), grows rapidly with the number of qubits. This naturally suggests using as small DFS spaces as possible, and in particular motivates our focus on DFS$_3$.


\section{Physical representations of $\mathrm{DFS}_3$ logical operations }
\label{sec:log_ops}

\subsection{Logical operations as equivariant maps}
\label{sec:log_ops_equiv}

A DFS encoding is intrinsically tied to spin: the logical states are, up to a gauge, degenerate states of a specified total spin. We construct logical operations as $SU(2)$-equivariant maps, which preserve total spin and act trivially on the gauge factor. This observation will be very useful.

Consider again the noise algebra $\mathcal{A}$ and its commutant $\mathcal{A}'$, consisting of operators commuting with $\mathcal{A}$. Both are block-diagonal in $J$. The commutant $\mathcal{A}'$ consists of the $SU(2)$-equivariant operators:
\begin{equation}
\mathcal{A} = \bigoplus_J I_{\mathcal{M}_J}\otimes \mathrm{End}(\mathcal{R}_J),
\quad
\mathcal{A}' = \bigoplus_J \mathrm{End}(\mathcal{M}_J)\otimes I_{\mathcal{R}_J}.
\label{eq:algebra_commutant}
\end{equation}
Note, however, a fundamental difference: The noise acts as an endomorphism of $\mathcal{R}_J$, rotating a gauge degree of freedom, but unable to mix degenerate copies forming the logical degree of freedom. 
Equivariant operators in $\mathcal{A}'$ do the opposite, acting only on the degenerate irreps, rotating the logical state, and are thus the logical operators. Acting on distinct factors, the logical operators naturally commute with the errors. Note also that 
for DFS $\mathcal{R}_J$ is just $\mathbb{C}$, giving an unobservable global phase, so all nontrivial equivariant maps are logical operators. For more general NS there exist nontrivial noise operators in $\mathcal{A}$, acting on the gauge degrees of freedom.

Let us now use these insights in explicitly constructing the 3-qubit DFS$_3$ logical operators.
For DFS$_3$ we have the Schur decomposition Eq.~\ref{eq:Schur1}, with the sector of interest being $\mathcal{H}_{J=1/2}\cong \mathcal{H}_L\otimes\mathcal{H}_G$.
Logical operators $U$, thus, when restricted to the J=1/2 sector should have the form:
\begin{equation}
U|_{\mathcal{H}_{J=1/2}} = (U^{(L)}\otimes I_G).
\label{eq:su2_equivariant_form}
\end{equation}

Recall that in constructing the explicit basis of DFS$_3$ in Eq.~\ref{eq:dfs3_basis} we had conveniently arranged that the logical label is entirely specified by whether the first two qubits are in the $J=0$ singlet or a $J=1$ triplet state. Accordingly, the logical $R_Z^{(L)}(\phi)$ rotation about the $Z$ axis can be realised simply via a relative phase between the singlet and triplet sectors on the first two qubits.

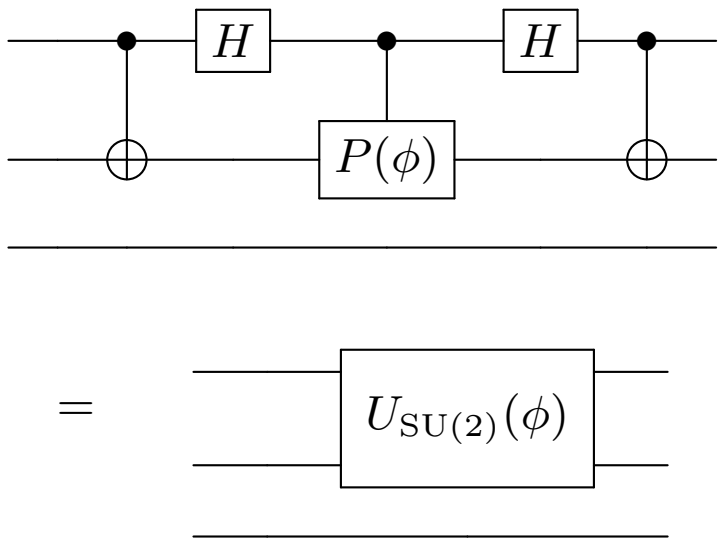
\begin{figure}[h]
\centering
\[
\Qcircuit @C=1.0em @R=1.0em {
& \qw & \ctrl{1} & \gate{H} & \ctrl{1} & \gate{H} & \ctrl{1} & \qw \\
& \qw & \targ    & \qw      & \gate{P(\phi)} & \qw & \targ & \qw \\
& \qw & \qw      & \qw      & \qw      & \qw      & \qw      & \qw
}
\]
\vspace{0.6em}
\[
\begin{array}{@{}c@{\qquad}c@{}}
\phantom{=} &
\raisebox{0pt}[0pt][0pt]{\Qcircuit @C=1.5em @R=1.0em {
& \qw & \multigate{1}{U_{\mathrm{SU}(2)}(\phi)} & \qw \\
& \qw & \ghost{U_{\mathrm{SU}(2)}(\phi)}        & \qw \\
& \qw & \qw                            & \qw
}} \\[-0.15em]
{=} & \\[-0.15em]
\phantom{=} &
\end{array}
\]
\caption{Gate implementation of the DFS$_3$ logical
$R_Z^{(L)}(\phi)$ rotation. The inverse Bell basis change $H_1\mathrm{CX}_{1\rightarrow 2}$ maps the singlet
on qubits $(1,2)$ to $\ket{11}$, so a rotation gate on the second qubit controlled on the first attaches a phase only to the singlet, leaving the triplet states unaffected; undoing the basis change restores the encoded representation. The third physical qubit is untouched.} 
\label{fig:bell_phase_gadget_circuit}
\end{figure}

A gate-level realization is now easily obtained by using Bell basis changes. First, $H_1\mathrm{CX}_{1\rightarrow 2}$ maps the Bell basis to the computational basis so that the singlet (Bell state $\ket{\psi^-}$) is sent to $\ket{11}$ (up to a global phase), while the triplet manifold is mapped into the orthogonal span $\{\ket{00},\ket{01},\ket{10}\}$. A phase is attached to the $\ket{11}$ state only, by applying a controlled-phase gate $CP(\phi)=\mathrm{diag}(1,1,1,e^{i\phi})$ to the second qubit (controlled on the first one). We then return to the Bell basis via $\mathrm{CX}_{1\rightarrow 2}H_1$ (Fig.~\ref{fig:bell_phase_gadget_circuit}).


In DFS literature this operation is typically realized using analog-level (hardware) Heisenberg interaction \cite{divincenzo2000exchange,fongwandzura2011}. Without pulse level access, as is the case on most commercial QPUs, this is suboptimal. Note also that the map restricted to the first two qubits is, in fact, the most general 2-qubit $SU(2)$-equivariant unitary, and is exactly the 2-qubit spin-network vertex gate construction of \cite{east2026all}.



We use the same approach to construct a 2-qubit logical $CZ^{(L)}$ gate, $CZ^{(L)} \equiv I - 2\,|11\rangle\!\langle 11|_L$, 
which applies a $\pi$-phase to the logical state $\ket{11}_L$. To this end we use the inverse-Bell maps on both DFS$_3$ qubits. We then apply the $\pi$-phase
conditioned on the logical-$\ket{11}$ state, and undo the Bell basis change. The phase application is performed using a 4-qubit $C^3Z$ gate on the physical qubits. Note that the gauge qubits are unaffected:





\[
\Qcircuit @C=1.2em @R=1.1em {
\lstick{q_1} & \qw & \ctrl{1} & \gate{H} & \qw      & \ctrl{4} & \qw & \gate{H} & \ctrl{1} & \qw \\
\lstick{q_2} & \qw & \targ    & \qw      & \qw      & \ctrl{3} & \qw & \qw      & \targ    & \qw \\
\lstick{q_3} & \qw & \qw      & \qw      & \qw      & \qw      & \qw & \qw      & \qw      & \qw \\
\lstick{q_4} & \qw & \ctrl{1} & \gate{H} & \qw      & \ctrl{1} & \qw & \gate{H} & \ctrl{1} & \qw \\
\lstick{q_5} & \qw & \targ    & \qw      & \qw      & \gate{Z} & \qw & \qw      & \targ    & \qw \\
\lstick{q_6} & \qw & \qw      & \qw      & \qw      & \qw      & \qw & \qw      & \qw      & \qw
}
\]

\noindent
This gate implementation, compiled to the native IBM Heron gate set, requires 17 two-qubit and 31 one-qubit gates, 48 in total. In contrast, a naive construction whereby the logical qubits are decoded, \emph{a physical} CZ is applied followed by re-encoding [which we dub the 'decode-encode' (DE) approach] requires the same 17 two-qubit gates and 54 single-qubit gates, 71 in total (see Table~\ref{tab:gate_counts_depths-2q}). The stay-encoded construction is therefore the cheaper circuit by total gate count, though the saving is entirely in single-qubit operations; the two routes are compared directly on hardware in Sec.~\ref{sec:QPU_exp}.


\subsection{Logical operations from ZX diagrams}
\label{sec:log_ops_ZX}

While Dirac expressions in fixed bases such as Eq.~\ref{eq:dfs3_basis} are familiar, they do not make explicit the entanglement structure key to encoding and protecting the information. ZX calculus \cite{coecke2008interacting, vandewetering2020zx_working_scientist,KissingerWeteringPicturingQuantumSoftwarePreprint}, in contrast, is perfectly suited to this end, allowing us to derive and verify key operations.

ZX calculus is a graphical language representing linear maps between qubits as diagrams, with associated rewrite rules to perform computations. The language is universal and complete, and incorporates key conceptual features of quantum mechanics such as strong complementarity. ZX diagrams, which can be thought of as tensor networks, are a generalisation of quantum circuits, and invariant to operations which do not change their topology. Here we only introduce a subset of ZX definitions, sufficient to intuitively follow the argument. We defer a more detailed introduction and derivations to the Appendix. 

The fundamental ZX objects are linear maps known as the Z (green) and X (red) spiders:
\begin{subequations}\label{eq:spider_defs}
\begin{equation}
\label{eq:greenspider_def}
\begin{tikzpicture}
	\begin{pgfonlayer}{nodelayer}
		\node [style=Z phase dot] (0) at (0, 0) {$\alpha$};
		\node [style=none] (1) at (1.25, 1) {};
		\node [style=none] (2) at (-1.25, 1) {};
		\node [style=none] (3) at (-1.25, -1) {};
		\node [style=none] (4) at (1.25, -1) {};
		\node [style=none] (5) at (1.25, 0.5) {};
		\node [style=none] (6) at (-1.25, 0.5) {};
		\node [style=none, rotate=90] (7) at (-1, -0.25) {...};
		\node [style=none, rotate=90] (8) at (1, -0.25) {...};
		\node [style=none] (18) at (-2, 1.25) {};
		\node [style=none] (19) at (-2, -1.25) {};
		\node [style=none] (20) at (-2.2, -1.25) {$_m$};
		\node [style=none] (21) at (2, 1.25) {};
		\node [style=none] (22) at (2, -1.25) {};
		\node [style=none] (23) at (2.2, -1.25) {$_n$};
	\end{pgfonlayer}
	\begin{pgfonlayer}{edgelayer}
		\draw [in=-141, out=0, looseness=0.75] (3.center) to (0);
		\draw [in=180, out=-39, looseness=0.75] (0) to (4.center);
		\draw [in=180, out=22, looseness=0.75] (0) to (5.center);
		\draw [in=180, out=39, looseness=0.75] (0) to (1.center);
		\draw [in=0, out=158, looseness=0.75] (0) to (6.center);
		\draw [in=141, out=0, looseness=0.75] (2.center) to (0);
		\draw [decorate, style=brace edge] (19.center) to (18.center);
		\draw [decorate, style=brace edge] (21.center) to (22.center);
	\end{pgfonlayer}
\end{tikzpicture}
= \ket{0}^{\otimes n}\bra{0}^{\otimes m} + e^{i\alpha}\ket{1}^{\otimes n}\bra{1}^{\otimes m}
\end{equation}
\begin{equation}
\label{eq:redspider_def}
\begin{tikzpicture}
	\begin{pgfonlayer}{nodelayer}
		\node [style=X phase dot] (0) at (0, 0) {$\alpha$};
		\node [style=none] (1) at (1.25, 1) {};
		\node [style=none] (2) at (-1.25, 1) {};
		\node [style=none] (3) at (-1.25, -1) {};
		\node [style=none] (4) at (1.25, -1) {};
		\node [style=none] (5) at (1.25, 0.5) {};
		\node [style=none] (6) at (-1.25, 0.5) {};
		\node [style=none, rotate=90] (7) at (-1, -0.25) {...};
		\node [style=none, rotate=90] (8) at (1, -0.25) {...};
		\node [style=none] (18) at (-2, 1.25) {};
		\node [style=none] (19) at (-2, -1.25) {};
		\node [style=none] (20) at (-2.2, -1.25) {$_m$};
		\node [style=none] (21) at (2, 1.25) {};
		\node [style=none] (22) at (2, -1.25) {};
		\node [style=none] (23) at (2.2, -1.25) {$_n$};
	\end{pgfonlayer}
	\begin{pgfonlayer}{edgelayer}
		\draw [in=-141, out=0, looseness=0.75] (3.center) to (0);
		\draw [in=180, out=-39, looseness=0.75] (0) to (4.center);
		\draw [in=180, out=22, looseness=0.75] (0) to (5.center);
		\draw [in=180, out=39, looseness=0.75] (0) to (1.center);
		\draw [in=0, out=158, looseness=0.75] (0) to (6.center);
		\draw [in=141, out=0, looseness=0.75] (2.center) to (0);
		\draw [decorate, style=brace edge] (19.center) to (18.center);
		\draw [decorate, style=brace edge] (21.center) to (22.center);
	\end{pgfonlayer}
\end{tikzpicture}
= \ket{+}^{\otimes n}\bra{+}^{\otimes m} + e^{i\alpha}\ket{-}^{\otimes n}\bra{-}^{\otimes m}
\end{equation}
\end{subequations}
where $m$ and $n$ are the numbers of input and output legs, $\alpha \in [0,2\pi)$ is a relative phase, and $\ket{\pm} =(\ket{0}\pm\ket{1})/\sqrt2$. In particular, the familiar right and left Z/X eigenstates (`kets' and `bras') correspond to green/red spiders with only one leg. Diagrams can be composed, with graphical rewrite rules corresponding to tensor contractions, but can also be explicitly evaluated in the Dirac notation. Note that diagrammatic equalities in this section hold up to a global non-zero scalar unless it is given explicitly (\emph{e.g.}~for the logical phase gate, where it is key).

Let us first build the logical DFS$_3$ states, and verify their equivariance property in the ZX language. As discussed in Sec.~\ref{sec:background_DFS} they span the multiplicity space of the total \(J=1/2\) sector, and can be built by coupling the physical spin-1/2s one by one. We will thus use the ZX diagrams for the singlet state, which is a 1-dimensional antisymmetric representation: 
\begin{equation}\label{eq:ZXsinglet}
  \scalebox{1.0}{\begin{tikzpicture}
	\begin{pgfonlayer}{nodelayer}
		\node [sstyle=Z phase dot] (0) at (-0.25, 0.5) {};
		\node [style=Z phase dot] (1) at (-0.25, 0.5) {$\pi$};
		\node [style=X phase dot] (2) at (-0.25, -0.5) {$\pi$};
		\node [style=none] (3) at (0.75, 0.5) {};
		\node [style=none] (4) at (0.75, -0.5) {};
	\end{pgfonlayer}
	\begin{pgfonlayer}{edgelayer}
		\draw [bend right=90, looseness=1.25] (1) to (2);
		\draw (4.center) to (2);
		\draw (1) to (3.center);
	\end{pgfonlayer}
\end{tikzpicture}}
  = \tfrac{1}{\sqrt2}\big(\ket{01}-\ket{10}\big) = \ket{\psi^-}.
\end{equation}
and for the two-qubit symmetric projector $\Pi_{\mathrm{sym}} = \tfrac{1}{2}(I + \mathrm{SWAP})$ \cite{east2026all, BeyondPenroseSpinDiagrams} projecting onto the triplet subspace
\begin{equation}\label{eq:ZXtriplet}
  \scalebox{1.0}{\begin{tikzpicture}
	\begin{pgfonlayer}{nodelayer}
		\node [style=none] (0) at (0, 0.75) {};
		\node [style=none] (1) at (0, -0.75) {};
		\node [style=none] (2) at (-1, 0.5) {};
		\node [style=none] (3) at (-1, -0.5) {};
		\node [style=none] (4) at (1, 0.5) {};
		\node [style=none] (5) at (1, -0.5) {};
	\end{pgfonlayer}
	\begin{pgfonlayer}{edgelayer}
		\draw (2.center) to (4.center);
		\draw (5.center) to (3.center);
		\draw (0.center) to (1.center);
	\end{pgfonlayer}
\end{tikzpicture}} = \Pi_{\mathrm{sym}}.
\end{equation}
The spaces are orthogonal, as can be explicitly verified
\begin{equation}
  \scalebox{1.0}{\begin{tikzpicture}
	\begin{pgfonlayer}{nodelayer}
		\node [style=none] (0) at (-1.5, 0.75) {};
		\node [style=none] (1) at (-1.5, -0.75) {};
		\node [style=none] (2) at (-2, 0.5) {};
		\node [style=none] (3) at (-2, -0.5) {};
		\node [style=none] (4) at (-0.75, 0.5) {};
		\node [style=none] (5) at (-0.75, -0.5) {};
		\node [style=Z phase dot] (6) at (-2.25, 0.5) {};
		\node [style=Z phase dot] (7) at (-2.25, 0.5) {$\pi$};
		\node [style=X phase dot] (8) at (-2.25, -0.5) {$\pi$};
		\node [style=none] (9) at (-2, 0.5) {};
		\node [style=none] (10) at (-2, -0.5) {};
		\node [style=none] (11) at (0, 0) {$=$};
		\node [style=none] (12) at (1, 0) {$0$};
	\end{pgfonlayer}
	\begin{pgfonlayer}{edgelayer}
		\draw (2.center) to (4.center);
		\draw (5.center) to (3.center);
		\draw (0.center) to (1.center);
		\draw [bend right=90, looseness=1.25] (7) to (8);
		\draw (10.center) to (8);
		\draw (7) to (9.center);
	\end{pgfonlayer}
\end{tikzpicture}}.
  \label{eq:singlet_sym_orth}
\end{equation}
Both tensors are $SU(2)$-equivariant: $\Pi_{\mathrm{sym}}$ commutes with $U\otimes U$ and $(U\otimes U)\ket{\psi^-} = \det(U)\ket{\psi^-}$ for arbitrary 1-qubit unitaries $U$. Any diagram assembled from them and plain wires thus commutes with the action of $U^{\otimes n}$ by construction. 

Eqs.~\ref{eq:ZXsinglet},\ref{eq:ZXtriplet} can be thought of as mapping two physical qubits on the right into antisymmetric and symmetric spaces. For the third qubit, in the former case, there is no other symmetry respecting operation we can perform, so the qubit line is simply added. In the latter case we have exactly one non-trivial operation: to form a singlet of the third qubit with one of the (equivalent) legs of the symmetric projector. As easily verified by direct computation, irrespective of the state of the ``dangling wire" on the left, this indeed creates states with total \(J=1/2\). Note that coupling the third qubit with a second $\Pi_{\mathrm{sym}}$ would create a totally symmetric \(J=3/2\) state, which is not a DFS$_3$ logical state. We have thus constructed, up to the ``dangling wires'', two orthogonal \(J=1/2\) states, which can be identified with $\ket{0_L}$ and $\ket{1_L}$.

\begin{equation}\label{eq:dfs_logical1}
   \ket{0_L} = \scalebox{0.9}{\begin{tikzpicture}
	\begin{pgfonlayer}{nodelayer}
		\node [style=Z phase dot] (0) at (-1, 0) {$\pi$};
		\node [style=none] (1) at (1.75, -1.25) {};
		\node [style=none] (2) at (1.75, 0) {};
		\node [style=X phase dot] (3) at (-1, -1.25) {$\pi$};
		\node [style=none] (4) at (-1, 0.75) {};
		\node [style=none] (5) at (1.75, 0.75) {};
		\node [style=label] (6) at (0.5, 1) {};
		\node [style=label] (7) at (0.5, -0.25) {};
		\node [style=none] (8) at (-3, -0.25) {};
	\end{pgfonlayer}
	\begin{pgfonlayer}{edgelayer}
		\draw (0) to (2.center);
		\draw [bend right=90, looseness=1.25] (0) to (3);
		\draw (1.center) to (3);
		\draw (4.center) to (5.center);
		\draw (6) to (7);
		\draw [in=-180, out=0, looseness=1.50] (8.center) to (4.center);
	\end{pgfonlayer}
\end{tikzpicture}}
\end{equation}

\begin{equation}\label{eq:dfs_logical0}
   \ket{1_L} = \scalebox{0.9}{\begin{tikzpicture}
	\begin{pgfonlayer}{nodelayer}
		\node [style=Z phase dot] (0) at (-0.25, 1) {$\pi$};
		\node [style=X phase dot] (1) at (-0.25, -0.25) {$\pi$};
		\node [style=none] (2) at (-2.25, -0.25) {};
		\node [style=none] (3) at (1.25, 1) {};
		\node [style=none] (4) at (1.25, -0.25) {};
		\node [style=none] (5) at (1.25, -1.25) {};
	\end{pgfonlayer}
	\begin{pgfonlayer}{edgelayer}
		\draw (0) to (3.center);
		\draw [bend right=90, looseness=1.25] (0) to (1);
		\draw (1) to (4.center);
		\draw [in=180, out=0, looseness=1.25] (2.center) to (5.center);
	\end{pgfonlayer}
\end{tikzpicture}},
\end{equation}

The ``dangling wire'' is the gauge degree of freedom $\mathcal{H}_G$ in $\mathcal{H}_{J=1/2}\cong \mathcal{H}_L\otimes\mathcal{H}_G$, which we can fix diagrammatically by terminating the wire on the left with a spider. Choosing the red spiders with $0$ and $\pi$ phases we obtain precisely the basis states written in Eq.~\ref{eq:dfs3_basis}, as can be explicitly computed. Note that the gauge qubit cannot be identified with one of the physical qubits.

The DFS invariance of the logical states under collective noise can now be verified diagrammatically: an Euler decomposition of a 1-qubit $SU(2)$  unitary $U = R_Z(a)R_X(b)R_Z(c)$ is written using two-leg $Z$ and $X$ spiders with phases $a,b,c$. Applying  $U^{\otimes 3}$ on the physical qubits and using the ZX identity $\scalebox{0.8}{\begin{tikzpicture}[baseline=(current bounding box.center)]

  \begin{pgfonlayer}{nodelayer}
    \node [style=none] (l0) at (-2.0,0) {};
    \node [style=Z phase dot] (z1) at (-1.2,0) {$\alpha$};
    \node [style=X phase dot] (xpi1) at (-0.2,0) {$\pi$};
    \node [style=none] (l1) at (0.6,0) {};

    \node [style=none] (eq) at (1.6,0) {$\propto$};

    \node [style=none] (r0) at (2.6,0) {};
    \node [style=X phase dot] (xpi2) at (3.4,0) {$\pi$};
    \node [style=Z phase dot] (z2) at (4.4,0) {$-\alpha$};
    \node [style=none] (r1) at (5.2,0) {};
  \end{pgfonlayer}

  \begin{pgfonlayer}{edgelayer}
    \draw (l0.center) -- (z1);
    \draw (z1) -- (xpi1);
    \draw (xpi1) -- (l1.center);

    \draw (r0.center) -- (xpi2);
    \draw (xpi2) -- (z2);
    \draw (z2) -- (r1.center);
  \end{pgfonlayer}
\end{tikzpicture}}$, its colour-dual, and the fact that phases in connected spiders of the same colour add, we see explicitly that it generates an $SU(2)$ action \emph{on the gauge qubit alone}, leaving the logical degree of freedom invariant $U^{\otimes 3}\left(\ket{\psi}_L\otimes\ket{g}_G \right) = \ket{\psi}_L\otimes \left(U_G\ket{g}_G\right)$:

\begin{equation}
    \scalebox{1.0}{\begin{tikzpicture}
	\begin{pgfonlayer}{nodelayer}
		\node [style=Z phase dot] (0) at (-4.25, 1) {$\pi$};
		\node [style=X phase dot] (1) at (-4.25, 0) {$\pi$};
		\node [style=none] (2) at (-6, 0) {};
		\node [style=none] (3) at (-3.5, 1) {};
		\node [style=none] (4) at (-3.5, 0) {};
		\node [style=none] (5) at (-3.5, -1) {};
		\node [style=none] (24) at (0, 0) {$\propto$};
		\node [style=none] (38) at (-1.25, 1) {};
		\node [style=X phase dot] (39) at (-2.75, 1) {$b$};
		\node [style=Z phase dot] (40) at (-3.5, 1) {$a$};
		\node [style=none] (41) at (-1.25, 0) {};
		\node [style=Z phase dot] (42) at (-3.5, 0) {$a$};
		\node [style=X phase dot] (43) at (-2.75, -1) {$b$};
		\node [style=Z phase dot] (44) at (-2, -1) {$c$};
		\node [style=Z phase dot] (45) at (-2, 0) {$c$};
		\node [style=X phase dot] (46) at (-2.75, 0) {$b$};
		\node [style=Z phase dot] (47) at (-2, 1) {$c$};
		\node [style=none] (48) at (-1.25, -1) {};
		\node [style=Z phase dot] (49) at (-3.5, -1) {$a$};
		\node [style=Z phase dot] (50) at (4.75, 1) {$\pi$};
		\node [style=X phase dot] (51) at (4.75, 0) {$\pi$};
		\node [style=none] (52) at (3.25, 0) {};
		\node [style=none] (53) at (5.5, 1) {};
		\node [style=none] (54) at (5.5, 0) {};
		\node [style=none] (55) at (5.5, -1) {};
		\node [style=none] (58) at (5.5, 1) {};
		\node [style=none] (60) at (5.5, 0) {};
		\node [style=none] (68) at (1.25, 0) {};
		\node [style=X phase dot] (69) at (2.5, 0) {$b$};
		\node [style=Z phase dot] (70) at (1.75, 0) {$a$};
		\node [style=Z phase dot] (71) at (3.25, 0) {$c$};
	\end{pgfonlayer}
	\begin{pgfonlayer}{edgelayer}
		\draw (0) to (3.center);
		\draw [bend right=90, looseness=1.25] (0) to (1);
		\draw (1) to (4.center);
		\draw [in=180, out=0, looseness=1.25] (2.center) to (5.center);
		\draw (39) to (40);
		\draw (41.center) to (45);
		\draw (43) to (44);
		\draw (46) to (42);
		\draw (46) to (45);
		\draw (47) to (39);
		\draw (47) to (38.center);
		\draw (48.center) to (44);
		\draw (49) to (43);
		\draw (50) to (53.center);
		\draw [bend right=90, looseness=1.25] (50) to (51);
		\draw (51) to (54.center);
		\draw [in=180, out=0, looseness=1.25] (52.center) to (55.center);
		\draw (69) to (70);
		\draw (71) to (69);
		\draw (70) to (68.center);
	\end{pgfonlayer}
\end{tikzpicture}}
\end{equation}
\begin{equation}
    \scalebox{1.0}{\begin{tikzpicture}
	\begin{pgfonlayer}{nodelayer}
		\node [style=none] (1) at (-1, 0.75) {};
		\node [style=none] (2) at (-7, -0.25) {};
		\node [style=X phase dot] (3) at (-2.5, 0.75) {$b$};
		\node [style=Z phase dot] (4) at (-3.25, 0.75) {$a$};
		\node [style=none] (5) at (-1, 0) {};
		\node [style=Z phase dot] (6) at (-5.25, 0) {$\pi$};
		\node [style=Z phase dot] (7) at (-3.25, 0) {$a$};
		\node [style=X phase dot] (8) at (-2.5, -1.25) {$b$};
		\node [style=label] (9) at (-4.25, 1) {};
		\node [style=label] (10) at (-4.25, -0.25) {};
		\node [style=Z phase dot] (11) at (-1.75, -1.25) {$c$};
		\node [style=Z phase dot] (12) at (-1.75, 0) {$c$};
		\node [style=none] (13) at (-5.25, 0.75) {};
		\node [style=X phase dot] (14) at (-2.5, 0) {$b$};
		\node [style=Z phase dot] (15) at (-1.75, 0.75) {$c$};
		\node [style=X phase dot] (16) at (-5.25, -1.25) {$\pi$};
		\node [style=none] (17) at (-1, -1.25) {};
		\node [style=Z phase dot] (18) at (-3.25, -1.25) {$a$};
		\node [style=none] (19) at (0, 0) {$\propto$};
		\node [style=none] (20) at (6.75, 1) {};
		\node [style=none] (21) at (3.5, 0) {};
		\node [style=none] (24) at (6.75, 0.25) {};
		\node [style=Z phase dot] (25) at (5, 0.25) {$\pi$};
		\node [style=label] (28) at (6, 1.25) {};
		\node [style=label] (29) at (6, 0) {};
		\node [style=none] (32) at (5, 1) {};
		\node [style=X phase dot] (35) at (5, -1) {$\pi$};
		\node [style=none] (36) at (6.75, -1) {};
		\node [style=none] (38) at (1, 0) {};
		\node [style=X phase dot] (39) at (2.25, 0) {$b$};
		\node [style=Z phase dot] (40) at (1.5, 0) {$a$};
		\node [style=Z phase dot] (41) at (3, 0) {$c$};
	\end{pgfonlayer}
	\begin{pgfonlayer}{edgelayer}
		\draw (3) to (4);
		\draw (4) to (13.center);
		\draw (5.center) to (12);
		\draw (6) to (7);
		\draw (8) to (11);
		\draw (9) to (10);
		\draw (14) to (7);
		\draw (14) to (12);
		\draw (15) to (3);
		\draw (15) to (1.center);
		\draw [bend left=90, looseness=1.50] (16) to (6);
		\draw (16) to (18);
		\draw (17.center) to (11);
		\draw (18) to (8);
		\draw [in=0, out=180] (13.center) to (2.center);
		\draw (28) to (29);
		\draw [bend left=90, looseness=1.75] (35) to (25);
		\draw [in=0, out=180] (32.center) to (21.center);
		\draw (39) to (40);
		\draw (41) to (39);
		\draw (20.center) to (32.center);
		\draw (25) to (24.center);
		\draw (36.center) to (35);
		\draw (21.center) to (41);
		\draw (40) to (38.center);
	\end{pgfonlayer}
\end{tikzpicture}}
\end{equation}

As the logical states in Eqs.~\ref{eq:dfs_logical0},\ref{eq:dfs_logical1} are distinguished by orthogonal projectors to the symmetric/antisymmetric sector on one pair of qubits, a logical $Z$-rotation is, up to a global phase, a relative phase between the two projectors, with the remaining qubit spectating:
\begin{equation}
  R_Z^{(L)}(\phi)\otimes I_G
  \;\cong\;
  \big(\Pi_{\mathrm{sym}} + e^{i\phi}\,\Pi_{\mathrm{sing}}\big)_{12}\otimes I_3
  \;=\; e^{i\phi\,\Pi_{\mathrm{sing}}}\big|_{12}\otimes I_3,
  \label{eq:rzl_operator_identity}
\end{equation}
where $\Pi_{\mathrm{sing}}=\ket{\psi^-}\!\bra{\psi^-}=I-\Pi_{\mathrm{sym}}$.
This operator is equivalent to the following ZX diagram
\cite{BeyondPenroseSpinDiagrams}:
\begin{equation}
  \scalebox{0.9}{\begin{tikzpicture}
	\begin{pgfonlayer}{nodelayer}
		\node [style=none] (0) at (-3.5, 2.75) {};
		\node [style=none] (1) at (-3.5, 0.75) {};
		\node [style=Z dot] (2) at (1.75, 2.75) {};
		\node [style=X dot] (3) at (1.75, 0.75) {};
		\node [style=hadamard] (4) at (0.75, 2.75) {};
		\node [style=Z dot] (6) at (-0.25, 0.75) {};
		\node [style=Z dot] (7) at (-2.25, 2.75) {};
		\node [style=Z dot] (8) at (-0.25, 2.75) {};
		\node [style=hadamard] (9) at (-1.25, 2.75) {};
		\node [style=X dot] (12) at (-2.25, 0.75) {};
		\node [style=hadamard] (13) at (-0.25, 1.75) {$\phi$};
		\node [style=none] (14) at (3, 2.75) {};
		\node [style=none] (15) at (3, 0.75) {};
		\node [style=none] (16) at (-4.75, -0.75) {$\,=$};
		\node [style=Z phase dot] (17) at (-0.75, -0.25) {$\pi$};
		\node [style=X phase dot] (18) at (-0.75, -1.25) {$\pi$};
		\node [style=none] (19) at (0, -0.25) {};
		\node [style=none] (20) at (0, -1.25) {};
		\node [style=none] (21) at (0, -0.25) {};
		\node [style=none] (22) at (0, -1.25) {};
		\node [style=none] (23) at (3.75, -0.25) {};
		\node [style=none] (24) at (3.75, -1.25) {};
		\node [style=none] (25) at (1.75, -1.25) {};
		\node [style=label] (26) at (2.75, 0) {};
		\node [style=label] (27) at (2.75, -1.5) {};
		\node [style=none] (28) at (1.75, -0.25) {};
		\node [style=Z phase dot] (29) at (-2, -0.25) {$\pi$};
		\node [style=X phase dot] (30) at (-2, -1.25) {$\pi$};
		\node [style=none] (31) at (-2.75, -0.25) {};
		\node [style=none] (32) at (-2.75, -1.25) {};
		\node [style=none] (33) at (-2.75, -0.25) {};
		\node [style=none] (34) at (-2.75, -1.25) {};
		\node [style=none] (35) at (0.75, -0.75) {$\,+$};
		\node [style=none] (36) at (-3.5, -0.75) {$\frac{e^{i\phi}}{2}$};
	\end{pgfonlayer}
	\begin{pgfonlayer}{edgelayer}
		\draw (7) to (12);
		\draw (9) to (7);
		\draw (7) to (0.center);
		\draw (1.center) to (12);
		\draw (12) to (6);
		\draw (6) to (13);
		\draw (6) to (3);
		\draw (3) to (2);
		\draw (2) to (4);
		\draw (4) to (8);
		\draw (8) to (13);
		\draw (8) to (9);
		\draw (14.center) to (2);
		\draw (3) to (15.center);
		\draw (17) to (19.center);
		\draw [bend right=90, looseness=1.25] (17) to (18);
		\draw (18) to (20.center);
		\draw (26) to (27);
		\draw (23.center) to (28.center);
		\draw (25.center) to (24.center);
		\draw (29) to (31.center);
		\draw [bend left=90, looseness=1.25] (29) to (30);
		\draw (30) to (32.center);
	\end{pgfonlayer}
\end{tikzpicture}}
  \label{eq:rz_zx_gadget}
\end{equation}
where the unlabelled yellow boxes are Hadamard gates, and the $\phi$-labelled one is defined in Eq.~\ref{eq:hbox_definition}. In fact, all of the individual elements appearing in the ZX diagram have a direct translation to the gate language \cite{vandewetering2020zx_working_scientist,KissingerWeteringPicturingQuantumSoftwarePreprint}: the phase box is a controlled-phase gate and the red/green spider bridge between the qubits is a CNOT. From this, a complete circuit Fig.~\ref{fig:bell_phase_gadget_circuit}, with its structure of inverse-Bell basis change and controlled rotation followed by Bell basis change, follows immediately. The action of the ZX diagram can also be verified by explicitly contracting the tensors with the logical states according to the ZX calculus rules.
Equation \ref{eq:rzl_operator_identity} makes the theoretical connections drawn in Sec.~\ref{sec:log_ops_equiv} obvious: as $\Pi_{\mathrm{sing}}$ is also the Heisenberg exchange projector this justifies the analog $R_Z^{(L)}(\phi)$ implementation using physical exchange interactions \cite{divincenzo2000exchange,fongwandzura2011}, and the logical operator also coincides with the 2-qubit $SU(2)$-equivariant gate of Ref.~\cite{east2026all}, which is why we denote it by $U_{\mathrm{SU}(2)}(\phi)$ below.\\

The same logic of applying a relative phase between spin sectors extends to entangling gates. To apply a phase
conditioned on the joint logical state $\ket{11}_L$ of two DFS$_3$ blocks it suffices, by Eq.~\ref{eq:singlet_sym_orth}, to test for the singlet 
on the initial pair of physical qubits in each block. Neither the gauge wires nor the remaining physical qubits need to be considered. In a diagrammatic form the logical gate
\begin{equation}
CZ^{(L)} \equiv I - 2\,|11\rangle\!\langle 11|_L
\label{eq:cz00_def_zx}
\end{equation}
becomes a single phase gadget attached to the two pairs of physical qubits in question
\begin{equation}
  \scalebox{1.0}{\begin{tikzpicture}
	\begin{pgfonlayer}{nodelayer}
		\node [style=none] (0) at (-2.25, 1.75) {};
		\node [style=none] (1) at (-2.25, 0.5) {};
		\node [style=Z dot] (2) at (-1.5, 1.75) {};
		\node [style=X dot] (3) at (-1.5, 0.5) {};
		\node [style=Z dot] (4) at (0.5, 1.75) {};
		\node [style=Z dot] (5) at (-0.5, 0.5) {};
		\node [style=none] (6) at (-2.25, 1.75) {};
		\node [style=Z dot] (7) at (1.5, 1.75) {};
		\node [style=X dot] (8) at (1.5, 0.5) {};
		\node [style=hadamard] (9) at (-1, 1.75) {};
		\node [style=hadamard] (10) at (1, 1.75) {};
		\node [style=none] (11) at (2.25, 1.75) {};
		\node [style=none] (12) at (2.25, 0.5) {};
		\node [style=none] (13) at (-2.25, -0.5) {};
		\node [style=none] (14) at (-2.25, -1.75) {};
		\node [style=Z dot] (15) at (-1.5, -0.5) {};
		\node [style=X dot] (16) at (-1.5, -1.75) {};
		\node [style=Z dot] (17) at (-0.5, -0.5) {};
		\node [style=Z dot] (18) at (0.5, -1.75) {};
		\node [style=none] (19) at (-2.25, -0.5) {};
		\node [style=Z dot] (20) at (1.5, -0.5) {};
		\node [style=X dot] (21) at (1.5, -1.75) {};
		\node [style=hadamard] (22) at (-1, -0.5) {};
		\node [style=hadamard] (23) at (1, -0.5) {};
		\node [style=none] (24) at (2.25, -0.5) {};
		\node [style=none] (25) at (2.25, -1.75) {};
		\node [style=hadamard] (26) at (0.5, 0) {$\theta$};
	\end{pgfonlayer}
	\begin{pgfonlayer}{edgelayer}
		\draw (2) to (3);
		\draw (2) to (6.center);
		\draw (4) to (2);
		\draw (5) to (3);
		\draw (7) to (8);
		\draw (10) to (7);
		\draw (7) to (11.center);
		\draw (12.center) to (8);
		\draw (15) to (16);
		\draw (15) to (19.center);
		\draw (17) to (15);
		\draw (18) to (16);
		\draw (20) to (21);
		\draw (23) to (20);
		\draw (20) to (24.center);
		\draw (25.center) to (21);
		\draw (4) to (26);
		\draw (5) to (26);
		\draw (17) to (26);
		\draw (17) to (23);
		\draw (21) to (18);
		\draw (16) to (14.center);
		\draw (1.center) to (3);
		\draw (5) to (8);
		\draw (10) to (4);
		\draw (26) to (18);
	\end{pgfonlayer}
\end{tikzpicture}}
  \label{eq:crzl_zx}
\end{equation}
with $\theta=\pi$. Moreover, a general $\theta$ gives the controlled rotation
$CP^{(L)}(\theta)$ at no extra cost. As the phase gadget is equivalent to a multi-controlled phase gate, this yields precisely the circuit described in
Sec.~\ref{sec:log_ops_equiv}: an inverse Bell basis change of
both pairs of physical qubits into the computational basis, a multi-controlled phase, and the basis change undone, with the gauge wires spectating. Note that nothing in Eq.~\ref{eq:crzl_zx} is special to two blocks, a $k$-logical-qubit controlled phase $C^{k-1}Z^{(L)}$ is obtained by attaching the same H-box to $k$-spin sector subsets of the DFS$_3$ qubits so the entire family of multi-controlled logical phases can be constructed.

\subsection{Logical operations from symmetry-equivariant QML}
\label{sec:log_ops_QML}

Exact expressions for arbitrary logical gates are not trivially derived, or they may result in deep circuits on digital QPUs. On the other hand, standard variational compilation using \emph{e.g.}~a ``hardware efficient $SU(2)$" Ansatz yields low logical gate fidelities at shallow depths, as it breaks the collective-$SU(2)$ invariance of DFS$_3$.

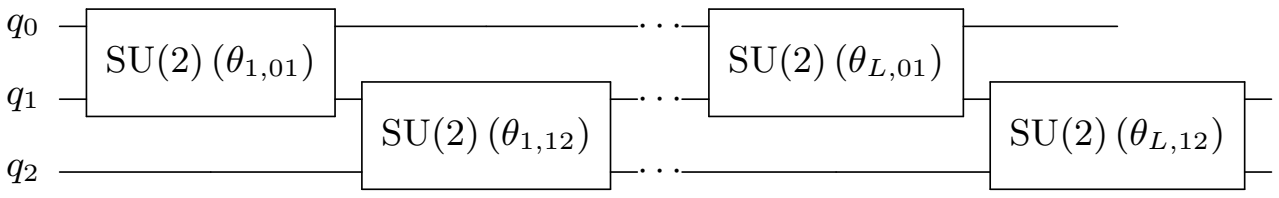
\begin{figure}[h]
  \centering
  {\small
  \[
  \scalebox{0.78}{$\Qcircuit @C=0.7em @R=1.0em {
  \lstick{q_0} & \multigate{1}{\SUtwoGate{\theta_{1,01}}} & \qw & \push{\cdots} \qw & \multigate{1}{\SUtwoGate{\theta_{L,01}}} & \qw \\
  \lstick{q_1} & \ghost{\SUtwoGate{\theta_{1,01}}}        & \multigate{1}{\SUtwoGate{\theta_{1,12}}} & \push{\cdots} \qw & \ghost{\SUtwoGate{\theta_{L,01}}}        & \multigate{1}{\SUtwoGate{\theta_{L,12}}} & \qw \\
  \lstick{q_2} & \qw                                     & \ghost{\SUtwoGate{\theta_{1,12}}}        & \push{\cdots} \qw & \qw                                     & \ghost{\SUtwoGate{\theta_{L,12}}}        & \qw
  }$}
  \]
  }
  \caption{SU(2)-equivariant brick-wall Ansatz (here, on the example of three physical qubits). Each Ansatz layer $l=1\,\ldots, L$ applies elementary 2-qubit parametrised equivariant gates between all neighbouring physical qubits.}
  \label{fig:su2_ansatz_family}
\end{figure}

Here, taking advantage of the fact that any DFS$_3$ logical operator must necessarily be a $SU(2)$-equivariant map (see Sec.~\ref{sec:log_ops_equiv}) we demonstrate that essentially exact logical operators can be obtained variationally using \emph{symmetry-equivariant} QML.
Specifically, we exploit the fact that the most general $SU(2)$-equivariant 2-qubit map is given by the parametrised circuit denoted by $U_{\mathrm{SU}(2)}(\phi)$ in Fig.~\ref{fig:bell_phase_gadget_circuit} \cite{east2026all}. We build parametrised local multiqubit Ansaetze, $SU(2)$-equivariant by construction, by composing $L$ layers of differently arranged 2-qubit equivariant gates. Here, we will use a dense brick-wall type arrangement, where each Ansatz layer $l$ contains an equivariant gate between all nearest neighbours. For a single logical DFS$_3$ qubit on 3 physical qubits the Ansatz has the form (see Fig.~\ref{fig:su2_ansatz_family}):
\[
U(\bm{\theta}) = \prod_{\ell=1}^{L}
U_{\mathrm{SU2}}(\theta_{\ell,01})_{(q_0,q_1)}\,U_{\mathrm{SU2}}(\theta_{\ell,12})_{(q_1,q_2)},
\]
where $\theta_{l,ij}$ is the parameter of the equivariant 2-qubit gate in layer $l$ acting on the physical qubits $q_i$ and $q_j$. The $2L$ Ansatz parameters are collectively denoted by $\bm{\theta}$.

The approximate compilation procedure for a DFS$_3$ logical gate is then a quantum machine learning problem with an equivariant ansatz $U(\bm{\theta})$. The cost function is the average infidelity of the gate over a set of states spanning both the logical and gauge degrees of freedom:
\begin{equation}
  \mathcal{L}(\bm{\theta})
  = 1 - \frac{1}{N}\sum_{k=1}^N \left|\langle t_k|U(\bm{\theta})|v_k\rangle\right|^2,
  \label{eq:ml_cost}
\end{equation}
where $|v_k\rangle,|t_k\rangle$ are input-target pairs for the gate action. For a 1-qubit logical gate we used $N=16$ input--target pairs in training. To minimize the physical gate depth we also used a retraining procedure, with fewer elementary 2-qubit equivariant blocks (incomplete layers). Details of the training procedure are given in Appendix \ref{app:gate_compilation}. 

In Table~\ref{tab:xh_ansatz_comparison_1col_same_reps} we compare the results of the approximate compilation of the logical $X^{(L)}$ and $H^{(L)}$ gates, using the equivariant (denoted by ``SU(2)") and the standard hardware efficient SU(2) Ansatz (``HardEff"), for different Ansatz depths. For the equivariant procedure already three blocks, with a physical 2-qubit native gate depth of only 9, reach an accuracy of almost $10^{-9}$. In contrast, the generic hardware efficient Ansatz requires a depth of 12 to reach $10^{-2}$ and a depth of 22 to reach $10^{-3}$ accuracy.



Equivariant compilation can equally be used for multiqubit gates. For example, we can obtain an efficient logical $CNOT$ gate. Towards this end, as a first step, let us write it in terms of logical Hadamard and CZ gates:
\begin{equation}
\mathrm{CNOT} = (I\otimes H)\;CZ\;(I\otimes H).
\label{eq:cnotl_sandwich_def}
\end{equation}
Using logical Hadamard gates compiled with a depth-3 SU(2)-equivariant ansatz in Eq.~\ref{eq:cnotl_sandwich_def}, we obtain a logical CNOT with a codespace process infidelity of $1-F<10^{-14}$ (unit fidelity to numerical precision, with leakage out of the codespace below $10^{-14}$)
 with a compiled circuit requiring 37~CX, and 141 total native gates (Table~\ref{tab:gate_counts_depths-2q}).


\begin{table}[t]
  \centering
  \footnotesize
  \setlength{\tabcolsep}{3pt}
  \caption{Symmetry equivariant vs.~generic approximate compilation: We compare the fidelity and the 2-qubit depth (measured in the native gate set of IBM Boston) of variational compilation of the $X^{(L)}$ and $H^{(L)}$ DFS$_3$ logical gates using our SU(2)-equivariant and the standard Qiskit ``hardware-efficient SU(2)'' ansätze. Equivariant compilation reaches an accuracy of almost $10^{-9}$ with a physical  two-qubit gate depth of 9, while the standard approach requires larger depths to achieve comparable accuracy. The fidelity measured is the mean noiseless state fidelity over the 16 training pairs, with $U^{(L)}\otimes I_G$ as the target map.}
  \label{tab:xh_ansatz_comparison_1col_same_reps}
  \begin{tabular}{@{}llccc@{}}
  \toprule
  Gate & Ansatz & Blocks / reps & 2Q depth & Avg fidelity \\
  \midrule
  $X^{(L)}$ & SU2     & 2  & 6  & 0.874999998535 \\
  $X^{(L)}$ & SU2     & 3  & 9  & 0.999999998000 \\
  $X^{(L)}$ & SU2     & 4  & 12 & 0.999999997486 \\
  $X^{(L)}$ & HardEff & 6  & 12 & 0.997114452843 \\
  $X^{(L)}$ & HardEff & 11 & 22 & 0.999566017411 \\
  \midrule
  $H^{(L)}$ & SU2     & 1  & 3  & 0.933012701083 \\
  $H^{(L)}$ & SU2     & 3  & 9  & 0.999999998000 \\
  $H^{(L)}$ & SU2     & 4  & 12 & 0.999999997049 \\
  $H^{(L)}$ & HardEff & 6  & 12 & 0.983962601632 \\
  $H^{(L)}$ & HardEff & 11 & 22 & 0.999700431656 \\
  \bottomrule
  \end{tabular}
  \normalsize
\end{table}

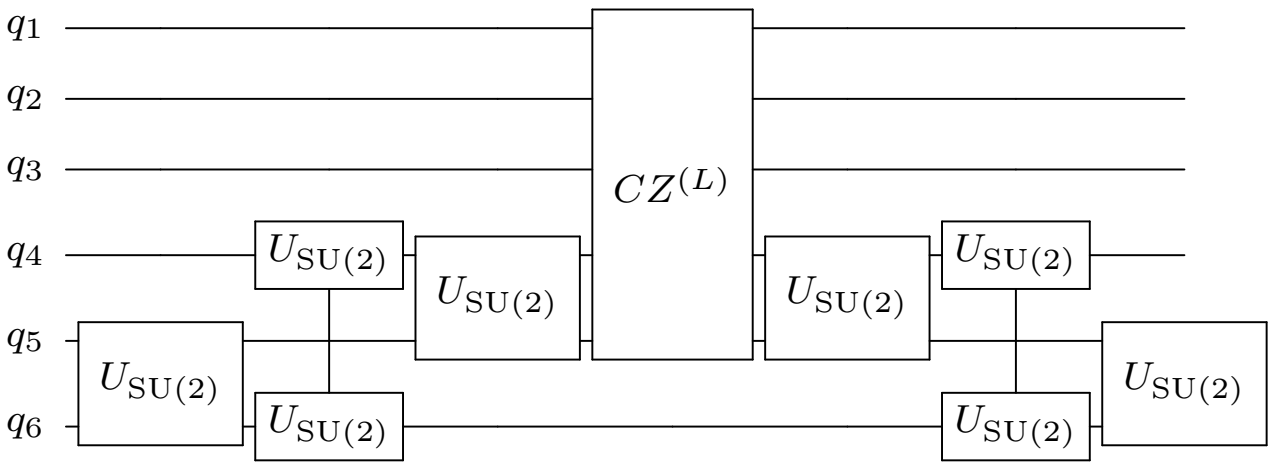
\begin{figure}[h]
\centering
{\footnotesize
\[
\scalebox{0.92}{$\Qcircuit @C=0.3em @R=0.8em {
\lstick{q_1} & \qw & \qw & \qw & \multigate{4}{CZ^{(L)}} & \qw & \qw & \qw \\
\lstick{q_2} & \qw & \qw & \qw & \ghost{CZ^{(L)}} & \qw & \qw & \qw \\
\lstick{q_3} & \qw & \qw & \qw & \ghost{CZ^{(L)}} & \qw & \qw & \qw \\
\lstick{q_4} & \qw & \gate{U_{\mathrm{SU}(2)}}\qwx[2] & \multigate{1}{U_{\mathrm{SU}(2)}} & \ghost{CZ^{(L)}} & \multigate{1}{U_{\mathrm{SU}(2)}} & \gate{U_{\mathrm{SU}(2)}}\qwx[2] & \qw \\
\lstick{q_5} & \multigate{1}{U_{\mathrm{SU}(2)}} & \qw & \ghost{U_{\mathrm{SU}(2)}} & \ghost{CZ^{(L)}} & \ghost{U_{\mathrm{SU}(2)}} & \qw & \multigate{1}{U_{\mathrm{SU}(2)}} \\
\lstick{q_6} & \ghost{U_{\mathrm{SU}(2)}} & \gate{U_{\mathrm{SU}(2)}} & \qw & \qw & \qw & \gate{U_{\mathrm{SU}(2)}} & \ghost{U_{\mathrm{SU}(2)}}
}$}
\]
}
\caption{SU(2)-equivariant approximate compilation of $\mathrm{CNOT}^{(L)}$. The Ansatz follows Eq.~\ref{eq:cnotl_sandwich_def}: we place parametrised SU(2)-equivariant blocks acting on all three pairs of physical qubits in the second logical qubit (where the logical Hadamard in Eq.~\ref{eq:cnotl_sandwich_def} acts). The ansatz compiles to 31 native CX gates (this uses cancellation of physical gates between some ansatz blocks) and reaches the $\mathrm{CNOT}^{(L)}$ target with process infidelity $1-F<10^{-14}$ on the two-block codespace.}

\label{fig:cnotl_3axis_sandwich}
\end{figure}

In the second step the compiled circuit depth can be reduced. Instead of using individual pre-compiled $H^{(L)}$ gates, we train a circuit to obtain $\mathrm{CNOT}^{(L)}$ as a single map. The structure of the Ansatz, following Eq.~\ref{eq:cnotl_sandwich_def}, is shown in Fig.~\ref{fig:cnotl_3axis_sandwich}: we sandwich the logical $CZ^{(L)}$ derived exactly with parametrised SU(2)-equivariant blocks on the physical qubits corresponding to the second logical qubit. With this approach we achieve unit fidelity to numerical precision ($1-F<10^{-14}$, codespace leakage $<10^{-14}$)
 using 31~CX and 118 total native gates, six 2-qubit gates fewer than using pre-compiled logical Hadamards.
For comparison, the logically equivalent pulse-based Fong-Wandzura entangling map \cite{fongwandzura2011,cao2025jenga} requires 36 CX when compiling to digital gates in Qiskit.


\begin{table}[t]
  \centering
  \small
  \setlength{\tabcolsep}{6pt}
  \caption{Compact transpiled costs for compiled primitives in a CX-native basis (e.g.\ \texttt{sx}, \texttt{rz}, \texttt{cx}). We report (i) the number of two-qubit gates (\#CX) and (ii) the total gate count (1Q+2Q) in the basis (\texttt{sx}, \texttt{rz}, \texttt{x}, \texttt{cx}) after transpilation (optimization level $3$; no routing).}
  \label{tab:gate_counts_depths-2q}
  \begin{tabular}{@{}lrr@{}}
  \toprule
  Block & \#CX & Total gates \\
  \midrule
  DFS$_3$ Encoder              & 4  & 17 \\
  DFS$_3$ Decoder              & 4  & 21 \\
  \midrule
  $R_Z^{(L)}(\phi)$ (3q)              & 3  & 17 \\
  $H^{(L)}$ (learned, 3-block brickwork)  & 9  & 41 \\
  $X^{(L)}$ (learned, 3-block brickwork)  & 9  & 44 \\
  \midrule
  $CZ^{(L)}$ (DFS, 6q)           & 17 & 48 \\
  $CZ^{(L)}$ (DE-DFS, 6q)            & 17 & 71 \\
  \midrule
  $\mathrm{CNOT}^{(L)}$ ($H^{(L)}$ sandwich, 6q)   & 37 & 141 \\
  $\mathrm{CNOT}^{(L)}$ (3-axis sandwich, 6q)  & 31 & 118 \\
  \bottomrule
  \end{tabular}

  \vspace{0.35em}
  \footnotesize
  \textit{Note:} Although $U_{\mathrm{dec}}=U_{\mathrm{enc}}^\dagger$ at the logical level \cite{lidar_whaley_dfs}, transpiled depth and gate counts can differ due to local cancellations against surrounding preparation, measurement and basis-change gates.
  \normalsize
\end{table}

\section{QPU benchmarking}
\label{sec:QPU_exp}

We test the practical performance of the DFS encoded computation, and in particular of the derived logical gates, on the IBM Heron R2 processor. The experiments comprise basic memory retention, single- and two-logical-qubit gate benchmarks, and cluster-state stabiliser measurements on 20 and 35 logical qubits (60 and 105 encoding qubits). The gate tests are constructed to mimic a realistic situation in which the gate is applied mid-computation to a stored logical state, rather than in isolation. We systematically run the same logical experiments in a number of different encoding and noise suppression settings: on raw unmitigated physical qubits (labelled Physical in the figures); the same physical qubits with XY4 dynamical decoupling (Physical + DD); the encoded DFS$_3$ logical qubits (DFS); and the encoded qubits with the SWAP-based dynamical decoupling that symmetrises the single-qubit noise (DFS + DD). For the encoded runs we also report the effect of postselecting on the gauge qubit, marked + PS in the figures. 

Our main observations, described in detail below, are that on real hardware DFS encoding supplemented with a swap-based DD symmetrization of noise is competitive or improves upon using raw physical qubits and dynamical decoupling. In the memory and logical gate experiments raw physical qubit results are surpassed when using post-selection, while in the multi-qubit cluster state benchmark superior fidelity is achieved even without post-selection. In all cases, DFS without DD underperforms, highlighting the importance of tailoring the otherwise non-symmetric device noise.

\subsection{Memory retention}
\label{sec:QPU_exp_memory}

We begin with a basic logical memory experiment, in which a state is supplied on one of the input qubits, encoded in a DFS, held in an encoded form for a period of time, and decoded again. With no logical gates applied, we use this test to investigate the effects of noise symmetrisation and post-selection on DFS performance on hardware. The reported fidelity $F$ is the probability of recovering the input state at the end of that sequence, averaged over input states. We used ten Haar-random single-qubit input states, drawn once per experiment by applying a Haar-random $SU(2)$ unitary to $\ket{0}$. Each input state is run simultaneously on ten non-overlapping three-qubit chains of the device with $1024$ shots per circuit, and the reported value is the mean over states and chains, with the standard error across states as the uncertainty. Time is measured using the hardware backend's scheduled makespan, and includes all the encoding and decoding operations, delays, as well as dynamical decoupling sequences.

\begin{figure}[t]
  \centering
  \includefile{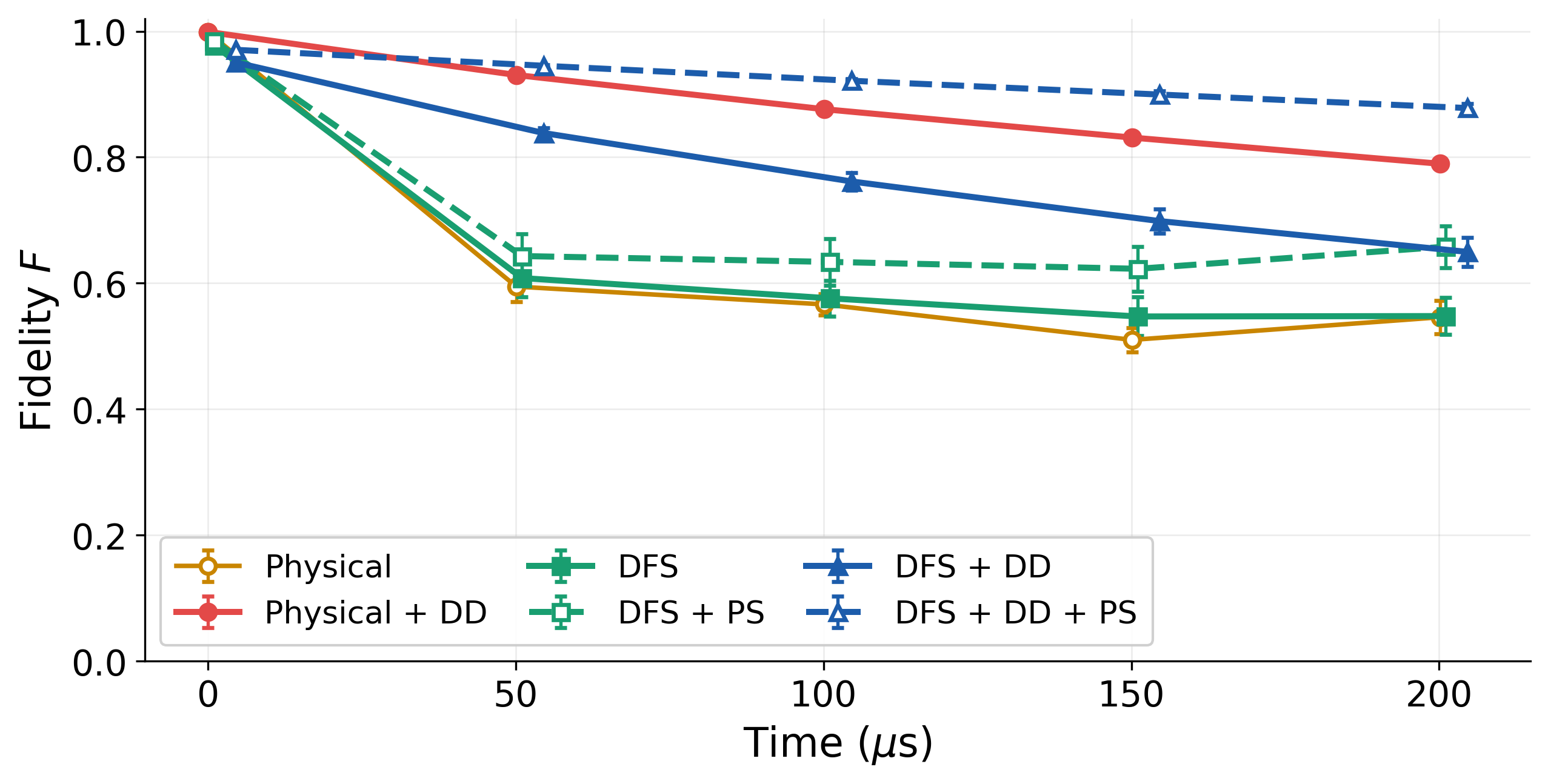}{0.98\columnwidth}
  \caption{\textbf{Encoded memory retention on QPU:} The fidelity of a single-qubit quantum state as a function of time using either a physical qubit, or a logical DFS state on the IBM Heron R2 device. We compare the effect of noise-symmetrizing dynamical decoupling (DD) and post-selection (PS). At longer times DFS using SWAP-based DD and post-selection on the gauge qubits outperforms physical qubits with XY4 DD.
  Postselection overhead is given in Table~\ref{tab:kept}. }
  \label{fig:mem_main_prx}
\end{figure}

Fig.\ref{fig:mem_main_prx} shows the results of QPU execution. The DFS encoded logical qubit, with noise symmetrised using the SWAP-DD sequence and a post-selection applied on the state of the gauge qubit, outperforms the physical qubit supplemented with an XY4 decoupling sequence. Without post-selection DFS+DD, however, decays faster than the physical qubit+DD. Furthermore, in the absence of dynamical decoupling the DFS encoded logical qubit decays rapidly, reflecting the non-symmetric nature of the QPU noise against which the DFS offers no protection while requiring additional gates and qubits. This highlights the importance of applying noise symmetrisation.


\begin{figure*}[th]
  \centering
  \begin{subfigure}[t]{0.49\textwidth}
    \centering
    \includefile{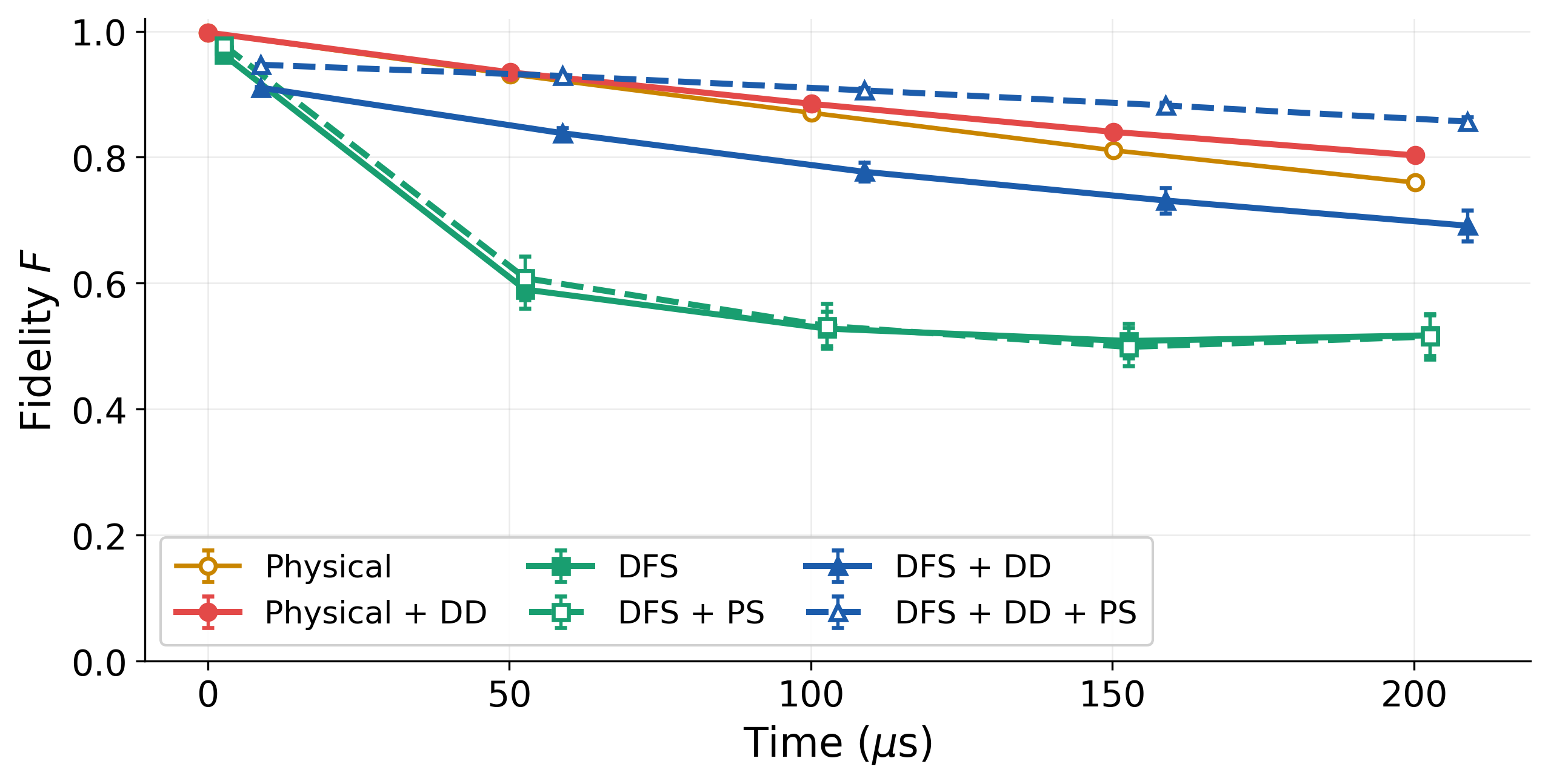}{\linewidth}
  \end{subfigure}\hfill
  \begin{subfigure}[t]{0.49\textwidth}
    \centering
    \includefile{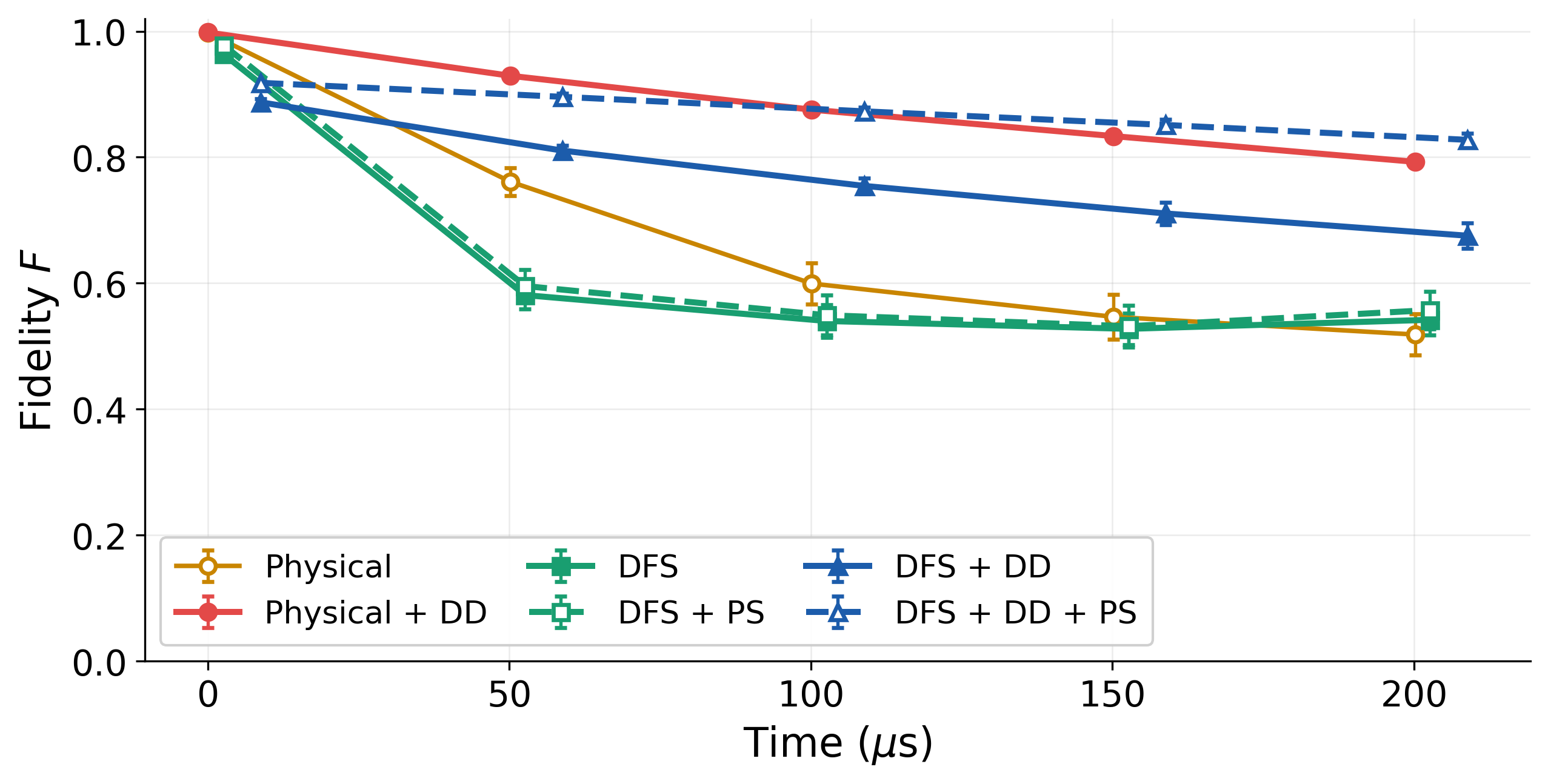}{\linewidth}
  \end{subfigure}

  \caption{\textbf{Fidelity of learnt SU(2)-equivariant single-qubit gates on QPU.} The logical gate, learnt using an SU(2)-equivariant Ansatz, is applied in the middle of an idling time interval of varying duration, simulating its application as a part of a wider logical circuit. \textbf{(Left)} the logical $X^{(L)}$ gate. \textbf{(Right)} the logical $H^{(L)}$ gate. We compare the application of Dynamical Decoupling (DD) and gauge-qubit postselection (PS), whose overheads are given in Table~\ref{tab:kept}. At longer times operations on DFS with SWAP-based DD and PS outperform those on physical qubits with XY4 dynamical decoupling.}
  \label{fig:xh_main_prx}
\end{figure*}

\subsection{Single and two-qubit logical gates}
\label{sec:results_singlequbit}\label{sec:QPU_exp_logops}

The focus of our work is on encoded logical computations. To this end, we benchmark the derived logical 1- and 2-qubit gates using a protocol designed to be reminiscent of their usage as a part of a larger logical computation. Specifically, we consider a scenario in which the logical gate is applied to an encoded state, which has been held in memory for a period of time, and which will be further held in memory until possibly the next logical operation is performed. We evaluate the fidelity of the state decoded just prior to this point, to which the inverse (physical) gate is applied.

\begin{figure}[t]
  \centering
  \includefile{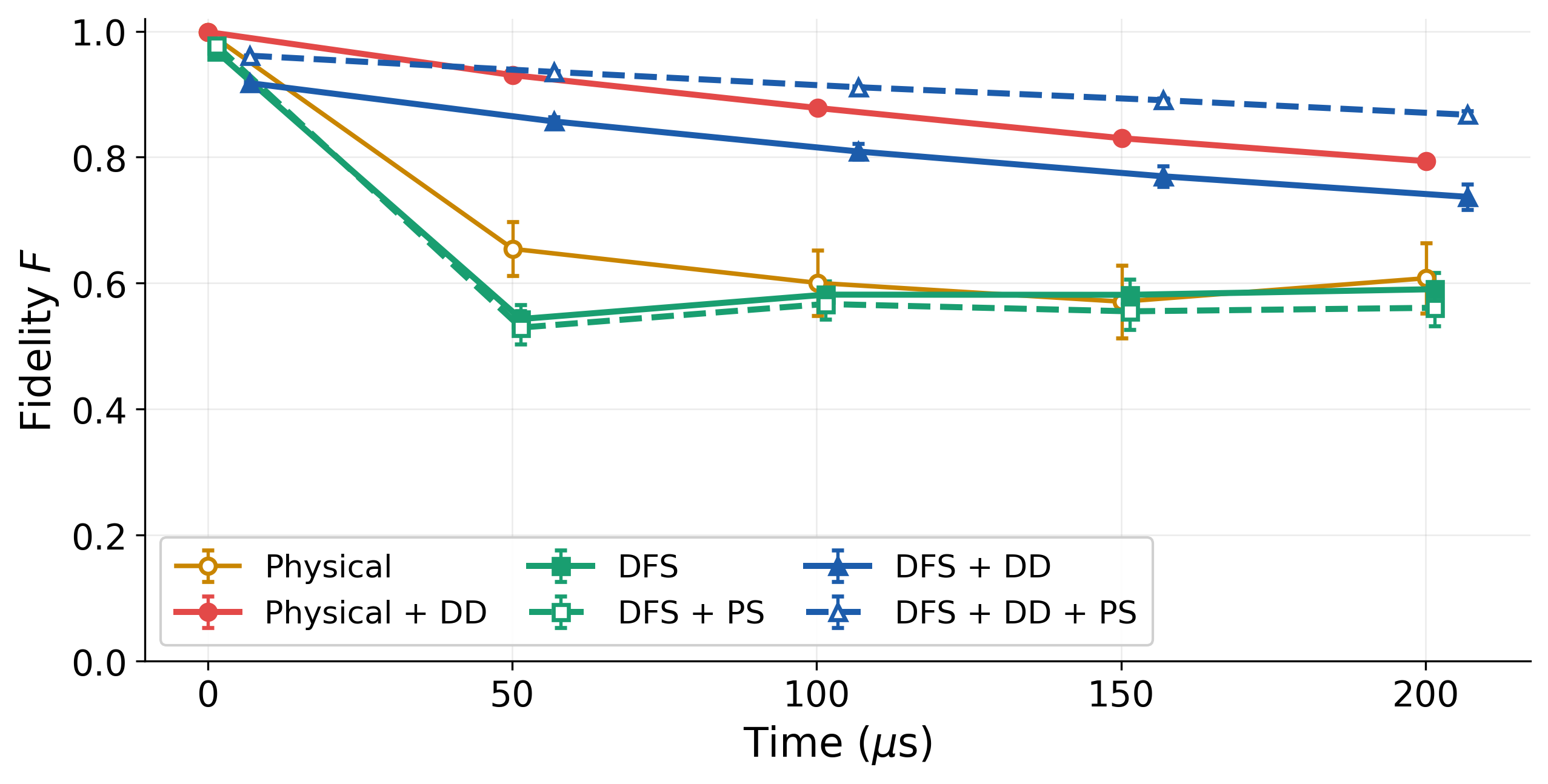}{0.98\columnwidth}
  \caption{\textbf{Fidelity of the $R_Z^{(L)}(\phi)$ gate on QPU.} We compare the DFS logical $R_Z^{(L)}(\phi)$ gate, for $\phi=\pi/4$, with a physical one using the same methodology as in Fig.\ref{fig:xh_main_prx}: the gate is applied in the middle of a time interval to an encoded logical state idling in memory. As in Fig.\ref{fig:xh_main_prx} the logical gate outperforms the physical one at longer time intervals when noise-symmetrising DD and gauge-qubit post-selection (PS) are applied.
  The (similar) results for $\phi=\pi/2$ are shown in Appendix~Fig.~\ref{fig:rz_pi2_success}.}
  \label{fig:rz_pi4_success}
  \label{fig:rz_main_prx}
\end{figure}

\begin{figure}[t]
  \centering
  \includefile{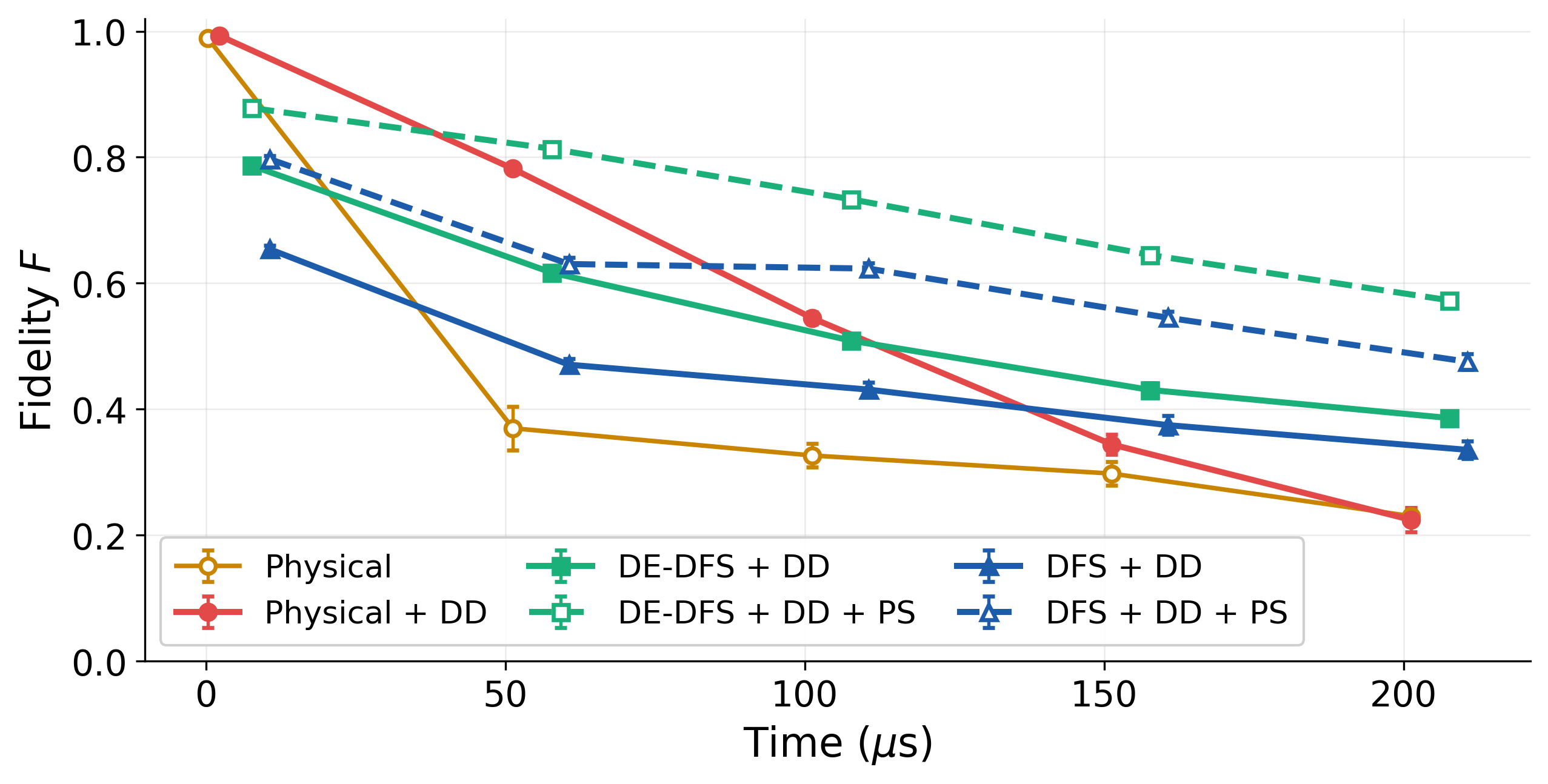}{\columnwidth}
  \caption{\textbf{Logical two-qubit $CZ^{(L)}$ gate on QPU.} The fidelity of DFS encoded logical operations is compared to unencoded physical ones, using the same methodology as in Fig.\ref{fig:xh_main_prx}: the gate is applied mid-interval to an idling state. We use the noise-symmetrising dynamical decoupling (DD), and optionally gauge qubit postselection (PS). We compare two different implementations of the logical DFS gate denoted by DFS and DE-DFS, respectively (see main text). Both of them strongly outperform operations on physical qubits aided by DD.}
  \label{fig:cz_main_prx}
\end{figure}

In Figs.\ref{fig:xh_main_prx} - \ref{fig:cz_main_prx} we thus plot gate fidelity as a function of time, where the logical gate is applied exactly in the middle of the considered time interval, preceded by state preparation (encoding) and idling, and followed by an idle period and decoding. During the idling period we optionally apply dynamical decoupling, as indicated in the figures. We average over input states and qubit placements, exactly as in the memory experiments.



Figure~\ref{fig:xh_main_prx}a,b shows the fidelity of the logical $X^{(L)}$ and $H^{(L)}$ gates, which have been learnt using the SU(2)-equivariant Ansatze. As in the pure memory experiments, DFS with noise-symmetrizing DD and post selection outperforms physical operations aided by XY4 DD, particularly at longer intervals. Similarly, non-postselected logical operations achieve fidelities lower than those of physical+DD, but decay substantially slower than physical qubits without dynamical decoupling. The postselection cost (for all gates) is given in Appendix Table~\ref{tab:kept}.





Logical $R_Z^{(L)}(\phi)$ gates, whose exact representations were derived using the ZX approach in Sec.\ref{sec:log_ops} are benchmarked in Figure~\ref{fig:rz_pi4_success}, where we plot the results for $\phi=\frac{\pi}{4}$ (similar results for $\phi=\frac{\pi}{2}$ are shown in Appendix~Fig.~\ref{fig:rz_pi2_success}). The results are again consistent with those for memory experiments, with DFS aided by noise symmetrising DD and postselection achieving the highest fidelity at longer times, consistent across the angles.


In Figure~\ref{fig:cz_main_prx} we benchmark two-qubit logical entangling $CZ^{(L)}$ gates using the same methodology. We compare two different implementations of the logical gates. The completely encoded one, in which a logical operation derived in Sec.~\ref{sec:log_ops_ZX} is applied to the encoded logical qubits, and a naive one dubbed ``decode-encode" (DE), in which the logical qubits are first decoded, a physical CZ gate is applied, and then the state is re-encoded for the remainder of the idling period. In all cases we apply the SWAP-based dynamical decoupling to symmetrise the noise.


On the IBM Heron R2 processor both logical gate implementations outperform the physical qubits aided by XY4 DD at longer times, even without postselection. Interestingly, the naive DE implementation performs better despite being the more expensive circuit by total gate count (albeit only in single-qubit gates, see Table~\ref{tab:gate_counts_depths-2q}). As single-qubit gates are of a shorter duration compared to the entangling gates and some, like $R_Z$, are applied virtually, this is unlikely to separate the implementations. On the other hand the two constructions place their entangling gates differently. Their relative performance may therefore depend on the details of qubit layout and device errors and thus may not persist on another device.


\subsection{Large-scale cluster state preparation}
\label{sec:results_cluster}


To evaluate the on-QPU performance of the DFS encoding and gates in a larger-scale setting we consider the example of a cluster state preparation and computation.

A cluster state is defined on a bipartite logical graph $G=(V,E)$, and is a highly entangled resource state for measurement-based quantum computing \cite{raussendorf2001oneway,raussendorf2003mbqc,briegel2009mbqc}. Crucially, it also provides an easily computable metric to assess the state quality at large qubit numbers: the stabiliser fidelity. Its computation exploits two-colourability of the graph and defines the stabiliser `witness' measurement operator \cite{hein2006graphstates,toth2005gme,toth2005stabilizer} (see Appendix \ref{app:witness}).
For vertex $v \in V$ with neighbours $N(v)$, the stabiliser generator is
\begin{equation}
K_v = X_v \prod_{u\in N(v)} Z_u .
\end{equation}
If $G$ is bipartite with a fixed 2-coloring $V=A\cup B$, then measuring in the $X$ basis on qubits in $A$ and in the $Z$ basis on qubits in $B$ yields all $\langle K_v\rangle$ for $v\in A$. The swapped setting yields all $\langle K_v\rangle$ for $v\in B$. The stabiliser fidelity $F_{\mathrm{stab}}$ is then computed from their global mean:
\begin{equation}\label{eq:stab_fid}
\langle K\rangle_{\mathrm{mean}} = \frac{1}{|V|}\sum_{v\in V}\langle K_v\rangle,
\qquad
F_{\mathrm{stab}} = \frac{1+\langle K\rangle_{\mathrm{mean}}}{2}.
\end{equation}
It is the probability that a stabiliser generator drawn at random from $\{K_v\}_{v\in V}$ returns $+1$. $F_{\mathrm{stab}}$ equals $1$ on the ideal cluster state and $1/2$ on the maximally mixed state. 

\begin{figure}[t]
  \centering
  \includefile{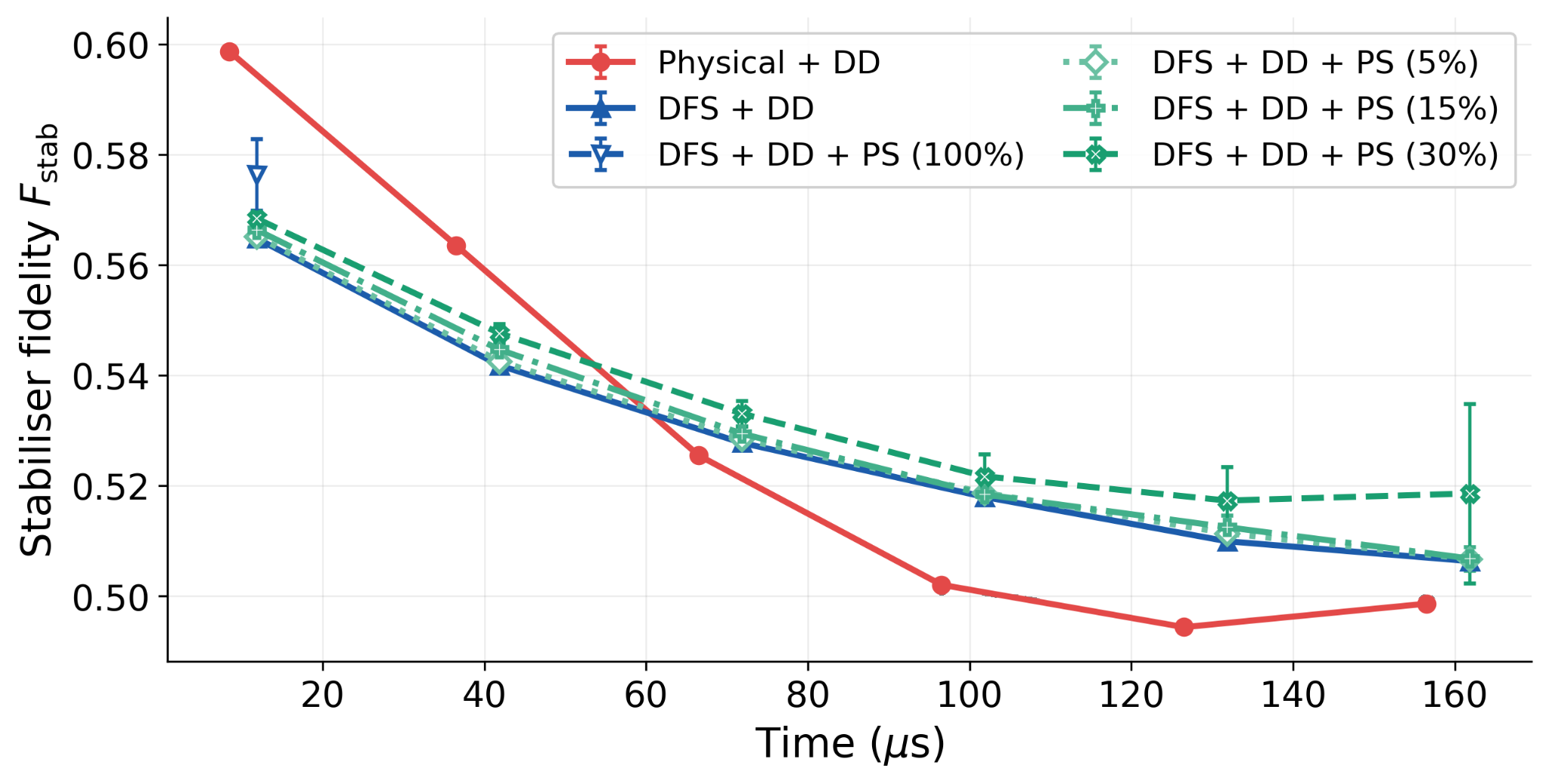}{0.98\columnwidth}
  \caption{\textbf{35-logical-qubit cluster-state memory experiment on IBM Heron R2 QPU.} A logical cluster state is prepared encoded in 35 DFS qubits (105 physical qubits), and, for comparison, in 35 physical qubits with XY4 DD; stabiliser fidelity (see Eq.\ref{eq:stab_fid}) decay is measured as a function of time. For the logical state we apply symmetrizing DD and post-select (on the state of the gauge qubit) on a varying fraction of logical qubits. At longer times the DFS encoded state decays slower than the physical one despite the qubit and gate overhead required by the encoding and SWAP-based dynamical decoupling.}
  \label{fig:mem_success-35}
  \label{fig:cluster35_main_prx}
\end{figure}

We first perform memory retention experiments, by preparing cluster states using bare physical or DFS logical qubits, and observing fidelity decay. The results for 35 DFS logical qubits, corresponding to 105 physical ones, are shown in Figure~\ref{fig:cluster35_main_prx}; additional ones for 20 DFS qubits are given in
Appendix~Fig.~\ref{fig:cluster20_mem_prx}. At time-scales above $60\mu s$ the DFS encoded states (with noise-symmetrizing DD) decay slower than the physical state (with XY4 dynamical decoupling), as measured by the stabiliser fidelity. Notably, this is the case even with no post-selection applied. We also tested applying post-selection (on the state of the gauge qubit, as before) to a different fraction of the DFS qubits, whose percentages are indicated in Fig.~\ref{fig:cluster35_main_prx}. While heavier postselection improves the results marginally, it comes at significant increases in sampling costs (and variance). The fraction of rejected samples for each postselection level is given in Appendix~Fig.~\ref{fig:mem_kept_35}.

\begin{figure*}[t]
  \centering
  \includegraphics[width=0.49\textwidth]{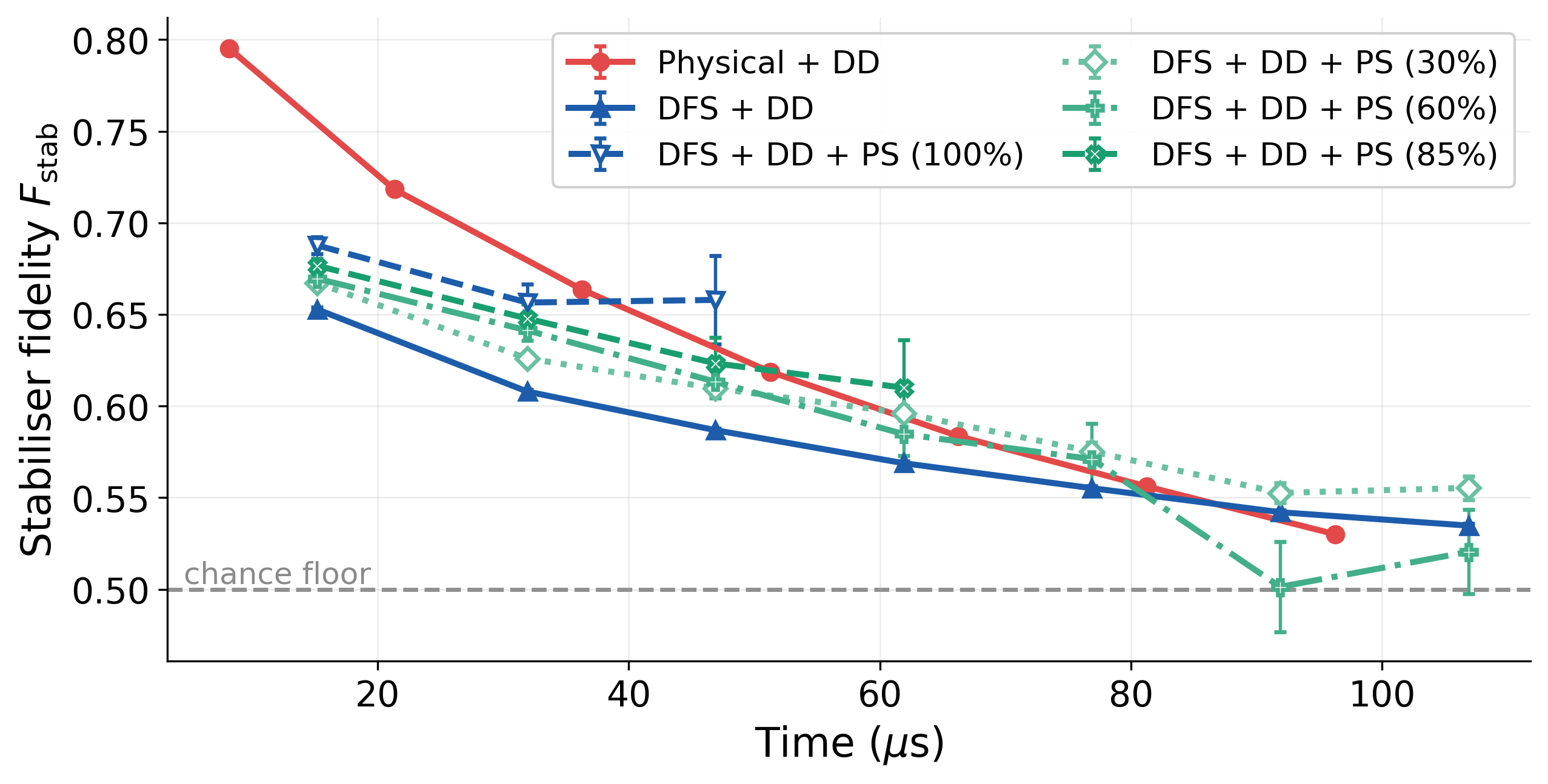}
  \hfill
  \includegraphics[width=0.49\textwidth]{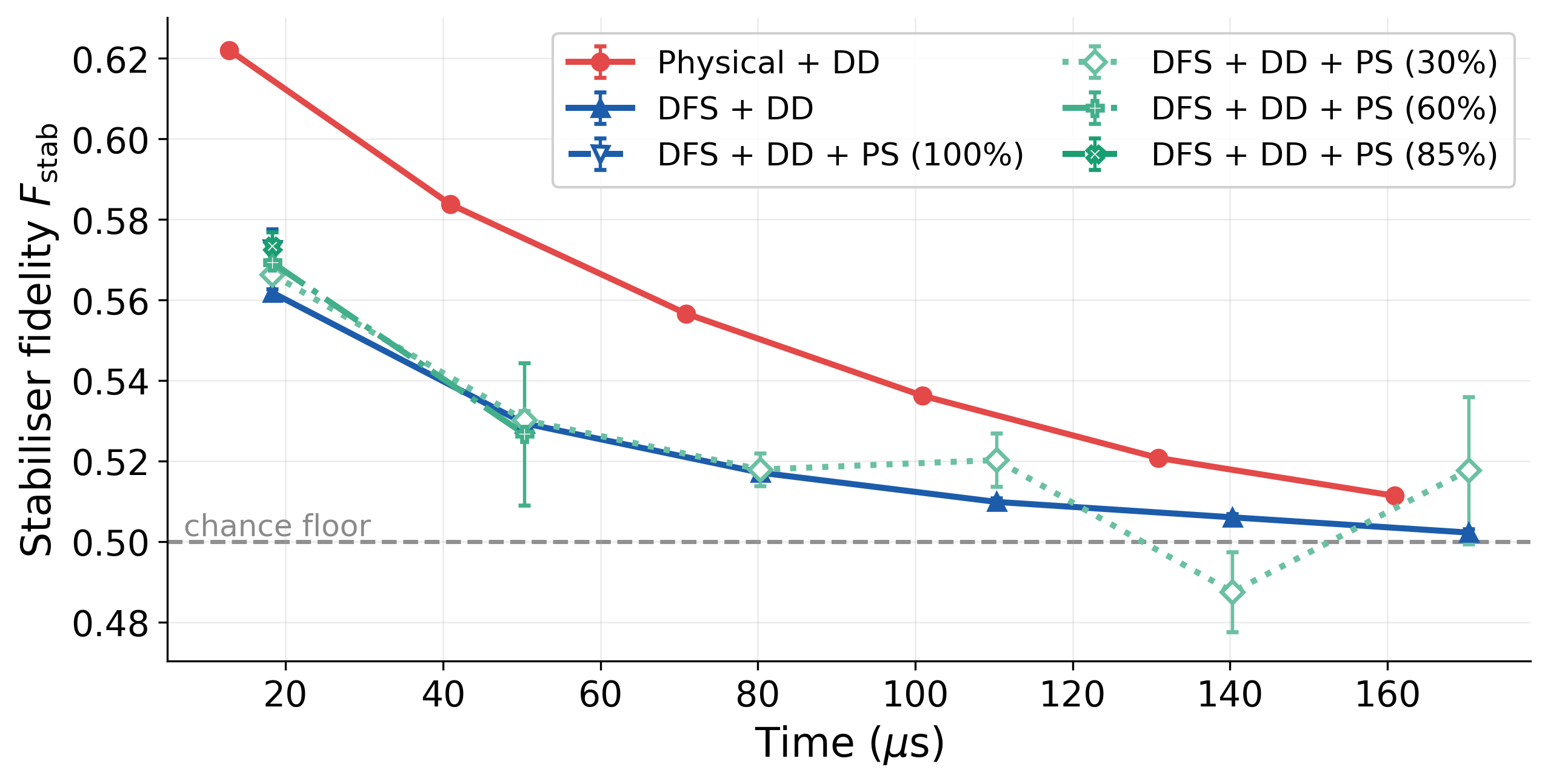}

  \caption{\textbf{Logical cluster-state with a stabiliser operation on a QPU.} We insert a single Clifford logical stabiliser operation in the middle of a time-window of varying duration (analogously to the protocol in Fig.\ref{fig:xh_main_prx}), as a rudimentary example of a computation on the cluster state. We apply SWAP-based symmetrising DD, varying levels of post-selection on the gauge-qubit and compare to an unencoded computation on physical qubits with XY4 DD.
  \textbf{(left)} For 20 logical qubits (60 physical) without post-selection the DFS encoded state achieves lower stabiliser fidelity than the physical computation. Increasing the fraction of post-selected logical qubits lifts the fidelity above the physical one, albeit at the cost of a substantial increase of the rejected sample fraction.
  \textbf{(right)} For 35 logical DFS qubits (105 physical) the encoded computation does not break even, and always achieves lower fidelity than the physical one. At this scale post-selection is impractical, effectively rejecting almost all samples.}
  \label{fig:cluster_main_shotret}
  \label{fig:inj35_main_prx}
\end{figure*}


Finally, in Figure~\ref{fig:cluster_main_shotret} we present analogous results for a rudimentary computation on the cluster state on 20 and 35 DFS qubits, consisting of the application of the (logical) stabiliser generator to the prepared cluster state in the middle of an idle time window. This injects an additional layer of logical Clifford operations. With this increased circuit complexity the non-post-selected DFS results (always with SWAP-based DD) decay faster than the corresponding unencoded computations aided by the XY4 dynamical decoupling. For the 20-logical qubit computation, post-selection on an increasing fraction of the logical qubits (more precisely, on the $\ket{0}$ state of the corresponding gauge qubit) methodically slows down the decay of the stabiliser fidelity in the logical DFS computation, at larger times achieving break-even with the physical qubit computation, albeit at the cost of an increase of the fraction of rejected samples. For the larger system of 35 logical qubits the required post-selection leaves essentially no accepted samples, and the logical DFS computation does not reach a break-even point.


\subsection{Performance in the face of improving hardware}
\label{sec:p2_sweep}

In the previous sections we validated the possibility of a break-even performance in logical DFS computations on QPUs. A key issue is the trade-off between the protection against the collective-SU(2) noise awarded by the DFS encoding, and the increased sensitivity to non-symmetric noise incurred through the logical qubit encoding, logical gates, and symmetrising SWAP DD sequences, which introduce  large numbers of additional qubits and gates. 
While memory and logical gate experiments in Secs.~\ref{sec:QPU_exp_memory} and Secs.~\ref{sec:QPU_exp_logops} cleared that threshold, for the cluster states in Secs.~\ref{sec:results_cluster} the increase from 20 to 35 logical qubits prevents even a single logical operation from achieving break-even.


With hardware progress, it is a natural question whether the improved gate quality will offset the cost stemming from their increased numbers required in DFS, particularly in the symmetrizing DD procedure applying SWAP gates for all elements of the $S_3$ group. To illustrate the effects of gate overheads, we consider a simple model in which a depolarizing channel of strength $p_2$ is applied after every physical two-qubit gate. The resulting noise-dependent circuit fidelity is estimated as:
\begin{equation}
F(p_2)\approx (1-p_2)^{N_{2{\rm q}}}\approx \exp\!\big[-p_2\,N_{2{\rm q}}\big]\qquad(p_2\ll 1),
\end{equation}
and so SWAP-based DD changes the exponent by the extra compiled two-qubit gate count $\Delta N_{2{\rm q}}$:
\begin{equation}
\frac{F^{(\mathrm{DD})}(p_2)}{F(p_2)}\approx (1-p_2)^{\Delta N_{2{\rm q}}}\approx \exp\!\big[-p_2\,\Delta N_{2{\rm q}}\big].
\label{eq:swapdd_overhead_ratio}
\end{equation}
The cost of noise symmetrisation then decreases exponentially with the improvement in physical gate fidelity, which should push the break even point favourably for more complex logical DFS computations.

\begin{figure}[t]
  \centering
  \includegraphics[width=\linewidth]{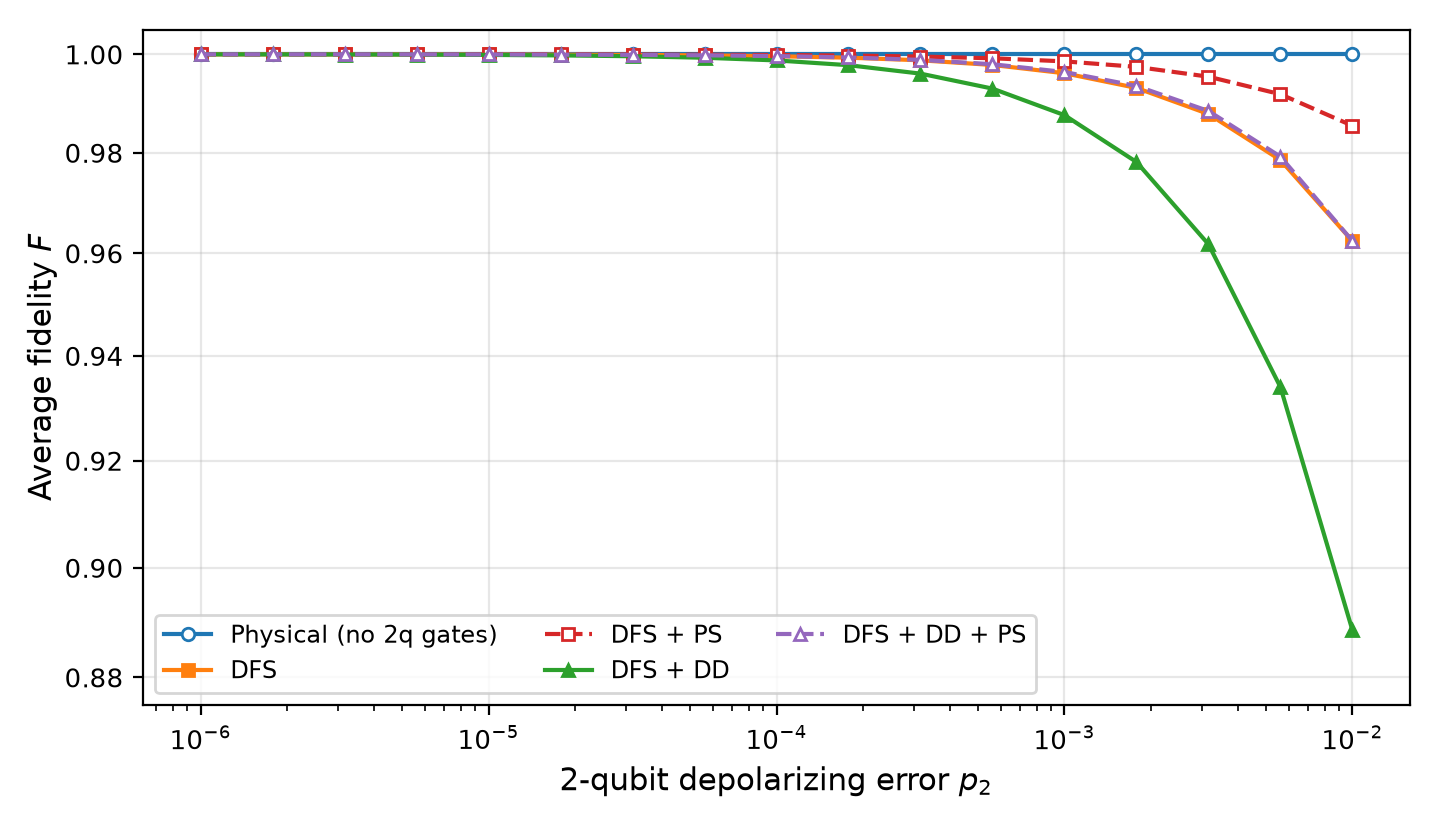}
  \caption{\textbf{Random-state Haar-average fidelity vs two-qubit depolarizing error.}
  Mean fidelity (and gauge-postselected fidelity) under a two-qubit depolarizing channel of strength $p_2$, comparing a physical reference, DFS encode--decode, and DFS with SWAP based DD. The separation at larger $p_2$ is governed primarily by the extra compiled two-qubit gate count introduced by SWAP based DD; as $p_2$ decreases, this overhead collapses exponentially.}
  \label{fig:p2_sweep}
\end{figure}

This is illustrated in Fig.~\ref{fig:p2_sweep}, where we simulate a single DFS block in which the only imperfection is a two-qubit depolarizing channel of strength $p_2$ applied after every CNOT while single-qubit gates, idling and readout are noiseless. Each point is the exact Haar-average fidelity $F$ of an encode–decode cycle, with or without one SWAP based DD cycle; the PS curves keep only shots in which both gauge qubits return to $\ket{0}$. The physical reference has no two-qubit gates and therefore sits at $F = 1$, so the curves isolate the cost of the extra two-qubit gates. In this model, SWAP based DD cannot provide its intended benefit (there is no idle-drift to cancel), thus we only quantify its cost: as $p_2$ increases, the SWAP based DD curves peel off earlier because they simply contain more two-qubit operations. Postselection partially recovers performance by discarding shots that visibly leave the DFS sector, but it cannot remove errors accumulated on the surviving shots.

\section{Conclusions and Outlook}
\label{sec:concl}

We have constructed a universal logical gate set for logical qubits encoded in three-qubit noiseless subsystems (DFS3) using the standard gates of a digital quantum processor. We took advantage of the collective $SU(2)$ symmetry, which constrains the logical operators and reduces the gate-synthesis problem.
Analytic and ZX constructions give exact logical phase and controlled-phase gates, while $SU(2)$-equivariant variational compilation gives shallow approximate implementations of logical $X$ and Hadamard gates (Secs.~\ref{sec:log_ops_ZX} and~\ref{sec:log_ops_QML}).
For the ansatz families tested, imposing the symmetry gives higher accuracy at lower two-qubit depth (Table~\ref{tab:xh_ansatz_comparison_1col_same_reps}).
These circuits allow logical operations to be combined with permutation-based protection using a standard gate-level (as opposed to pulse-level) access to the QPU.

On IBM Boston, at long times, the symmetrised DFS encoding with additional post selection exceeds the baseline set by the physical qubit aided by XY4 dynamical decoupling both in the memory and logical gate experiments (Sec.~\ref{sec:QPU_exp}). A similar advantage is seen in the large-scale cluster state preparation experiments using 20 and 35 logical (60 and 105 physical) qubits, even without post-selection, though computational operations on such large states do not currently achieve a threshold performance. This is largely due to the large gate overheads required by the noise-symmetrising SWAP dynamical decoupling sequences, whose negative effect is expected to decrease with increased gate fidelity.


A natural further direction is the reduction of noise-symmetrisation cost, for example using parametrised exchange gates~\cite{west2012exchange,divincenzo2000exchange,fongwandzura2011}. It would also be interesting to investigate in detail the effective noise model on the logical DFS qubits, and combinations with active error correction. Finally, we remark that the techniques described here should lend themselves also to qudit systems, but we leave that open for future investigations.

\section*{Acknowledgements}
We acknowledge the use of IBM Quantum Credits via the IBM Quantum Startups Program for this work. The views expressed are those of the authors and do not reflect
 the official policy or position of IBM or the IBM Quantum Platform team.

\bibliographystyle{unsrt}
\sloppy
\setlength{\itemsep}{0pt}
\setlength{\parsep}{0pt}
\setlength{\parskip}{0pt}
\bibliography{refs}

\newpage

\appendix

\section{ZX calculus identities}

The ZX-calculus is a diagrammatic language for linear maps between qubits
\cite{coecke2008interacting,coecke2011interacting}. A ZX-diagram consists of
\emph{wires} and \emph{spiders}: wires entering from the left are inputs and
wires leaving to the right are outputs, joining outputs to inputs composes the
corresponding maps, and stacking two diagrams forms their tensor product. A
diagram with no inputs is therefore an (unnormalised) state preparation, and a
diagram with no open wires is a scalar. Only the connectivity matters: wires may
be bent, crossed and uncrossed freely, so a diagram may be deformed in the plane
without changing the map it denotes.

The two generators are the spiders of Eq.~\eqref{eq:spider_defs}, drawn as green
($Z$) and red ($X$) dots and labelled by a phase $\alpha\in\mathbb{R}$,
\begin{align}
\begin{tikzpicture}
	\begin{pgfonlayer}{nodelayer}
		\node [style=Z phase dot] (0) at (0, 0) {$\alpha$};
		\node [style=none] (1) at (1.25, 1) {};
		\node [style=none] (2) at (-1.25, 1) {};
		\node [style=none] (3) at (-1.25, -1) {};
		\node [style=none] (4) at (1.25, -1) {};
		\node [style=none] (5) at (1.25, 0.5) {};
		\node [style=none] (6) at (-1.25, 0.5) {};
		\node [style=none, rotate=90] (7) at (-1, -0.25) {...};
		\node [style=none, rotate=90] (8) at (1, -0.25) {...};
	\end{pgfonlayer}
	\begin{pgfonlayer}{edgelayer}
		\draw [in=-141, out=0, looseness=0.75] (3.center) to (0);
		\draw [in=180, out=-39, looseness=0.75] (0) to (4.center);
		\draw [in=180, out=22, looseness=0.75] (0) to (5.center);
		\draw [in=180, out=39, looseness=0.75] (0) to (1.center);
		\draw [in=0, out=158, looseness=0.75] (0) to (6.center);
		\draw [in=141, out=0, looseness=0.75] (2.center) to (0);
	\end{pgfonlayer}
\end{tikzpicture}
 \ &= \ \ket{0\cdots 0}\bra{0\cdots 0}
   + e^{i\alpha}\ket{1\cdots 1}\bra{1\cdots 1}, \\
\begin{tikzpicture}
	\begin{pgfonlayer}{nodelayer}
		\node [style=X phase dot] (0) at (0, 0) {$\alpha$};
		\node [style=none] (1) at (1.25, 1) {};
		\node [style=none] (2) at (-1.25, 1) {};
		\node [style=none] (3) at (-1.25, -1) {};
		\node [style=none] (4) at (1.25, -1) {};
		\node [style=none] (5) at (1.25, 0.5) {};
		\node [style=none] (6) at (-1.25, 0.5) {};
		\node [style=none, rotate=90] (7) at (-1, -0.25) {...};
		\node [style=none, rotate=90] (8) at (1, -0.25) {...};
	\end{pgfonlayer}
	\begin{pgfonlayer}{edgelayer}
		\draw [in=-141, out=0, looseness=0.75] (3.center) to (0);
		\draw [in=180, out=-39, looseness=0.75] (0) to (4.center);
		\draw [in=180, out=22, looseness=0.75] (0) to (5.center);
		\draw [in=180, out=39, looseness=0.75] (0) to (1.center);
		\draw [in=0, out=158, looseness=0.75] (0) to (6.center);
		\draw [in=141, out=0, looseness=0.75] (2.center) to (0);
	\end{pgfonlayer}
\end{tikzpicture}
 \ &= \ \ket{+\cdots +}\bra{+\cdots +}
   + e^{i\alpha}\ket{-\cdots -}\bra{-\cdots -},
\end{align}
so each colour is diagonal in its own basis. A spider drawn without a label is
understood to carry phase $0$.

Reading these definitions at low arity recovers the familiar bra--ket objects.
With one leg and no phase they are state preparations,
\begin{align}
\begin{tikzpicture}
	\begin{pgfonlayer}{nodelayer}
		\node [style=Z dot] (0) at (-0.5, 0) {};
		\node [style=none] (1) at (0.5, 0) {};
	\end{pgfonlayer}
	\begin{pgfonlayer}{edgelayer}
		\draw (0) to (1.center);
	\end{pgfonlayer}
\end{tikzpicture}\ \ &=\ \ \ket{0}+\ket{1}\ \ =\ \ \sqrt{2}\,\ket{+},
  \label{eq:zx_ketplus} \\[0.15cm]
\begin{tikzpicture}
	\begin{pgfonlayer}{nodelayer}
		\node [style=X dot] (0) at (-0.5, 0) {};
		\node [style=none] (1) at (0.5, 0) {};
	\end{pgfonlayer}
	\begin{pgfonlayer}{edgelayer}
		\draw (0) to (1.center);
	\end{pgfonlayer}
\end{tikzpicture}\ \ &=\ \ \ket{+}+\ket{-}\ \ =\ \ \sqrt{2}\,\ket{0},
  \label{eq:zx_ketzero}
\end{align}
so each colour prepares the unbiased state of the other colour's basis. With two
legs, one in and one out, they are the single-qubit rotations
\begin{align}
\begin{tikzpicture}
	\begin{pgfonlayer}{nodelayer}
		\node [style=Z phase dot] (0) at (0, 0) {$\alpha$};
		\node [style=none] (1) at (-1.25, 0) {};
		\node [style=none] (2) at (1.25, 0) {};
	\end{pgfonlayer}
	\begin{pgfonlayer}{edgelayer}
		\draw (1.center) to (0);
		\draw (0) to (2.center);
	\end{pgfonlayer}
\end{tikzpicture}
\ \ &=\ \ \ket{0}\bra{0}+e^{i\alpha}\ket{1}\bra{1}
  \ \ =\ \ Z_\alpha, \label{eq:zx_zalpha} \\[0.15cm]
\begin{tikzpicture}
	\begin{pgfonlayer}{nodelayer}
		\node [style=X phase dot] (0) at (0, 0) {$\alpha$};
		\node [style=none] (1) at (-1.25, 0) {};
		\node [style=none] (2) at (1.25, 0) {};
	\end{pgfonlayer}
	\begin{pgfonlayer}{edgelayer}
		\draw (1.center) to (0);
		\draw (0) to (2.center);
	\end{pgfonlayer}
\end{tikzpicture}
\ \ &=\ \ \ket{+}\bra{+}+e^{i\alpha}\ket{-}\bra{-}
  \ \ =\ \ X_\alpha, \label{eq:zx_xalpha}
\end{align}
which at $\alpha=\pi$ become the Pauli matrices
\begin{equation}
\begin{tikzpicture}
	\begin{pgfonlayer}{nodelayer}
		\node [style=Z phase dot] (0) at (0, 0) {$\pi$};
		\node [style=none] (1) at (-1.25, 0) {};
		\node [style=none] (2) at (1.25, 0) {};
	\end{pgfonlayer}
	\begin{pgfonlayer}{edgelayer}
		\draw (1.center) to (0);
		\draw (0) to (2.center);
	\end{pgfonlayer}
\end{tikzpicture}\ \ =\ \ Z,
\qquad\qquad
\begin{tikzpicture}
	\begin{pgfonlayer}{nodelayer}
		\node [style=X phase dot] (0) at (0, 0) {$\pi$};
		\node [style=none] (1) at (-1.25, 0) {};
		\node [style=none] (2) at (1.25, 0) {};
	\end{pgfonlayer}
	\begin{pgfonlayer}{edgelayer}
		\draw (1.center) to (0);
		\draw (0) to (2.center);
	\end{pgfonlayer}
\end{tikzpicture}\ \ =\ \ X .
\end{equation}

Alongside the two spiders we use one further generator, drawn as a yellow box.
The two-legged case is the Hadamard gate, and it is the $\theta=\pi$ instance of
the general H-box of Eq.~\eqref{eq:hbox_definition},
\begin{equation}
\begin{tikzpicture}
	\begin{pgfonlayer}{nodelayer}
		\node [style=none] (0) at (-1, 0) {};
		\node [style=none] (1) at (1, 0) {};
		\node [style=hadamard] (2) at (0, 0) {};
	\end{pgfonlayer}
	\begin{pgfonlayer}{edgelayer}
		\draw (0.center) to (2);
		\draw (2) to (1.center);
	\end{pgfonlayer}
\end{tikzpicture}
\ \ = \ \
\begin{pmatrix} 1 & 1 \\ 1 & -1 \end{pmatrix},
\label{eq:hadamard_box}
\end{equation}
which is the Hadamard up to the global factor $1/\sqrt{2}$; as elsewhere we drop
such scalars. Following the convention of the ZH-calculus we leave the label off
a box carrying $\theta=\pi$, so an unlabelled yellow box always denotes this
unnormalised Hadamard, and a box is labelled only when it carries some other
phase. The box is what mediates between the two colours: conjugating a spider by
Hadamards on all of its legs exchanges green for red, which is the
\hcopy{} rule of Eq.~\eqref{eq:zx_rules}. Every identity below therefore has a
colour-dual partner obtained by that conjugation, and we use whichever of the
two is more convenient without further comment.

A \emph{gate} is thus a two-legged spider and its phase is the rotation angle;
since any single-qubit unitary factorises into Euler angles $Z_{a}X_{b}Z_{c}$,
every one-qubit gate is a short alternating chain of green and red dots.
Two-legged spiders with zero phase are the identity, which is why they may be
added or deleted at will, the \identityrule{} rule of
Eq.~\eqref{eq:zx_rules}. Spiders with more than two legs are not gates but
genuine tensors: a green spider with one input and two outputs is
$\ket{00}\bra{0}+\ket{11}\bra{1}$, which copies the $Z$ basis, and it is this
copying behaviour that generates entanglement in the diagrams below.

Composing the two colours gives the entangling gate used throughout:
\begin{equation}\label{eq:zx_cnot}
  \scalebox{1.0}{\begin{tikzpicture}
	\begin{pgfonlayer}{nodelayer}
		\node [style=Green Node] (0) at (0, 0.75) {};
		\node [style=Red Node] (1) at (0, -0.75) {};
		\node [style=none] (2) at (-1.75, 0.75) {};
		\node [style=none] (3) at (1.75, 0.75) {};
		\node [style=none] (4) at (-1.75, -0.75) {};
		\node [style=none] (5) at (1.75, -0.75) {};
	\end{pgfonlayer}
	\begin{pgfonlayer}{edgelayer}
		\draw (2.center) to (0);
		\draw (0) to (3.center);
		\draw (5.center) to (1);
		\draw (1) to (4.center);
		\draw (0) to (1);
	\end{pgfonlayer}
\end{tikzpicture}
} \ \ = \ \
  \frac{1}{\sqrt{2}}
  \begin{pmatrix}
  1&0&0&0 \\
  0&1&0&0 \\
  0&0&0&1 \\
  0&0&1&0
  \end{pmatrix}
  \ \ \propto \ \ \mathrm{CNOT},
\end{equation}
where $\propto$ denotes equality up to a nonzero global scalar, which we drop
throughout as it never affects the logical action. The green dot is the control
and the red dot the target, which follows from the two behaviours just described:
the green spider copies the control in the $Z$ basis, and the red spider adds it
into the target modulo two. Note that the connecting wire was drawn without
declaring it an input or an output; this is legitimate because
\begin{equation}
  \begin{tikzpicture}
	\begin{pgfonlayer}{nodelayer}
		\node [style=Green Node] (0) at (-2.75, 0.75) {};
		\node [style=Red Node] (1) at (-2, -0.75) {};
		\node [style=none] (2) at (-3.5, 0.75) {};
		\node [style=none] (3) at (-1.25, 0.75) {};
		\node [style=none] (4) at (-3.5, -0.75) {};
		\node [style=none] (5) at (-1.25, -0.75) {};
		\node [style=Green Node] (6) at (2.75, 0.75) {};
		\node [style=Red Node] (7) at (2, -0.75) {};
		\node [style=none] (8) at (3.5, 0.75) {};
		\node [style=none] (9) at (1.25, 0.75) {};
		\node [style=none] (10) at (3.5, -0.75) {};
		\node [style=none] (11) at (1.25, -0.75) {};
		\node [style=none] (12) at (0, 0) {=};
	\end{pgfonlayer}
	\begin{pgfonlayer}{edgelayer}
		\draw (2.center) to (0);
		\draw (0) to (3.center);
		\draw (5.center) to (1);
		\draw (1) to (4.center);
		\draw (0) to (1);
		\draw (8.center) to (6);
		\draw (6) to (9.center);
		\draw (11.center) to (7);
		\draw (7) to (10.center);
		\draw (6) to (7);
	\end{pgfonlayer}
\end{tikzpicture}

\end{equation}
so legs may be bent around a spider at will.

ZX diagrams are endowed with rewrite rules that allow diagrammatic computation \cite{vandewetering2020zx_working_scientist,KissingerWeteringPicturingQuantumSoftwarePreprint}. We will only use a small subset:
\begin{equation}
  \scalebox{0.9}{\begin{tikzpicture}
	\begin{pgfonlayer}{nodelayer}
		\node [style=Z phase dot] (44) at (-2.25, 3.875) {$\beta$};
		\node [style=none] (45) at (-1.25, 4.125) {};
		\node [style=none] (46) at (-4, 4.125) {};
		\node [style=none] (47) at (-4, 2.875) {};
		\node [style=none] (48) at (-1.25, 2.875) {};
		\node [style=none, rotate=90] (49) at (-4.25, 3.5) {...};
		\node [style=none, rotate=90] (50) at (-1.25, 3.5) {...};
		\node [style=Z phase dot] (51) at (-3.75, 5.375) {$\alpha$};
		\node [style=none] (52) at (-1.75, 6.125) {};
		\node [style=none] (53) at (-4.75, 6.125) {};
		\node [style=none] (54) at (-1.75, 4.875) {};
		\node [style=none, rotate=90] (55) at (-1.75, 5.5) {...};
		\node [style=none] (56) at (-4.75, 4.875) {};
		\node [style=none, rotate=90] (57) at (-4.5, 5.5) {...};
		\node [style=none] (58) at (-1.25, 4.875) {};
		\node [style=none] (59) at (-1.25, 6.125) {};
		\node [style=none] (60) at (-4.75, 2.875) {};
		\node [style=none] (61) at (-4.75, 4.125) {};
		\node [style=none] (62) at (0, 4.75) {$=$};
		\node [style=none, rotate=90] (63) at (-3.1, 4.55) {...};
		\node [style=none] (64) at (1.25, 5.75) {};
		\node [style=none, rotate=90] (65) at (1.75, 4.5) {...};
		\node [style=none] (66) at (4.75, 3.25) {};
		\node [style=none, rotate=90] (67) at (4.5, 4.5) {...};
		\node [style=Z phase dot] (68) at (3, 4.5) {$\ \alpha\!+\!\beta\ $};
		\node [style=none] (69) at (4.75, 5.75) {};
		\node [style=none] (70) at (1.25, 3.25) {};
		\node [style=none] (71) at (0, 5.5) {\spiderrule};
		\node [style=X phase dot] (87) at (3.25, 1.375) {$a\pi$};
		\node [style=none, rotate=90] (88) at (4, 0.5) {...};
		\node [style=Z phase dot] (89) at (-3.5, 0.5) {$\alpha$};
		\node [style=none] (90) at (-2.25, -0.375) {};
		\node [style=none] (91) at (0, 0.5) {$=$};
		\node [style=none] (92) at (4.25, -0.375) {};
		\node [style=none] (93) at (4.25, 1.375) {};
		\node [style=none, rotate=90] (94) at (-2.5, 0.5) {...};
		\node [style=X phase dot] (95) at (3.25, -0.375) {$a\pi$};
		\node [style=none] (96) at (0, 1.25) {\copyrule};
		\node [style=none] (97) at (-2.25, 1.375) {};
		\node [style=X phase dot] (98) at (-4.5, 0.5) {$a\pi$};
		\node [style=Z dot] (99) at (-1.75, -7.25) {};
		\node [style=none] (100) at (-2.5, -7.25) {};
		\node [style=none] (101) at (-1, -7.25) {};
		\node [style=none] (102) at (1, -7.25) {};
		\node [style=none] (103) at (2, -7.25) {};
		\node [style=none] (104) at (0, -6.5) {\identityrule};
		\node [style=none] (105) at (0, -7.25) {$=$};
		\node [style=none] (108) at (2, 0.5) {$\frac{e^{ia\alpha}}{\sqrt{2}^{n-1}}$};
		\node [style=none] (141) at (-1.25, 0.5) {$n$};
		\node [style=none] (142) at (-1.75, -0.75) {};
		\node [style=none] (143) at (-1.75, 1.75) {};
		\node [style=hadamard] (164) at (-2, -5.5) {};
		\node [style=X phase dot] (165) at (-3, -5.5) {$a\pi$};
		\node [style=none] (166) at (-1, -5.5) {};
		\node [style=none] (167) at (0, -5.5) {=};
		\node [style=Z phase dot] (168) at (1.25, -5.5) {$a\pi$};
		\node [style=none] (169) at (2.25, -5.5) {};
		\node [style=none] (170) at (0, -4.75) {\hcopy};
		\node [style=Z phase dot] (171) at (2.5, -2.75) {$\ -\alpha\ $};
		\node [style=none] (172) at (4.75, -1.625) {};
		\node [style=none] (173) at (0, -2.75) {$=$};
		\node [style=none] (174) at (1.25, -2.75) {};
		\node [style=none] (175) at (4.75, -3.875) {};
		\node [style=X phase dot] (176) at (4, -3.875) {$\pi$};
		\node [style=X phase dot] (177) at (-4.25, -2.75) {$\pi$};
		\node [style=none] (178) at (-1.75, -1.625) {};
		\node [style=Z phase dot] (179) at (-3.25, -2.75) {$\alpha$};
		\node [style=none, rotate=90] (180) at (-2, -2.75) {...};
		\node [style=none, rotate=90] (181) at (4, -2.75) {...};
		\node [style=none] (182) at (-5, -2.75) {};
		\node [style=none] (183) at (-1.75, -3.875) {};
		\node [style=X phase dot] (184) at (4, -1.625) {$\pi$};
		\node [style=none] (185) at (0, -2) {\pirule};
		\node [style=none] (186) at (2.25, -4) {$e^{i\alpha}$};
	\end{pgfonlayer}
	\begin{pgfonlayer}{edgelayer}
		\draw [in=-141, out=0, looseness=0.75] (47.center) to (44);
		\draw [in=180, out=-39, looseness=0.75] (44) to (48.center);
		\draw [in=180, out=39, looseness=0.75] (44) to (45.center);
		\draw [in=180, out=0] (46.center) to (44);
		\draw [in=-141, out=0, looseness=0.75] (56.center) to (51);
		\draw [in=180, out=0] (51) to (54.center);
		\draw [in=180, out=39, looseness=0.75] (51) to (52.center);
		\draw [in=141, out=0, looseness=0.75] (53.center) to (51);
		\draw [bend left=45] (51) to (44);
		\draw (52.center) to (59.center);
		\draw (54.center) to (58.center);
		\draw (61.center) to (46.center);
		\draw (60.center) to (47.center);
		\draw [bend left=45] (44) to (51);
		\draw [in=-120, out=0] (70.center) to (68);
		\draw [in=180, out=-60] (68) to (66.center);
		\draw [in=180, out=60] (68) to (69.center);
		\draw [in=120, out=0] (64.center) to (68);
		\draw [in=180, out=-75, looseness=0.75] (89) to (90.center);
		\draw [in=180, out=75, looseness=0.75] (89) to (97.center);
		\draw [in=180, out=0, looseness=0.50] (98) to (89);
		\draw (93.center) to (87);
		\draw (92.center) to (95);
		\draw (100.center) to (101.center);
		\draw (102.center) to (103.center);
		\draw [in=105, out=-15, looseness=0.75] (51) to (44);
		\draw [style=brace edge] (143.center) to (142.center);
		\draw (164) to (165);
		\draw (164) to (166.center);
		\draw (168) to (169.center);
		\draw [in=180, out=-75, looseness=0.75] (179) to (183.center);
		\draw [in=180, out=75, looseness=0.75] (179) to (178.center);
		\draw [in=180, out=0, looseness=0.50] (177) to (179);
		\draw (182.center) to (177);
		\draw [in=-60, out=180, looseness=0.75] (176) to (171);
		\draw [in=0, out=180, looseness=0.75] (171) to (174.center);
		\draw [in=60, out=180, looseness=0.75] (184) to (171);
		\draw (172.center) to (184);
		\draw (175.center) to (176);
	\end{pgfonlayer}
\end{tikzpicture}}
  \label{eq:zx_rules}
\end{equation}

With this reading the rules have direct interpretations. \spiderrule{}: two
spiders of the same colour joined by any number of wires fuse into one and their
phases add, because both are diagonal in the same basis. \identityrule{}: a
two-legged spider with zero phase is $R_Z(0)=\mathbb{1}$, a bare wire, which is
why phase-free two-legged spiders may be deleted and only the topology of a
diagram carries meaning. \copyrule{}: a $Z$-basis state absorbed into a green
spider is copied onto every remaining leg, picking up the scalar $e^{ia\alpha}$,
which is the statement that $Z$-basis states are eigenstates of any
$Z$-diagonal map. \hcopy{}: conjugating by a Hadamard box interchanges the two
colours, so every rule holds equally in its colour-dual form. \pirule{}: pushing
a red $\pi$ spider through a green spider of phase $\alpha$ negates that phase
and emits a red $\pi$ on each of the other legs, which is the diagrammatic form
of the anticommutation $X R_Z(\alpha) X = R_Z(-\alpha)$.

From these rules one recovers, for example, the Bell state preparation circuit:
\begin{equation}
  \scalebox{1.0}{\begin{tikzpicture}[baseline=(base)]
  \node[inner sep=0pt] (base) at (0,0) {};

  \begin{scope}[shift={(0,0)}]
    \node[draw, fill=white, minimum width=0.55cm, minimum height=0.45cm] (H) at (0.25,0) {$H$};

    \draw (-0.6,0) -- (H.west);
    \draw (H.east) -- (3.1,0);
    \draw (-0.6,-1) -- (3.1,-1);

    \fill (1.55,0) circle (1.4pt);
    \draw (1.55,0) -- (1.55,-1);
    \draw (1.55,-1) circle (6pt);
    \draw (1.55,-1) -- +(0,0.17);
    \draw (1.55,-1) -- +(0,-0.17);
    \draw (1.55,-1) -- +(0.17,0);
    \draw (1.55,-1) -- +(-0.17,0);

    \node[anchor=east] at (-0.65,0) {$a$};
    \node[anchor=east] at (-0.65,-1) {$b$};
  \end{scope}

  \node at (4.2,-0.5) {$:=$};

  \begin{scope}[shift={(6.0,-0.5)}]
    \begin{pgfonlayer}{nodelayer}
      \node [style=Z dot] (0) at (0, 0.5) {};
      \node [style=X dot] (2) at (0, -0.5) {};
      \node [style=hadamard] (3) at (-0.75, 0.5) {};
      \node [style=none] (4) at (1.5, -0.5) {};
      \node [style=none] (5) at (1.5, 0.5) {};
      \node [style=none] (6) at (-1.5, 0.5) {};
      \node [style=none] (7) at (-1.5, -0.5) {};
    \end{pgfonlayer}
    \begin{pgfonlayer}{edgelayer}
      \draw (0) to (2);
      \draw (3) to (0);
      \draw (6.center) to (3);
      \draw (7.center) to (2);
      \draw (2) to (4.center);
      \draw (5.center) to (0);
    \end{pgfonlayer}
  \end{scope}
\end{tikzpicture}}
\end{equation}
and the resulting Bell states:
\begin{equation}
  \scalebox{1.0}{\begin{tikzpicture}
	\begin{pgfonlayer}{nodelayer}
		\node [style=Z dot] (8) at (-2.5, 3.5) {};
		\node [style=Z dot] (9) at (-2.5, 3.5) {};
		\node [style=X dot] (10) at (-2.5, 2.5) {};
		\node [style=X dot] (12) at (-4, 2.5) {};
		\node [style=X dot] (13) at (-4, 3.5) {};
		\node [style=none] (14) at (-1, 3.5) {};
		\node [style=none] (15) at (-1, 2.5) {};
		\node [style=Z dot] (16) at (-2.5, -0.5) {};
		\node [style=Z dot] (17) at (-2.5, -0.5) {};
		\node [style=X dot] (18) at (-2.5, -1.5) {};
		\node [style=X phase dot] (20) at (-4, -1.5) {$\pi$};
		\node [style=X dot] (21) at (-4, -0.5) {};
		\node [style=none] (22) at (-1, -0.5) {};
		\node [style=none] (23) at (-1, -1.5) {};
		\node [style=Z dot] (24) at (-2.5, -2.5) {};
		\node [style=Z dot] (25) at (-2.5, -2.5) {};
		\node [style=X dot] (26) at (-2.5, -3.5) {};
		\node [style=X phase dot] (28) at (-4, -3.5) {$\pi$};
		\node [style=X phase dot] (29) at (-4, -2.5) {$\pi$};
		\node [style=none] (30) at (-1, -2.5) {};
		\node [style=none] (31) at (-1, -3.5) {};
		\node [style=Z dot] (32) at (-2.5, 1.5) {};
		\node [style=Z dot] (33) at (-2.5, 1.5) {};
		\node [style=X dot] (34) at (-2.5, 0.5) {};
		\node [style=X dot] (36) at (-4, 0.5) {};
		\node [style=X phase dot] (37) at (-4, 1.5) {$\pi$};
		\node [style=none] (38) at (-1, 1.5) {};
		\node [style=none] (39) at (-1, 0.5) {};
		\node [style=none] (40) at (0, 3) {$=$};
		\node [style=none] (41) at (0, 1) {$=$};
		\node [style=none] (42) at (0, -1) {$=$};
		\node [style=none] (43) at (0, -3) {$=$};
		\node [style=Z dot] (44) at (1.25, 3.5) {};
		\node [style=Z dot] (45) at (1.25, 3.5) {};
		\node [style=X dot] (46) at (1.25, 2.5) {};
		\node [style=none] (50) at (2.75, 3.5) {};
		\node [style=none] (51) at (2.75, 2.5) {};
		\node [style=Z dot] (52) at (1.25, -0.5) {};
		\node [style=Z dot] (53) at (1.25, -0.5) {};
		\node [style=X phase dot] (54) at (1.25, -1.5) {$\pi$};
		\node [style=none] (58) at (2.75, -0.5) {};
		\node [style=none] (59) at (2.75, -1.5) {};
		\node [style=Z dot] (60) at (1.25, -2.5) {};
		\node [style=Z phase dot] (61) at (1.25, -2.5) {$\pi$};
		\node [style=X phase dot] (62) at (1.25, -3.5) {$\pi$};
		\node [style=none] (66) at (2.75, -2.5) {};
		\node [style=none] (67) at (2.75, -3.5) {};
		\node [style=Z phase dot] (68) at (1.25, 1.5) {};
		\node [style=Z phase dot] (69) at (1.25, 1.5) {$\pi$};
		\node [style=X dot] (70) at (1.25, 0.5) {};
		\node [style=none] (74) at (2.75, 1.5) {};
		\node [style=none] (75) at (2.75, 0.5) {};
		\node [style=hadamard] (76) at (-3.25, 3.5) {};
		\node [style=hadamard] (79) at (-3.25, 1.5) {};
		\node [style=hadamard] (80) at (-3.25, -0.5) {};
		\node [style=hadamard] (83) at (-3.25, -2.5) {};
	\end{pgfonlayer}
	\begin{pgfonlayer}{edgelayer}
		\draw (9) to (10);
		\draw (15.center) to (10);
		\draw (10) to (12);
		\draw (17) to (18);
		\draw (23.center) to (18);
		\draw (18) to (20);
		\draw (25) to (26);
		\draw (31.center) to (26);
		\draw (26) to (28);
		\draw (33) to (34);
		\draw (39.center) to (34);
		\draw (34) to (36);
		\draw [bend right=90, looseness=1.50] (45) to (46);
		\draw (51.center) to (46);
		\draw [bend right=90, looseness=1.25] (53) to (54);
		\draw (59.center) to (54);
		\draw [bend right=90, looseness=1.25] (61) to (62);
		\draw (67.center) to (62);
		\draw [bend right=90, looseness=1.50] (69) to (70);
		\draw (75.center) to (70);
		\draw (50.center) to (45);
		\draw (14.center) to (9);
		\draw (9) to (76);
		\draw (76) to (13);
		\draw (37) to (79);
		\draw (79) to (33);
		\draw (33) to (38.center);
		\draw (69) to (74.center);
		\draw (58.center) to (53);
		\draw (22.center) to (17);
		\draw (17) to (80);
		\draw (80) to (21);
		\draw (61) to (66.center);
		\draw (30.center) to (25);
		\draw (25) to (83);
		\draw (83) to (29);
	\end{pgfonlayer}
\end{tikzpicture}}\label{bells}
\end{equation}
We leave it as an exercise for the reader to check these and verify along the way that the green spider vertically connected to the red must be the CNOT (see e.g.\ \cite{vandewetering2020zx_working_scientist,KissingerWeteringPicturingQuantumSoftwarePreprint}).

A final component of use will be the diagrammatic representation of the C\ldots CZ gate in ZX which is:
\begin{equation}
  \scalebox{0.95}{\begin{tikzpicture}
	\begin{pgfonlayer}{nodelayer}
		\node [style=none] (0) at (-1.25, 1) {};
		\node [style=none] (1) at (1.75, 1) {};
		\node [style=none] (2) at (-1.25, -0.75) {};
		\node [style=none] (3) at (1.75, -0.75) {};
		\node [style=none] (4) at (-1.25, -1.75) {};
		\node [style=none] (5) at (1.75, -1.75) {};
		\node [style=hadamard] (6) at (0.5, 0) {$\theta$};
		\node [style=Z dot] (7) at (0.25, 1) {};
		\node [style=Z dot] (8) at (0, -0.75) {};
		\node [style=Z dot] (9) at (0, -1.75) {};
		\node [style=none] (10) at (-1.25, 0.25) {$\vdots$};
		\node [style=none] (11) at (1.75, 0.25) {$\vdots$};
	\end{pgfonlayer}
	\begin{pgfonlayer}{edgelayer}
		\draw (8) to (6);
		\draw (9) to (6);
		\draw (7) to (6);
		\draw (7) to (0.center);
		\draw (2.center) to (8);
		\draw (9) to (4.center);
		\draw (9) to (5.center);
		\draw (3.center) to (8);
		\draw (1.center) to (7);
	\end{pgfonlayer}
\end{tikzpicture}}
  \label{eq:ccz_zx}
\end{equation}
as can be seen in \cite{vandewetering2020zx_working_scientist,KissingerWeteringPicturingQuantumSoftwarePreprint}. This uses the multi-legged H-box which is a single generator with arbitrary arity. A $(m{+}n)$-leg $H$-box labelled by $\theta$ denotes the tensor whose computational-basis entries are $1$ for all bitstrings except the all-ones string, where the entry is $e^{i\theta}$ \cite{backens2018zh, east2022aklt}.
\begin{equation}
  \scalebox{0.95}{%
    \begin{tikzpicture}[decoration=brace]
      \begin{pgfonlayer}{nodelayer}
        \node [style=none] (r1) at (1.25, 0.75) {};
        \node [style=none, rotate=90] (rdots) at (1.00, 0) {$\ldots$};
        \node [style=none] (r2) at (1.25, -0.75) {};
        \node [style=none] (l1) at (-1.25, 0.75) {};
        \node [style=none, rotate=90] (ldots) at (-1.00, 0) {$\ldots$};
        \node [style=none] (l2) at (-1.25, -0.75) {};
        \node [style=hadamard] (H) at (0,0) {$\theta$};
        \node [style=none] (rbrace_top) at (1.75, 1) {};
        \node [style=none] (rbrace_bot) at (1.75,-1) {};
        \node [style=none] (lbrace_top) at (-1.75, 1) {};
        \node [style=none] (lbrace_bot) at (-1.75,-1) {};
        \node [style=none] (nlab) at (2.5, 0) {$n$};
        \node [style=none] (mlab) at (-2.5, 0) {$m$};
      \end{pgfonlayer}
      \begin{pgfonlayer}{edgelayer}
        \draw [bend left=15]  (H) to (l2.center);
        \draw [bend right=15] (H) to (l1.center);
        \draw [bend right=15] (r1.center) to (H);
        \draw [bend right=15] (H) to (r2.center);
        \draw [decorate] (rbrace_top.center) to (rbrace_bot.center);
        \draw [decorate] (lbrace_bot.center) to (lbrace_top.center);
      \end{pgfonlayer}
    \end{tikzpicture}%
  }
  :=
  \sum_{\mathbf{i}\in\{0,1\}^m}\sum_{\mathbf{j}\in\{0,1\}^n}
  e^{i\theta\,\mathbf{i}\mathbf{j}}
  \,\ket{j_1\cdots j_n}\!\bra{i_1\cdots i_m}
  \label{eq:hbox_definition}
\end{equation}

\section{Hardware transpilation}
\label{app:transpilation}

All device circuits were compiled and executed through Qiskit Runtime on IBM
Boston, a $156$-qubit Heron~R2 processor with a sampling period
$dt=4\,$ns; all reported times are integer multiples of $dt$.

\paragraph{Qubit allocation.}
Placement is fixed before compilation rather than left to the router. Each
DFS$_3$ block occupies a \emph{star} triple: a centre qubit carrying the data
role and its two neighbours carrying the ancilla and gauge roles. Candidate
triples are enumerated over every device qubit of degree $\ge 2$, each candidate
is scored by the sum of $T_1+T_2$ over its three qubits, with the higher-scoring
neighbour assigned the ancilla role, and triples are then taken in descending
score order subject to being mutually disjoint. Chains adjacent to an
already-selected chain are additionally rejected, so that no two blocks share a
coupler, which suppresses inter-block crosstalk during the protected window. The
single-logical experiments request five chains with a cap of ten and a minimum
chain-quality threshold, and the run metadata records the triples actually
allocated.

\paragraph{Compilation.}
The resulting layout is passed to the transpiler as an explicit
\texttt{initial\_layout}: for the encoded circuits the flattened list of
(data, ancilla, gauge) triples, and for the physical baselines the data qubits
alone. No routing search is therefore performed on the block interiors, and the
native gate set is read from the backend target at run time rather than fixed by
hand. Optimisation level~3 is used for the physical baselines and for the
encoded circuits without symmetrisation. The symmetrised (DFS + DD)
circuits are compiled at optimisation level~1 instead: at higher levels the
transpiler recognises the SWAP walk as a net identity and cancels it, which
would remove the very operation under test. This is the one place where the
compared arms are not compiled identically, and it acts against the encoded
arm, since it forgoes peephole optimisation that the physical arm receives.

\paragraph{Idle windows and dynamical decoupling.}
Protected windows are built from explicit \texttt{delay} instructions in integer
$dt$ units, so the requested idle time is exact and not a scheduler artefact.
XY4 is not requested from the transpiler but applied afterwards as a separate
pass: \texttt{ALAPScheduleAnalysis} followed by
\texttt{PadDynamicalDecoupling} with the sequence $XYXY$, then a basis
translation back to the device set. Where the target does not expose a native
$Y$, it is registered with the duration and error of the calibrated $X$ so that
scheduling remains faithful. Because this pass only fills existing idle
intervals, it does not change the scheduled duration of a circuit.

\paragraph{Post-compilation validation.}
Two checks are run on the compiled circuits before submission. The SWAP walk is
confirmed to have survived compilation by requiring at least nine additional
two-qubit gates per triple relative to the undecoupled circuit, a deliberately
conservative bound against the eighteen expected from six SWAPs. The encoder and
decoder, when compiled per chain, are checked to be unitarily equivalent to the
reference construction, and the sweep is aborted if they are not.

\paragraph{Timing and reported cost.}
The horizontal axis of every device figure is the ASAP-scheduled circuit
duration on the target backend, extracted in $dt$ ticks and converted with the
backend $dt$ (Sec.~\ref{sec:QPU_exp}). This is a property of the compiled
circuit and therefore already includes encoding, decoding, symmetrisation and
decoupling overhead. The gate-count table of Sec.~\ref{sec:log_ops} is a
separate quantity: it is measured in a fixed CX-native basis
(\texttt{sx}, \texttt{rz}, \texttt{x}, \texttt{cx}) at optimisation level~3
with no routing, so that the entries compare constructions rather than
placements.

\section{Approximate equivariant gate compilation}
\label{app:gate_compilation}

\paragraph{Training set.}
The cost of Eq.~\eqref{eq:ml_cost} is evaluated on $N=16$ input--target pairs. Eight pairs fix the logical action within each gauge sector: the states $\ket{0_L}$, $\ket{1_L}$, $\ket{+_L}$, $\ket{-_L}$ in the gauge-$+$ sector and the same four states in the gauge-$-$ sector, each mapped to its image under the target gate. The remaining eight pairs are cross-gauge superpositions $(\ket{\psi_L,+}\pm\ket{\psi_L,-})/\sqrt{2}$ of the same four logical states, mapped to the corresponding superposition of images.

\paragraph{Optimisation.}
The Ansatz parameters are initialised uniformly at random in $[0,2\pi)$ and optimised with the derivative-free COBYLA method (SciPy), with a budget of $2000$ cost evaluations, an initial trust-region radius of $0.25$~rad and a constraint tolerance of $10^{-9}$. A compiled gate is accepted when both the average fidelity on the training pairs and the fidelity of $G^2$ to the identity on the codespace exceed $1-10^{-9}$; the second condition checks the involutory property of $X^{(L)}$ and $H^{(L)}$. One optimisation is run per Ansatz depth, sweeping the depth upward until the acceptance criterion is met. The same optimiser and budget are used for the hardware-efficient baseline (Qiskit \texttt{EfficientSU2} with linear entanglement and $R_Y$, $R_Z$ rotations, two CX per repetition).

\paragraph{Depth reduction.}
After the two-layer equivariant Ansatz (four blocks, $12$~CX) reaches the target, we retrain with one block removed, giving the two three-block orderings $(q_0q_1)(q_1q_2)(q_0q_1)$ and $(q_1q_2)(q_0q_1)(q_1q_2)$. Only one ordering can reach unit fidelity for a given gate; both are trained and the better one is retained.

\paragraph{Convergence.}
All equivariant compilations reached their final cost within $100$ evaluations, whereas the hardware-efficient Ansatz exhausted the $2000$-evaluation budget at every depth of three or more repetitions without converging (final infidelity $2.9\times10^{-3}$ at six repetitions and $4.3\times10^{-4}$ at eleven repetitions for $X^{(L)}$; $3.0\times10^{-4}$ at eleven repetitions for $H^{(L)}$).

\paragraph{Two-logical CNOT.}
The three-axis sandwich of Fig.~\ref{fig:cnotl_3axis_sandwich} is trained jointly over its six angles against the process fidelity of the two-block codespace action with the $\mathrm{CNOT}^{(L)}$ target, using BFGS with $40$ random restarts (gradient tolerance $10^{-14}$, at most $5000$ iterations).

\section{Witness estimator details}
\label{app:witness}

For a bipartite graph $G=(V,E)$ with fixed 2-coloring $V=A\cup B$, each stabiliser generator is
\begin{equation}
K_v = X_v \prod_{u\in N(v)} Z_u,
\end{equation}
with eigenvalues $\pm 1$.
We estimate $\langle K_v\rangle$ from bitstring outcomes by using two global measurement settings:
\begin{enumerate}[leftmargin=2em]
  \item \textbf{$X_A Z_B$ setting:} measure $X$ on all qubits in $A$ and $Z$ on all qubits in $B$;
  \item \textbf{$Z_A X_B$ setting:} measure $Z$ on all qubits in $A$ and $X$ on all qubits in $B$.
\end{enumerate}
In the $X_A Z_B$ setting, every $K_v$ with $v\in A$ is diagonal in the measurement basis (since $N(v)\subseteq B$), and for each shot $s$ we compute the corresponding eigenvalue estimate as the product of single-qubit outcomes mapped to $\pm 1$:
\begin{equation}
\widehat{k}_v(s) = x_v(s)\prod_{u\in N(v)} z_u(s), \qquad v\in A,
\end{equation}
where $x_v(s)\in\{\pm 1\}$ is the $X$-basis outcome on $v$ and $z_u(s)\in\{\pm 1\}$ is the $Z$-basis outcome on neighbor $u$.
Averaging over shots gives
\begin{equation}
\langle K_v\rangle \approx \frac{1}{N_{\mathrm{shots}}}\sum_{s=1}^{N_{\mathrm{shots}}} \widehat{k}_v(s).
\end{equation}
The $Z_A X_B$ setting yields $\langle K_v\rangle$ analogously for $v\in B$.

For DFS-encoded runs, gauge-$\ket{0}$ postselection is applied before computing parities, and we always report the kept fraction alongside postselected witness values. For partial-subset curves, results are averaged over ten independently drawn random subsets of gauge qubits at each reported postselection fraction.

\section{SWAP-based symmetrisation sequences}
\label{app:swapdd}

We use a SWAP-based permutation protocol within each DFS$_3$ block to average qubit-dependent noise into an approximately collective effective coupling. Each segment consists of six idle intervals, each followed by a SWAP. The SWAPs alternate between qubit pairs $(0,1)$ and $(0,2)$, changing which physical qubits carry each part of the encoded state.  The noise therefore acts under a different permutation during each idle interval. The six intervals sample all six permutations in $S_3$, and the final SWAP restores the original qubit assignment. The idle intervals have equal durations up to integer-$dt$ rounding, so each permutation contributes approximately equally to the averaged coupling.\begin{figure}[H]
\centering
\resizebox{0.82\columnwidth}{!}{%
\begin{tabular}{c}
$\Qcircuit @C=0.9em @R=0.9em {
\lstick{} & \gate{\text{Noise 1}} & \qswap         & \gate{\text{Noise 1}} & \qswap         & \qw & \cdots \\
\lstick{} & \gate{\text{Noise 2}} & \qswap\qwx[-1] & \gate{\text{Noise 2}} & \qw            & \qw & \cdots \\
\lstick{} & \gate{\text{Noise 3}} & \qw            & \gate{\text{Noise 3}} & \qswap\qwx[-2] & \qw & \cdots
}$ \\[1.1em]
$\big\Downarrow$ \\[1.1em]
$\Qcircuit @C=0.9em @R=0.9em {
\lstick{} & \gate{\text{Noise }\{123\}} & \gate{\text{Noise }\{123\}} & \qw & \cdots \\
\lstick{} & \gate{\text{Noise }\{123\}} & \gate{\text{Noise }\{123\}} & \qw & \cdots \\
\lstick{} & \gate{\text{Noise }\{123\}} & \gate{\text{Noise }\{123\}} & \qw & \cdots
}$
\end{tabular}}
\caption{Effect of the SWAP walk on the effective noise model. Top: the first two idle intervals, each followed by a SWAP. This two-interval pattern is repeated three times. Each
physical qubit carries its own coupling (Noise~1, 2, 3), and the interleaved
SWAPs permute which qubit occupies which role. Bottom: averaged over the six
$S_3$ dwell intervals of one segment, the three distinct couplings are replaced
by a single permutation-invariant one (Noise~$\{123\}$) to first order~\cite{quiroz2024dynamically}. This dynamically
generated collectivity is the symmetry condition DFS$_3$ requires.}
\label{fig:swapdd_circuit}
\end{figure}
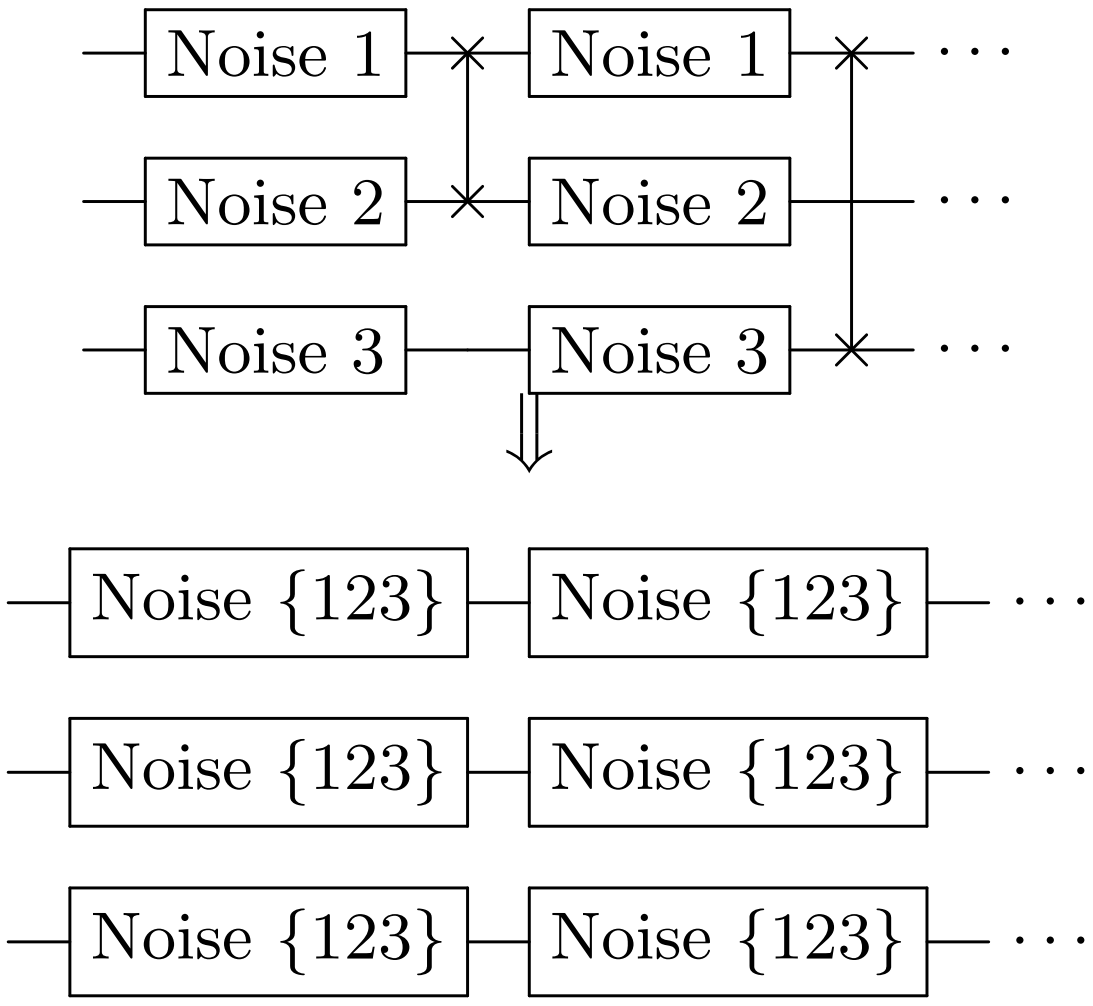

\subsubsection{Device results}
\begin{figure}[H]
  \centering
  \begin{subfigure}{\columnwidth}
    \centering
    \includefile{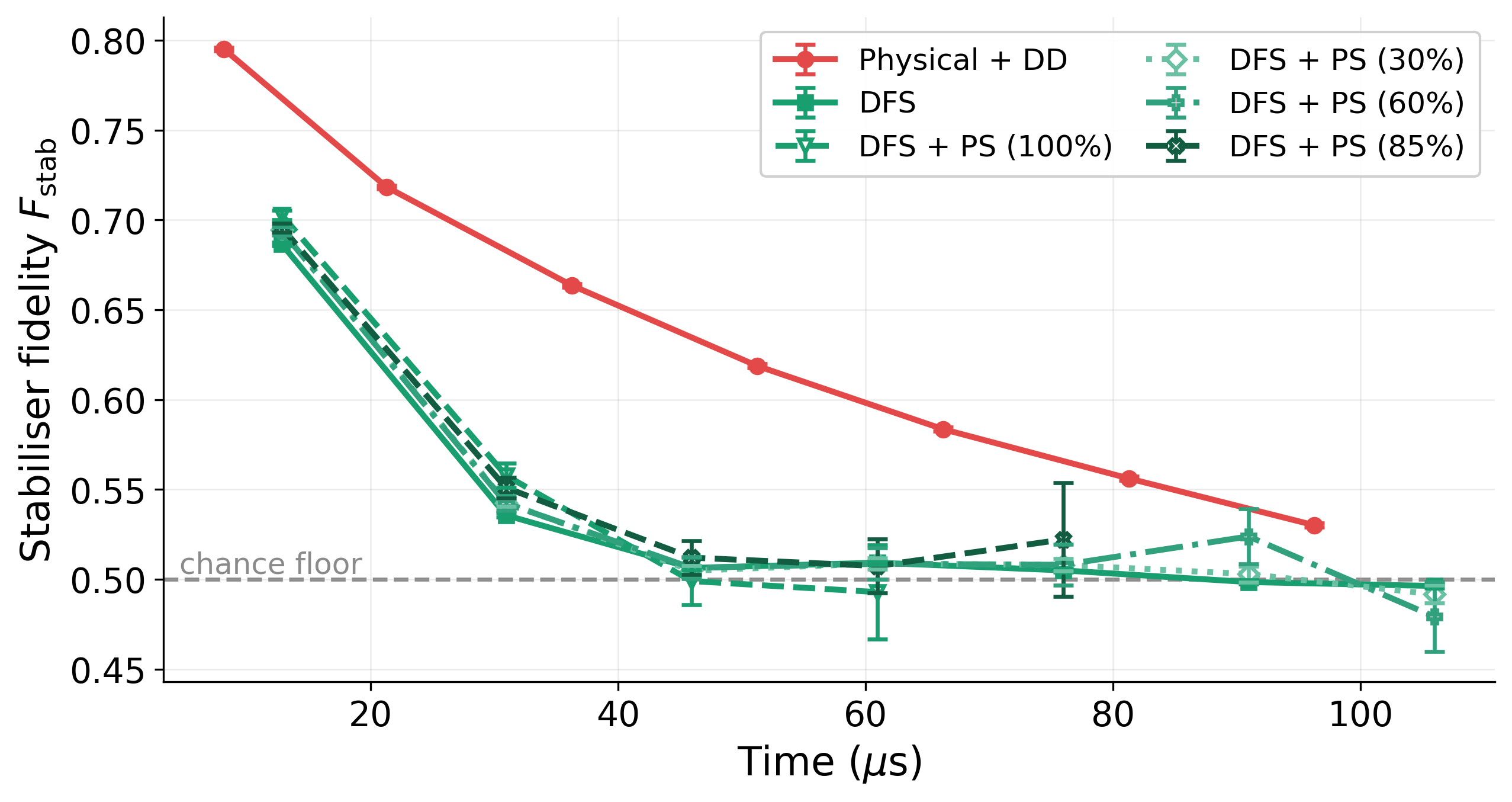}{\columnwidth}
    \caption{Injected stabiliser-generator setting: stabiliser fidelity $F_{\mathrm{stab}}$.}
  \end{subfigure}\par\vspace{0.35em}
  \begin{subfigure}{\columnwidth}
    \centering
    \includefile{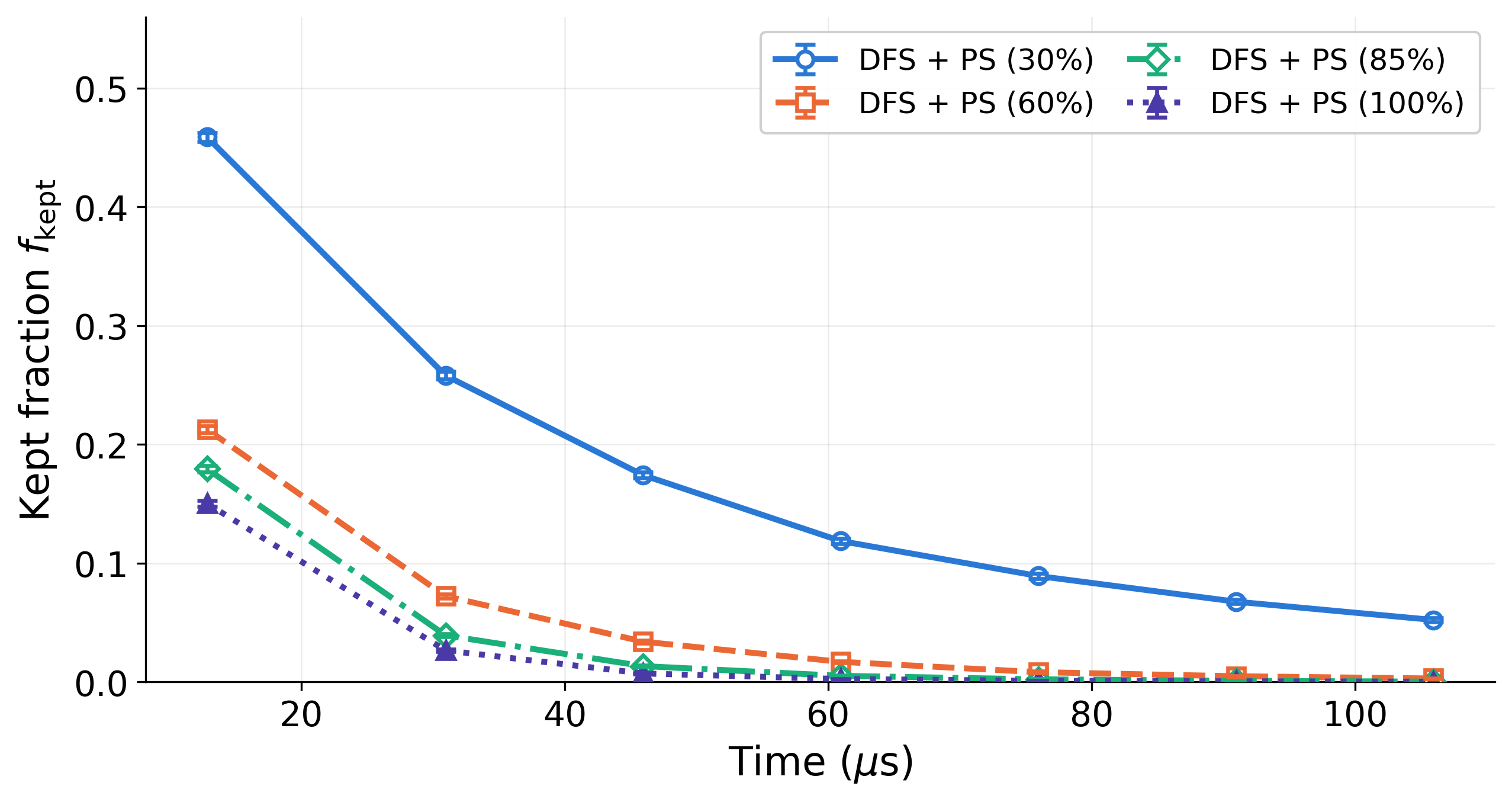}{\columnwidth}
    \caption{Shot retention (kept fraction) $f_{\mathrm{kept}}$.}
  \end{subfigure}
  \caption{Injected stabiliser-generator benchmark without DFS dynamical decoupling, with companion shot-retention panel.}
  \label{fig:cluster_main_shotret_nodd}
\end{figure}

Figures~\ref{fig:cluster_mem_control} and~\ref{fig:cluster_main_shotret_nodd} show the cluster-state results without SWAP-based dynamical decoupling, providing a baseline for the symmetrized runs in the main text.

\begin{figure}[H]
  \centering
  \begin{subfigure}{\columnwidth}
    \centering
    \includefile{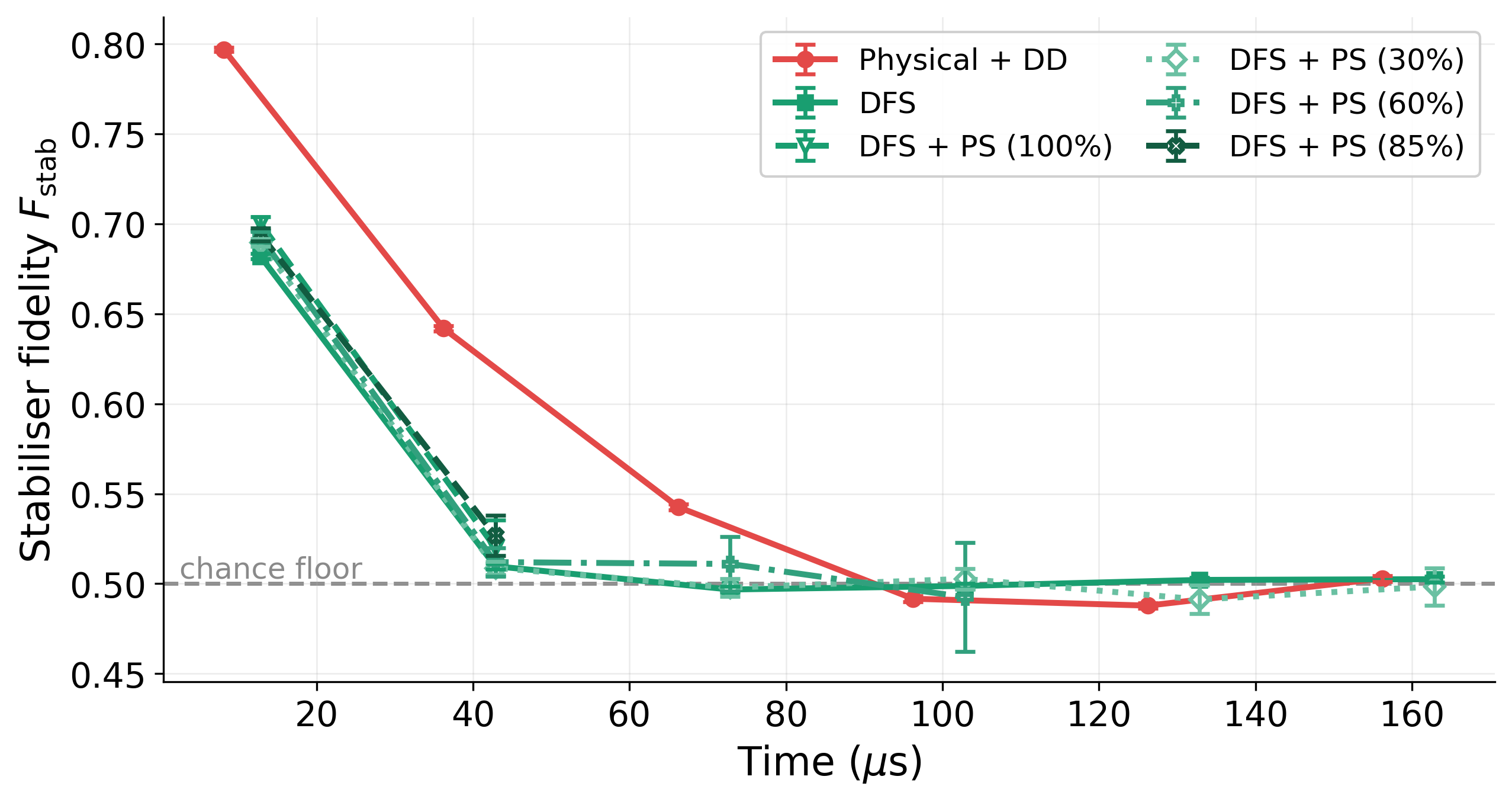}{\columnwidth}
    \caption{Memory-mode setting: stabiliser fidelity $F_{\mathrm{stab}}$.}
  \end{subfigure}
\phantomcaption
\end{figure}

\begin{figure}[H]
\ContinuedFloat
\centering
  \begin{subfigure}{\columnwidth}
    \centering
    \includefile{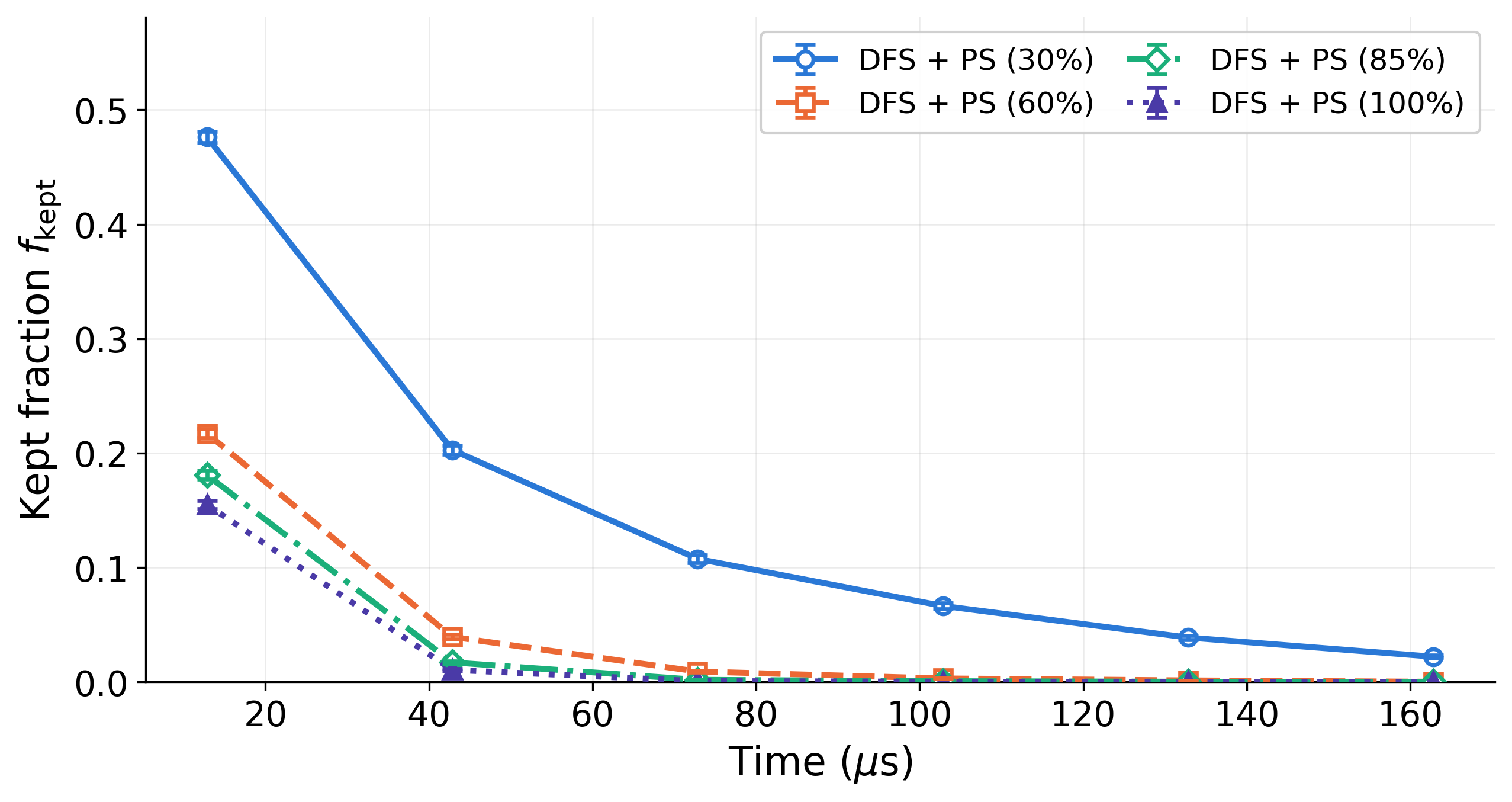}{\columnwidth}
    \caption{Kept fraction $f_{\mathrm{kept}}$.}
  \end{subfigure}
  \caption{Cluster control in ``memory'' mode (no injection), plotted versus the same post-preparation time axis convention as Fig.~\ref{fig:cluster_main_shotret}. Panel (b) reports postselection overhead for DFS variants, in this case without DFS dynamical decoupling.}
  \label{fig:cluster_mem_control}
\end{figure}

\begin{samepage} \section{Additional logical $R_Z^{(L)}$ benchmark angle} The engineered phase family was swept at two angles. Figure~\ref{fig:rz_pi2_success} repeats the benchmark of Fig.~\ref{fig:rz_main_prx} at $\phi=\pi/2$, under identical timing and postselection conventions. The ordering of the protocols is the same at both angles.

\begin{figure}[h]
  \centering
  \includefile{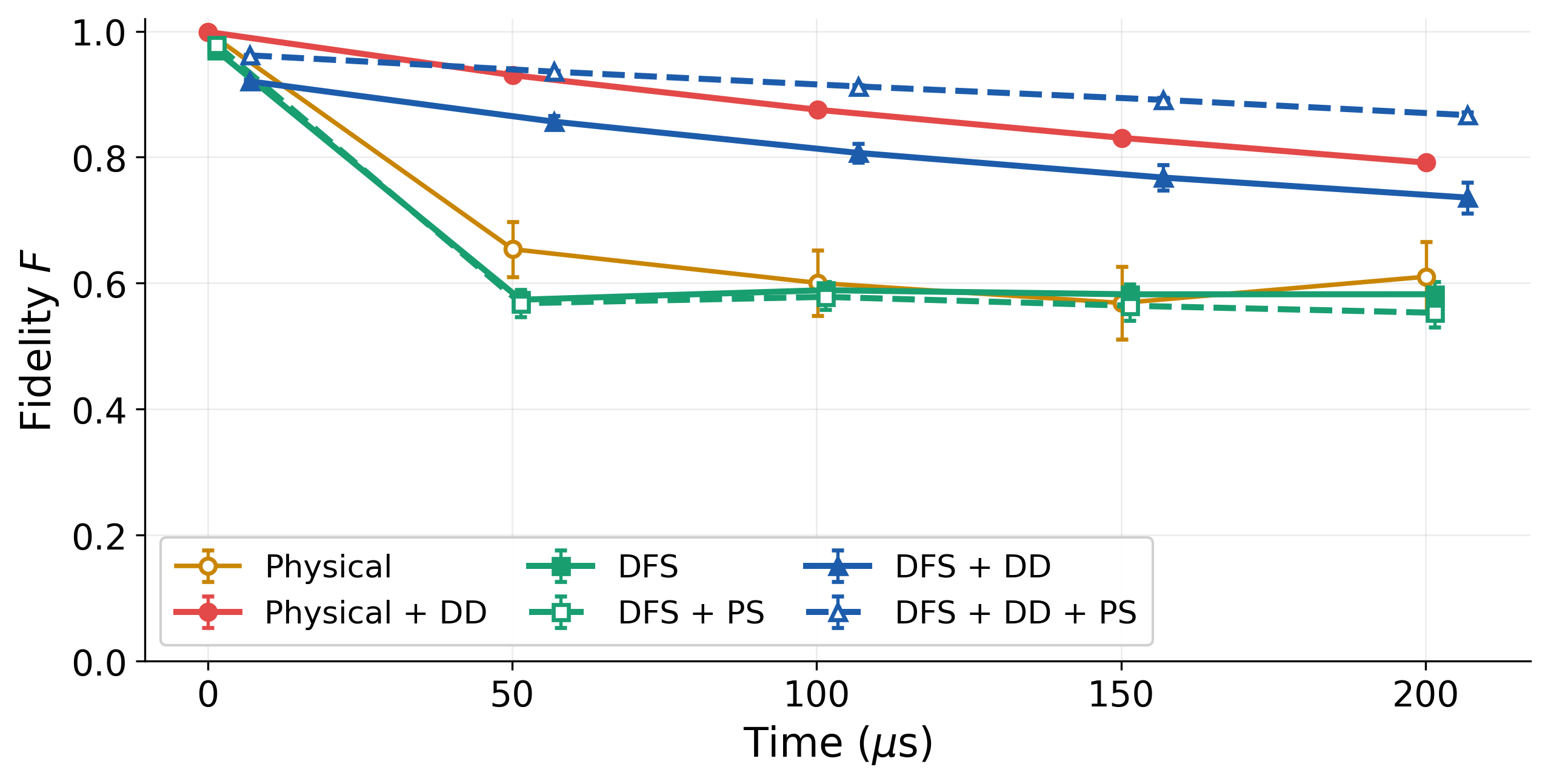}{\columnwidth}
  \caption{Logical $R_Z^{(L)}(\phi)$ benchmark for $\phi=\pi/2$, complementary to the $\phi=\pi/4$ result shown in Fig.~\ref{fig:rz_main_prx}.}
  \label{fig:rz_pi2_success}
\end{figure}

\end{samepage}  \section{Postselection overhead}
\label{app:kept}

\begin{figure}[H]
  \centering
  \includefile{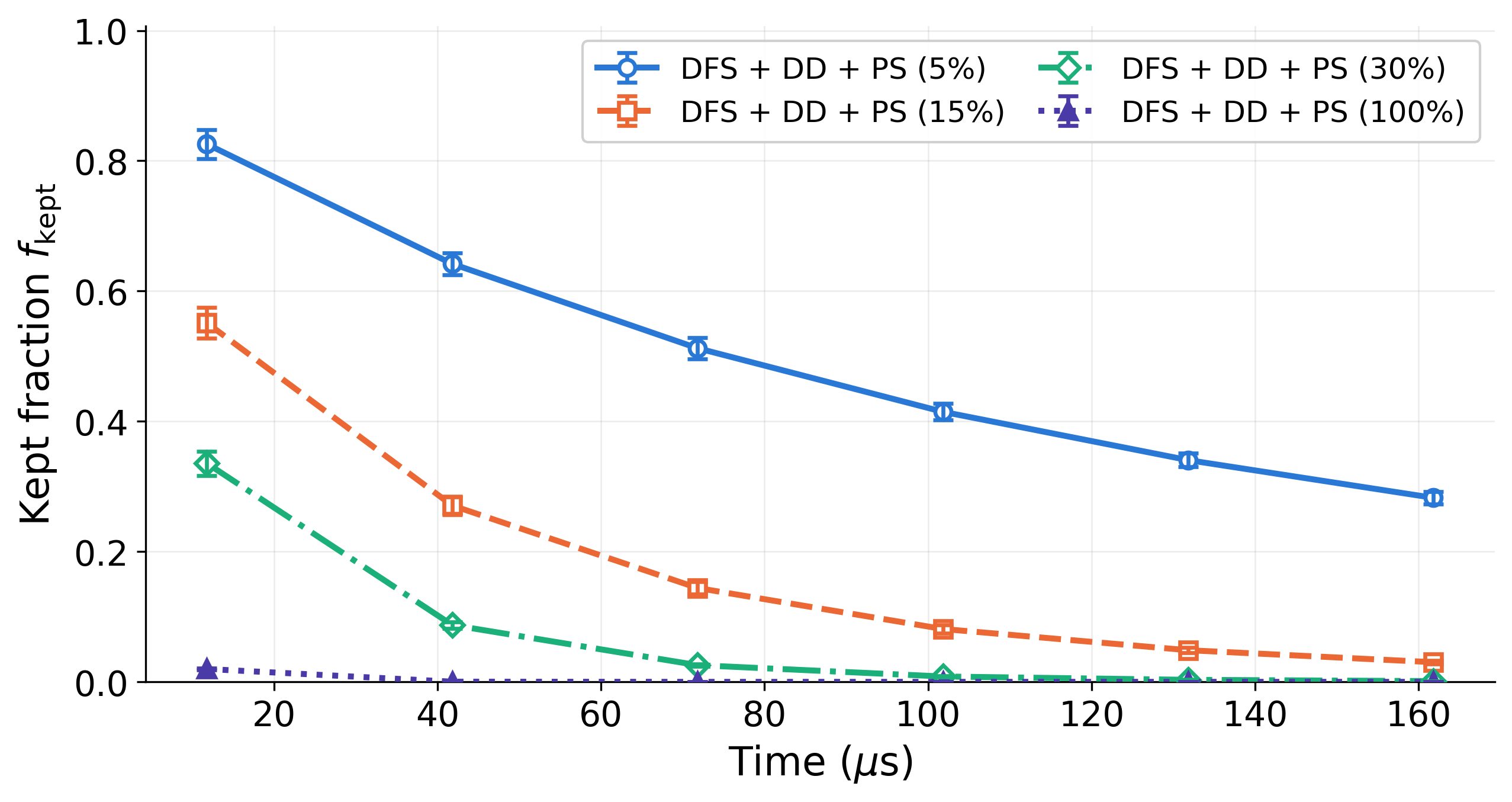}{\columnwidth}
  \caption{Kept fraction $f_{\mathrm{kept}}$ for the $m=35$ cluster-state
  memory-retention run, companion to Fig.~\ref{fig:cluster35_main_prx}.
  Retention falls to near zero at late times, so the corresponding postselected
  values should be read as rare-event performance rather than an operationally
  efficient regime.}
  \label{fig:mem_kept_35}
\end{figure}

Gauge-$\ket{0}$ postselection improves the reported metric at the cost of
discarding shots. We quantify that cost by the kept fraction
$f_{\mathrm{kept}}$, the fraction of shots surviving the gauge condition at a
given sweep point. For the single-logical and two-logical experiments
$f_{\mathrm{kept}}$ decays smoothly and monotonically, with no structure that
requires a separate panel per experiment, so we tabulate its endpoints in
Table~\ref{tab:kept} rather than plotting six near-identical curves. The
cluster-state experiments are different, because there the postselection
fraction is a tunable parameter and the resulting trade-off is the point at
issue; those retention curves are presented in Figs.\ref{fig:kept_cluster20} and \ref{fig:mem_kept_35}.

\begin{table}[H]
  \centering
  \caption{Postselection overhead and end-of-sweep performance for the
  DFS + DD protocols, Haar-averaged, on IBM Boston. $f_{\mathrm{kept}}$ is the
  fraction of shots that survive the gauge-$\ket{0}$ condition; $F$ is the
  protocol fidelity with (PS) and without (uncond.) that conditioning. The
  single-logical rows use $1024$ shots per circuit, with the sweep ending at
  $200\,\mu$s of hold. The cluster-state rows should not be read against the
  rows above them. What is reported there is the stabilizer witness $\bar p$,
  which bottoms out at $0.5$ rather than $0$. Conditioning on every gauge qubit
  is not workable at this scale: at $20$ qubits $f_{\mathrm{kept}}$ drops from
  $0.16$ to $0.01$ after a single idle step and to zero after three, and at
  $35$ qubits from $0.02$ to zero within two. The gauge condition is therefore
  applied to a random subset of the gauge qubits, with the fraction given in
  the row label. These sweeps end at $163$, $107$ and $162\,\mu$s respectively,
  at $5024$--$10024$ shots per circuit.}
  \label{tab:kept}
  \begin{tabular}{@{}lcccc@{}}
  \toprule
   & zero hold & \multicolumn{3}{c}{end of sweep} \\
  \cmidrule(l){2-2}\cmidrule(l){3-5}
  Experiment & $f_{\mathrm{kept}}$ & $f_{\mathrm{kept}}$ & PS & uncond. \\
  \midrule
  Memory                       & 0.94 & 0.49 & 0.88 & 0.65 \\
  $X^{(L)}$                        & 0.91 & 0.50 & 0.86 & 0.69 \\
  $H^{(L)}$                        & 0.91 & 0.49 & 0.83 & 0.68 \\
  $R_Z^{(L)}(\pi/4)$           & 0.91 & 0.49 & 0.87 & 0.74 \\
  $R_Z^{(L)}(\pi/2)$           & 0.91 & 0.49 & 0.87 & 0.74 \\
  \midrule
  $CZ^{(L)}$ (DFS, two blocks) & 0.71 & 0.23 & 0.48 & 0.34 \\ $CZ^{(L)}$ (DE-DFS, two blocks) & 0.81 & 0.28 & 0.57 & 0.39 \\
  \midrule
  \multicolumn{5}{@{}l}{\textit{Cluster states} ($\bar p$, floor $0.5$)}\\
  20-qubit, memory (30\% subset)    & 0.48 & 0.02 & 0.50 & 0.50 \\
  20-qubit, injection (30\% subset) & 0.31 & 0.03 & 0.56 & 0.53 \\
  35-qubit, memory (5\% subset)     & 0.83 & 0.28 & 0.51 & 0.51 \\
  \bottomrule
  \end{tabular}
\end{table}

The single-logical entries agree to within two percentage points at the end of
the sweep and are independent of which logical operation is applied, as
expected: $f_{\mathrm{kept}}$ measures survival of the gauge qubit, which idles
for the same duration in every case. The two-block $CZ$ value is approximately
the square of the single-block value, consistent with two independent gauge
conditions.

\begin{figure}[H]
  \centering
  \includefile{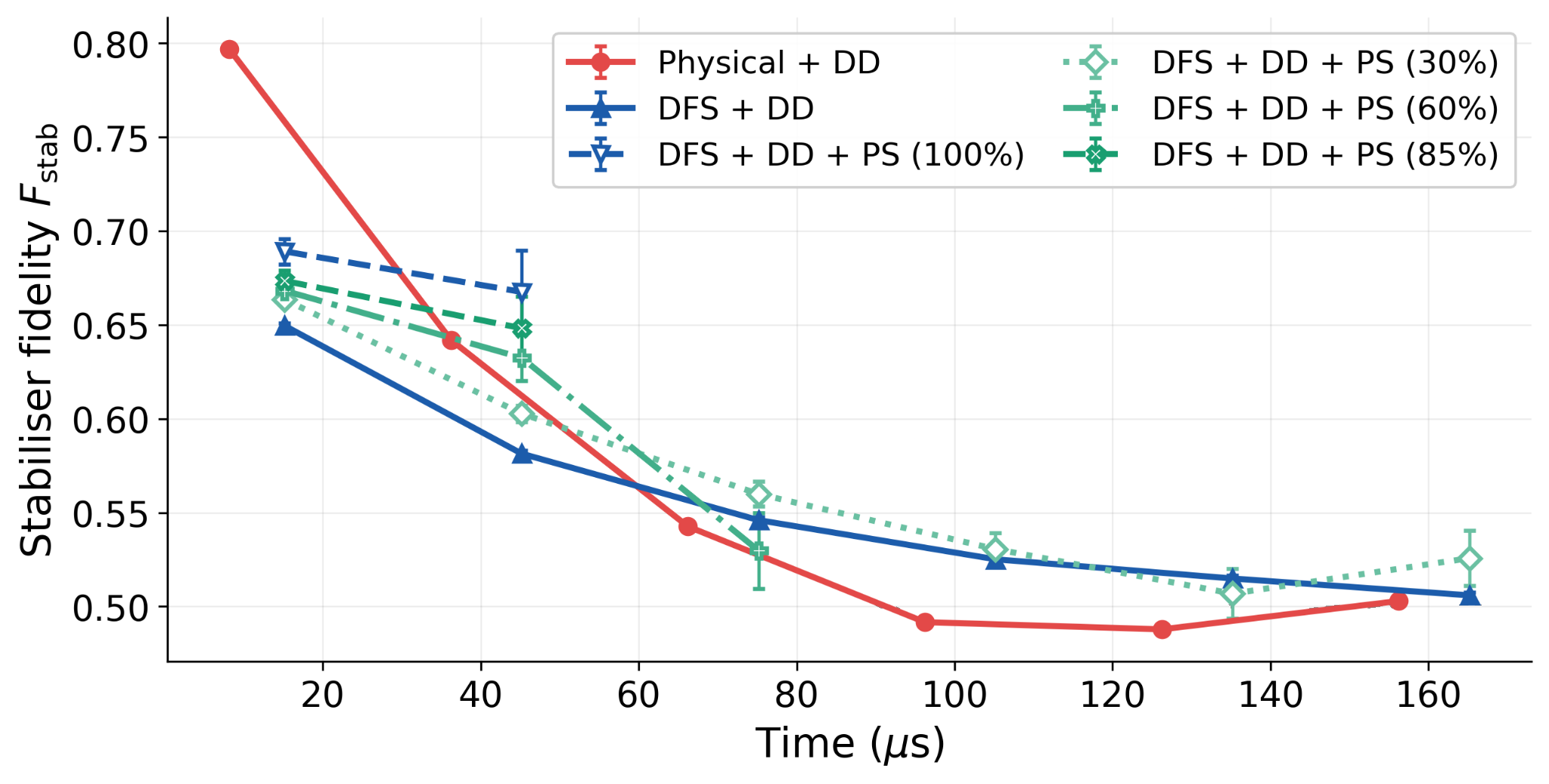}{\columnwidth}
  \caption{\textbf{20-qubit cluster-state memory retention under time-accounted protection.} Physical + DD baseline versus DFS + DD, with postselected (PS) subsets reported where indicated. The kept-fraction companion is Fig.~\ref{fig:kept_cluster20}. Time runs from the end of cluster-state preparation through measurement.}
  \label{fig:cluster20_mem_prx}
\end{figure}

\begin{figure}[H]
  \centering
  \begin{subfigure}[t]{\columnwidth}
    \centering
    \includefile{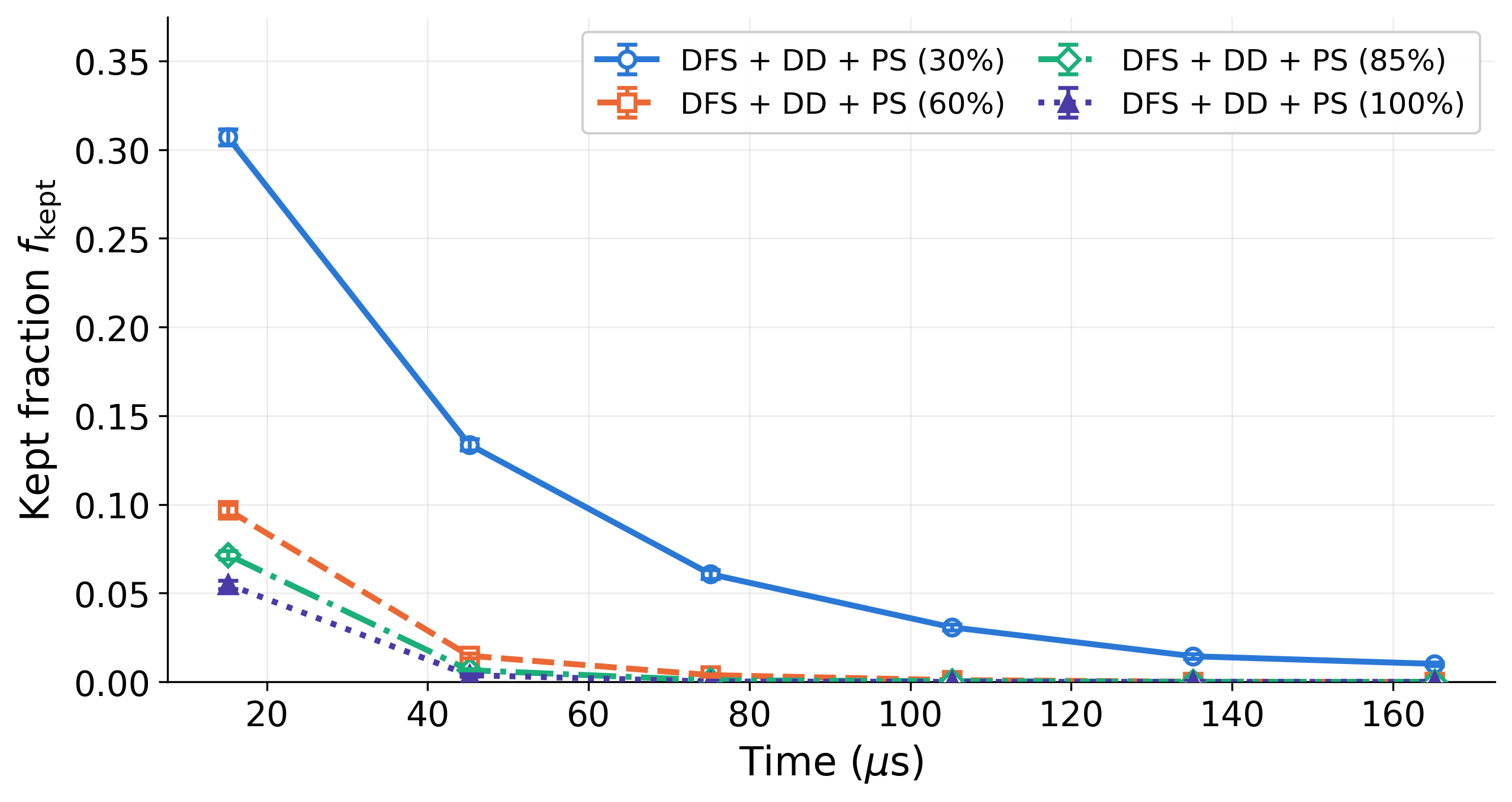}{\linewidth}

    \caption{Memory mode.}
    \label{fig:kept_cluster20_mem}
  \end{subfigure}\hfill
  \begin{subfigure}[t]{\columnwidth}
    \centering
    \includefile{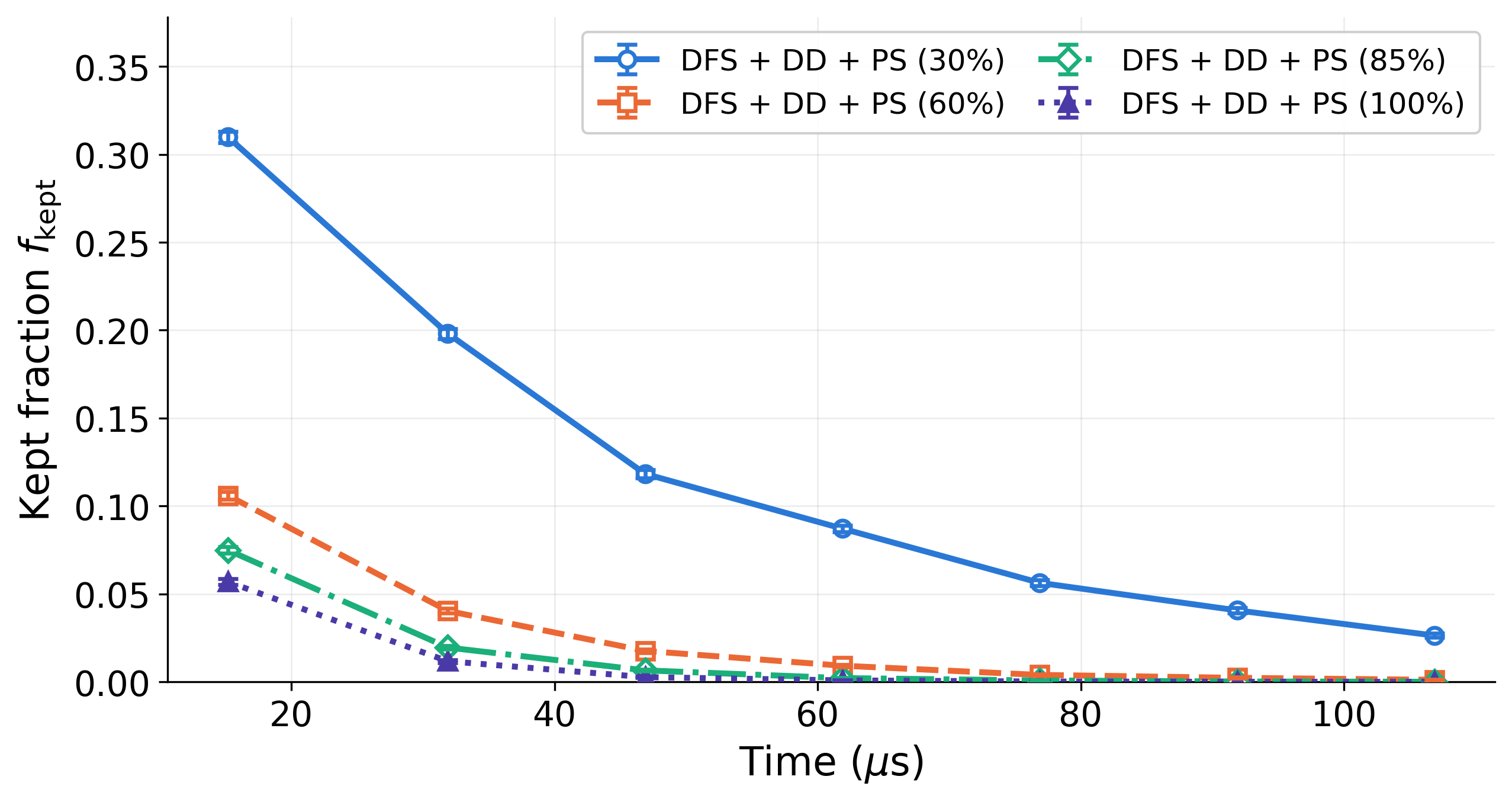}{\linewidth}
    \caption{Injected setting.}
    \label{fig:kept_cluster20_inj}
  \end{subfigure}
  \caption{Kept fraction $f_{\mathrm{kept}}$ for the $m=20$ cluster-state
  benchmark, companion to Figs.~\ref{fig:cluster20_mem_prx} and~\ref{fig:cluster_main_shotret}. Subset
  postselection retains progressively fewer shots as the protected window
  lengthens.}
  \label{fig:kept_cluster20}
\end{figure}

\end{document}